\documentclass[11pt,openany]{book}

\usepackage[paperwidth=7in,paperheight=10in,inner=0.82in,outer=0.72in,top=0.78in,bottom=0.82in,headsep=0.22in,footskip=0.36in]{geometry}
\usepackage{lmodern}
\usepackage{microtype}
\usepackage{setspace}
\usepackage[english]{babel}
\usepackage{ragged2e}
\usepackage{csquotes}
\usepackage{enumitem}
\setlist{leftmargin=1.45em,itemsep=0.22em,topsep=0.35em,parsep=0.10em,partopsep=0pt}
\setlist[itemize]{label=\textcolor{BFTeal}{\small\textbullet}}
\usepackage{booktabs,tabularx,longtable,array,multirow}
\newcolumntype{Y}{>{\RaggedRight\arraybackslash}X}
\newcolumntype{P}[1]{>{\RaggedRight\arraybackslash}p{#1}}
\usepackage{amsmath,amssymb,mathtools}
\usepackage{siunitx}
\usepackage{graphicx}
\usepackage{xcolor}
\definecolor{BFDeep}{HTML}{0A4F4A}
\definecolor{BFTeal}{HTML}{087C71}
\definecolor{BFMint}{HTML}{DCEFEB}
\definecolor{BFGold}{HTML}{C8952E}
\definecolor{BFLightGold}{HTML}{F5ECD8}
\definecolor{BFBlue}{HTML}{356A8A}
\definecolor{BFLightBlue}{HTML}{E6F0F6}
\definecolor{BFCoral}{HTML}{B95C4B}
\definecolor{BFInk}{HTML}{243332}
\definecolor{BFGrey}{HTML}{66716F}
\definecolor{BFVeryLight}{HTML}{F5F7F6}
\color{BFInk}

\usepackage{tikz}
\usetikzlibrary{arrows.meta,positioning,calc,fit,shapes.geometric,backgrounds,matrix}
\usepackage{needspace}
\usepackage[most]{tcolorbox}
\tcbset{enhanced,boxrule=0.5pt,arc=1.8mm,left=2.5mm,right=2.5mm,top=2mm,bottom=2mm,before skip=8pt,after skip=8pt}
\newtcolorbox{keyterm}[1]{colback=BFVeryLight,colframe=BFTeal,title={\sffamily\bfseries KEY TERM \textemdash\ #1},fonttitle=\small}
\newcounter{workedexample}[chapter]
\renewcommand{\theworkedexample}{\thechapter.\arabic{workedexample}}
\newcommand{\workedheading}[1]{%
  \noindent
  \begin{tabularx}{\linewidth}{@{}l@{\hspace{2mm}}X@{}}
    \tcbox[
      on line,
      colback=BFDeep,
      colframe=BFDeep,
      boxrule=0pt,
      arc=1.1mm,
      left=1.7mm,
      right=1.7mm,
      top=0.7mm,
      bottom=0.7mm
    ]{\sffamily\bfseries\footnotesize\color{white}WORKED EXAMPLE \theworkedexample}
    &
    \sffamily\bfseries\color{BFDeep}\raggedright #1
  \end{tabularx}
  \par\smallskip
}
\newtcolorbox{worked}[1]{
  enhanced,
  breakable,
  colback=white,
  colframe=BFGold!38,
  boxrule=0.65pt,
  arc=2.2mm,
  left=3mm,
  right=3mm,
  top=3mm,
  bottom=3mm,
  before={\par\Needspace{9\baselineskip}\addvspace{10pt}\noindent},
  after skip=10pt,
  before upper={\refstepcounter{workedexample}\workedheading{#1}},
  fontupper=\normalsize
}
\newtcolorbox{workedcalc}{
  enhanced,
  breakable,
  colback=BFVeryLight,
  colframe=BFGold!28,
  boxrule=0.45pt,
  arc=1.4mm,
  left=2.5mm,
  right=2.5mm,
  top=1.7mm,
  bottom=1.7mm,
  before skip=5pt,
  after skip=6pt,
  fontupper=\small\ttfamily
}
\newcommand{\workedresult}[1]{%
  \ifmmode
    \textcolor{BFDeep}{#1}%
  \else
    \textcolor{BFDeep}{\normalfont\bfseries #1}%
  \fi
}
\newcommand{\workedinsight}{\par\medskip\noindent{\sffamily\bfseries\color{BFDeep}Interpretation.}\ }
\newtcolorbox{casebox}[1]{colback=BFMint,colframe=BFDeep,title={\sffamily\bfseries CASE LAB \textemdash\ #1},fonttitle=\small}
\newtcolorbox{caution}[1]{colback=BFLightGold,colframe=BFGold,title={\sffamily\bfseries PRACTITIONER CAUTION \textemdash\ #1},fonttitle=\small}
\newtcolorbox{evidence}[1]{colback=white,colframe=BFGrey,title={\sffamily\bfseries EVIDENCE NOTE \textemdash\ #1},fonttitle=\small}
\newtcolorbox{takeaways}{colback=white,colframe=BFDeep,title={\sffamily\bfseries KEY TAKEAWAYS},fonttitle=\small}
\newtcolorbox{reviewbox}{colback=BFVeryLight,colframe=BFTeal,title={\sffamily\bfseries REVIEW QUESTIONS},fonttitle=\small}
\newtcolorbox{designcheck}{colback=BFLightGold,colframe=BFGold,title={\sffamily\bfseries DEAL-DESIGN CHECK},fonttitle=\small}

\usepackage{titlesec}
\titleformat{\chapter}[display]
  {\sffamily\bfseries\color{BFDeep}\raggedright}
  {\colorbox{BFDeep}{\parbox{\dimexpr\textwidth-2\fboxsep\relax}{\color{white}\fontsize{10.5}{12.5}\selectfont\MakeUppercase{Chapter \thechapter}}}}
  {0.9em}
  {\fontsize{25}{29}\selectfont\raggedright}
  [\vspace{0.65em}{\color{BFGold}\titlerule}]
\titlespacing*{\chapter}{0pt}{-18pt}{22pt}
\titleformat{\section}{\sffamily\Large\bfseries\color{BFDeep}}{\thesection}{0.6em}{}
\titleformat{\subsection}{\sffamily\large\bfseries\color{BFTeal}}{\thesubsection}{0.6em}{}
\titleformat{\subsubsection}{\sffamily\normalsize\bfseries\color{BFInk}}{\thesubsubsection}{0.6em}{}
\titlespacing*{\section}{0pt}{1.45em}{0.55em}
\titlespacing*{\subsection}{0pt}{1.20em}{0.45em}
\titlespacing*{\subsubsection}{0pt}{1.00em}{0.35em}
\usepackage{fancyhdr}
\fancypagestyle{plain}{\fancyhf{}\fancyfoot[C]{\small\sffamily\color{BFGrey}\thepage}}

\usepackage[natbibapa]{apacite}
\usepackage{xurl}
\usepackage{hyperref}
\hypersetup{
  colorlinks=true,
  linkcolor=BFDeep,
  citecolor=BFTeal,
  urlcolor=BFBlue,
  pdftitle={Blended Finance: From First Principles to Practice},
  pdfauthor={Dr. Izzatullah Mustafa},
  pdfsubject={Professional textbook on blended and development finance},
  pdfkeywords={blended finance, catalytic capital, development finance, guarantees, impact investing}
}
\usepackage[nameinlink,noabbrev]{cleveref}
\usepackage{bookmark}

\newcommand{\USD}{US\$}
\newcommand{\learningobjectives}[1]{%
  \begin{tcolorbox}[colback=BFVeryLight,colframe=BFTeal,title={\sffamily\bfseries LEARNING OBJECTIVES},fonttitle=\small]
  After completing this chapter, you should be able to:
  \begin{itemize}#1\end{itemize}
  \end{tcolorbox}}
\newcommand{\sourcecaption}[1]{\par{\footnotesize\sffamily\color{BFGrey}\textit{Source:} #1}}
\newcommand{\answerref}[1]{\hfill{\footnotesize\sffamily\color{BFTeal}Answer: \hyperref[#1]{p.~\pageref*{#1}}}}
\newcommand{\partopener}[3]{%
  \clearpage
  \thispagestyle{empty}
  \begin{tikzpicture}[remember picture,overlay]
    \fill[BFDeep] (current page.south west) rectangle (current page.north east);
    \fill[BFTeal,opacity=.35] ($(current page.north east)+(-1.3,-1.1)$) circle (2.4cm);
    \fill[BFGold,opacity=.18] ($(current page.south west)+(1.0,1.3)$) circle (1.9cm);
  \end{tikzpicture}
  \vspace*{1.3in}
  {\sffamily\color{white}\large PART #1\par}
  \vspace{0.35in}
  {\sffamily\bfseries\color{white}\fontsize{29}{33}\selectfont\parbox{0.86\textwidth}{\RaggedRight\hyphenpenalty=10000\exhyphenpenalty=10000 #2}\par}
  \vspace{0.35in}
  {\color{BFMint}\Large\parbox{0.88\textwidth}{\RaggedRight\hyphenpenalty=10000\exhyphenpenalty=10000 #3}\par}
  \vfill
  {\color{white}\rule{1.1in}{1pt}\par}
  \clearpage}

\begin{document}
\frontmatter
\begin{titlepage}
\begin{tikzpicture}[remember picture,overlay]
  \fill[BFDeep] (current page.south west) rectangle (current page.north east);
  \shade[top color=BFTeal!25!BFDeep,bottom color=BFDeep]
    ($(current page.north west)+(0,-4.4)$) rectangle (current page.north east);
  \fill[BFGold,opacity=.28] ($(current page.north east)+(-1.1,-1.3)$) circle (2.2cm);
  \fill[BFTeal,opacity=.48] ($(current page.south west)+(1.2,1.1)$) circle (2.7cm);
\end{tikzpicture}
\vspace*{0.65in}
\vspace{0.55in}
{\sffamily\bfseries\color{white}\fontsize{38}{42}\selectfont Blended Finance\par}
\vspace{0.15in}
{\sffamily\color{white}\fontsize{21}{25}\selectfont From First Principles to Practice\par}
\vspace{0.35in}
{\color{BFMint}\Large How public, philanthropic and private capital combine to finance sustainable development\par}
\vfill
{\sffamily\color{white}\large \textbf{Dr. Izzatullah Mustafa}\par}
\vspace{0.13in}
{\sffamily\color{BFMint}2026\par}
\vspace{0.55in}
\end{titlepage}

\clearpage
\thispagestyle{empty}
\vspace*{\fill}
{\small
\noindent\textbf{Blended Finance: From First Principles to Practice}\\
July 2026\\[0.4em]
\textcopyright\ 2026 Dr. Izzatullah Mustafa. All rights reserved.\\[0.8em]

\noindent This textbook is an educational work. It is not investment, legal, accounting, tax or regulatory advice. Transaction terms, market data and policy positions change. Readers should consult the cited primary source and qualified advisers before acting.\\[0.8em]

\noindent Research cut-off: 28 July 2026. Quantitative claims are cited to identified sources and, where material, dated. Illustrative calculations are labelled as such. Case-study targets are distinguished from independently evaluated results.\\[0.8em]

\noindent Typeset in \LaTeX. Diagrams are original unless otherwise stated. Hyperlinks, cross-references, the table of contents and bibliography are active in the digital edition.
}
\vspace*{\fill}

\chapter*{Preface}
\addcontentsline{toc}{chapter}{Preface}
Blended finance is not a product. It is a disciplined method for deciding when scarce public or philanthropic risk-bearing capacity should be used to change the behaviour of commercial capital. That distinction matters. A guarantee can unlock a market, or conceal an unpriced fiscal exposure. First-loss capital can make a new asset class investable, or subsidise investors who would have participated anyway. A high mobilisation ratio can signal efficiency, or weak additionality.

The book therefore follows a progression from finance fundamentals to the development-finance problem and then into execution. It includes a transaction-design sequence, term-sheet anatomy, stress testing, concessionality sizing, mobilisation accounting, impact verification, independent case evidence, answer keys and reusable practitioner templates. It also separates durable principles from dated market observations.

The book is written for finance professionals entering development finance, impact investing, infrastructure, climate finance or catalytic philanthropy; for public officials who must evaluate risk-sharing proposals; and for students who want the finance explained without losing the development purpose.

\section*{How to use this book}
\addcontentsline{toc}{section}{How to use this book}
The book has six parts. Parts I and II establish the language of cash flow, risk and institutions. Parts III and IV move from instruments to transaction execution. Part V asks whether a structure is legitimate and effective. Part VI applies the framework to sectors, cases and the 2026 frontier.

Each chapter contains learning objectives, evidence notes, worked examples, practitioner cautions, visual models, key takeaways and review questions. Try the calculations before reading the answer key in Appendix~\ref{app:answers}. For transaction work, use the templates in Appendices~\ref{app:termsheet}--\ref{app:diligence}.

\enlargethispage{5\baselineskip}
\begin{tcolorbox}[
  colback=BFLightGold,
  colframe=BFGold,
  title={\sffamily\bfseries PRACTITIONER CAUTION \textemdash\ Three different kinds of statement},
  fonttitle=\small,
  top=1mm,
  bottom=1mm,
  before skip=4pt,
  after skip=0pt
]
\begin{itemize}[itemsep=0.05em,topsep=0.1em,parsep=0pt]
  \item \textbf{Fact:} a reported observation tied to a dated source.
  \item \textbf{Illustration:} invented numbers used to teach a mechanism.
  \item \textbf{Judgement:} an interpretation that should be tested against context.
\end{itemize}
Confusing these categories is a common source of weak blended-finance analysis.
\end{tcolorbox}

\tableofcontents
\clearpage
\phantomsection\addcontentsline{toc}{chapter}{List of Figures}
\listoffigures
\phantomsection\addcontentsline{toc}{chapter}{List of Tables}
\listoftables
\chapter*{Abbreviations}
\addcontentsline{toc}{chapter}{Abbreviations}
\begingroup
\scriptsize
\renewcommand{\arraystretch}{0.82}
\setlength{\LTpre}{0pt}
\setlength{\LTpost}{0pt}
\begin{longtable}{@{}p{0.18\textwidth}p{0.74\textwidth}@{}}
\toprule
\textbf{Abbreviation} & \textbf{Meaning}\\
\midrule
\endhead
ADB & Asian Development Bank\\
AfDB & African Development Bank\\
AIMM & Anticipated Impact Measurement and Monitoring\\
BF & Blended finance\\
CAF & Capital Adequacy Framework\\
DAC & Development Assistance Committee of the OECD\\
DFC & U.S. International Development Finance Corporation\\
DFI & Development finance institution\\
E\&S & Environmental and social\\
EAAIF & Emerging Africa and Asia Infrastructure Fund\\
EBRD & European Bank for Reconstruction and Development\\
EIB & European Investment Bank\\
EMDE & Emerging market and developing economy\\
EAD & Exposure at default\\
EL & Expected loss\\
FCS & Fragile and conflict-affected situation\\
FFD4 & Fourth International Conference on Financing for Development\\
FX & Foreign exchange\\
GCF & Green Climate Fund\\
GEMs & Global Emerging Markets Risk Database consortium\\
GHG & Greenhouse gas\\
GIIN & Global Impact Investing Network\\
IDA & International Development Association\\
IEA & International Energy Agency\\
IFC & International Finance Corporation\\
IMM & Impact measurement and management\\
IRIS+ & GIIN's impact measurement catalogue and system\\
JICA & Japan International Cooperation Agency\\
JETP & Just Energy Transition Partnership\\
LDC & Least developed country\\
LGD & Loss given default\\
MDB & Multilateral development bank\\
MIGA & Multilateral Investment Guarantee Agency\\
MSME & Micro, small and medium-sized enterprise\\
NPV & Net present value\\
ODA & Official development assistance\\
OECD & Organisation for Economic Co-operation and Development\\
PD & Probability of default\\
PIM & Private Investment Mobilisation model\\
PPP & Public-private partnership\\
PSW & IDA Private Sector Window\\
SDG & Sustainable Development Goal\\
SIDS & Small island developing states\\
TA & Technical assistance\\
TCX & The Currency Exchange Fund\\
UN DESA & United Nations Department of Economic and Social Affairs\\
WACC & Weighted average cost of capital\\
\bottomrule
\end{longtable}
\endgroup

\clearpage
\makeatletter\@mainmattertrue\makeatother
\pagenumbering{arabic}
\partopener{I}{Finance before blending}{A blended structure can only be understood after cash flow, risk, claims and capital structure are understood.}

\chapter{Money, time and the correct discount rate}
\learningobjectives{
  \item compute present value, future value and net present value;
  \item match a discount rate to the currency, inflation basis and risk of a cash flow;
  \item distinguish a project's economics from the return required by a particular investor.
}


Every financing decision is a bet about the future made with money valued in the present. The machinery that converts one into the other --- discounting --- is also the machinery blended finance exists to bend.

Finance has one central intuition, and everything else is built on it: money has a time value. A dollar in your hand today is worth more than the promise of a dollar in a year, and not because of impatience. It is worth more for three concrete reasons. First, opportunity cost: today's dollar can be invested and earn a return, so by next year it should have grown. Second, risk: a promised future dollar might not arrive, and the further away and less certain it is, the less it is worth now. Third, inflation: even if it does arrive, it may buy less. Hold these three together and you have the reason capital has a price at all.

\begin{keyterm}{Time value of money (TVM)}The principle that a given sum is worth more the sooner it is received, because of opportunity cost, risk, and inflation. TVM is why interest exists and why future cash flows must be discounted to compare them with money today.\end{keyterm}

\subsection{Interest and compounding}

Interest is the price of time. Lend \$100 at 10\% for a year and you are owed \$110. Leave it a second year and --- if interest compounds --- you earn 10\% not on the original \$100 but on \$110, giving \$121. Compounding is simply interest earning interest, and over long horizons it dominates. A capital sum \(C\) growing at rate \(r\) for \(n\) years becomes \(C(1+r)^n\). That expression, the future value, is the forward gear of finance.

\subsection{Discounting: the reverse gear}

Run the same logic backwards and you get the most important operation in all of finance. If money grows by \(1+r\) each year, then a dollar arriving \(n\) years from now is worth only \(1/(1+r)^n\) today. Converting future cash into today's money is discounting, and the rate \(r\) you divide by is the discount rate. The discount rate is not a technicality; it is a judgement about opportunity cost and risk, and choosing it is where most of the argument in any valuation actually lives.

\begin{keyterm}{Present value (PV)}The value today of a future cash flow, obtained by discounting: \(\mathrm{PV}=\mathrm{CF}/(1+r)^n\), where \(r\) is the discount rate and \(n\) the number of periods. A stream of cash flows is worth the sum of the present values of each.\end{keyterm}

\begin{worked}{How risk destroys present value}
A project will pay a single lump sum of \$1,000,000 in five years. What is that promise worth today at two different discount rates --- 8\%, appropriate for a safe developed-market project, and 15\%, demanded by investors for a comparable project in a frontier market?

\begin{workedcalc}
PV at 8\% = 1,000,000 \(\div 1.08^5\) = 1,000,000 \(\div\) 1.469 = \workedresult{\$680,600}\par
PV at 15\% = 1,000,000 \(\div 1.15^5\) = 1,000,000 \(\div\) 2.011 = \workedresult{\$497,200}\par
Difference caused by risk alone = \workedresult{\$183,400 (27\%)}
\end{workedcalc}

\workedinsight The cash flow never changed. The only difference is the discount rate --- here used to represent the market's required return for time and risk --- and it wiped out more than a quarter of the value. A central aim of catalytic capital can be to reduce a diagnosed risk premium for the protected investor, where evidence justifies doing so. It does not erase the underlying risk or establish that 8\% is the correct rate for a live transaction.
\end{worked}

\subsection{Net present value and the decision rule}

An investment is an outflow now in exchange for inflows later. Discount every future inflow to the present, add them up, and subtract what you must pay today: the result is net present value. The rule is unforgiving in its simplicity --- undertake the investment if its NPV is positive, reject it if negative, because a positive NPV means the future cash, valued honestly for time and risk, exceeds the cost.

\begin{worked}{A simple NPV}
You invest \$500,000 today in a solar installation that returns \$150,000 a year for four years. At a 10\% cost of capital, is it worth doing?

\begin{workedcalc}
PV year 1 = 150,000 \(\div 1.10^1\) = 136,364\par
PV year 2 = 150,000 \(\div 1.10^2\) = 123,967\par
PV year 3 = 150,000 \(\div 1.10^3\) = 112,697\par
PV year 4 = 150,000 \(\div 1.10^4\) = 102,452\par
Sum of inflows = 475,480; outlay = 500,000\par
\workedresult{NPV = -\$24,520}
\end{workedcalc}

\workedinsight At a 10\% required return the project is marginally value-destroying. Notice, though, how sensitive that verdict is: if a concessional lender let you fund it more cheaply, lowering the discount rate to 7\%, the same cash flows would turn NPV positive. The project did not change; the cost of capital did. That is a preview of the whole book.
\end{worked}

\subsection{The cost of capital}

The discount rate has a real-world name: the cost of capital, also called the required return or hurdle rate. It is the return investors demand for putting money into a given use, given its risk, and it is set by the market, not by the borrower's wishes. Safe, liquid, familiar cash flows carry a low cost of capital; uncertain, illiquid, unfamiliar ones carry a high one. Everything that follows in this book --- the financing gap, the instruments, the arguments --- can be read as a struggle over the cost of capital in places where the market sets it punishingly high.

\begin{keyterm}{Cost of capital (hurdle rate)}The minimum return an investment must earn to be worth undertaking, equal to the return investors could get elsewhere for equivalent risk. Used as the discount rate. A higher perceived risk raises the cost of capital, lowers present value, and can turn a socially valuable project into one no commercial investor will fund.\end{keyterm}

\begin{evidence}{The through-line}A frontier-market project can have excellent underlying economics and still fail the NPV test purely because the risk-adjusted discount rate applied to it is too high. Blended finance is, at bottom, a set of techniques for lowering that discount rate for private investors --- by having someone else absorb the risk that pushes it up. Keep Worked Example 1.1 in mind for the next seventeen chapters.\end{evidence}

\section{Formal notation and rate consistency}
The intuition above can be stated compactly. If \(C_0\) grows at rate \(r\) for \(n\) periods, its future value is
\[
FV_n=C_0(1+r)^n.
\]
The reverse operation is discounting. A future cash flow \(CF_n\) has present value
\[
PV_0=\frac{CF_n}{(1+r)^n}.
\]
For a sequence of cash flows and an initial investment \(I_0\), net present value is
\[
NPV=-I_0+\sum_{t=1}^{T}\frac{CF_t}{(1+r)^t}.
\]
A positive financial NPV means that the cash flows exceed the opportunity cost of capital \emph{for the investor and assumptions represented by \(r\)}. The numerical example above is illustrative; a real cross-country valuation must ensure that cash flow and rate share the same currency, inflation, tax and risk basis.

\section{The rate must fit the cash flow}
A discount rate is not a generic country-risk number. Nominal local-currency cash flows require a nominal local-currency rate. Real cash flows require a real rate. Contracted senior debt cash flows do not carry the same risk as residual equity cash flows. A project's unlevered operating cash flows are commonly discounted at a project or asset cost of capital, while a guaranteed senior tranche should be valued using the risk remaining after the guarantee.

\begin{caution}{Do not say that blending ``makes project risk disappear''}
Blended finance changes the allocation, timing or price of risk. A guarantee may lower the protected lender's required return because the guarantor accepts defined losses. The underlying construction, operating or demand risk still exists and must be borne somewhere.
\end{caution}

\section{Financial NPV and economic NPV}
A commercially negative project can have positive social value because prices omit external benefits such as cleaner air, reduced emissions or improved public health. Development finance should not disguise this difference. The right question is whether a transparent intervention can bridge a documented financial gap while preserving net social benefits.

\begin{figure}[htbp]
\centering
\begin{tikzpicture}[node distance=5mm,every node/.style={font=\sffamily\small,align=left}]
\node[draw=BFDeep,fill=BFMint,rounded corners,text width=.88\textwidth,inner sep=8pt] (econ)
{\textbf{1 \quad Economic case}\hfill Does society gain after all costs, externalities and harms?};
\node[draw=BFTeal,fill=BFVeryLight,rounded corners,text width=.88\textwidth,inner sep=8pt,below=of econ] (fin)
{\textbf{2 \quad Financial case}\hfill Can project cash flows pay market-priced, risk-matched capital?};
\node[draw=BFGold,fill=BFLightGold,rounded corners,text width=.88\textwidth,inner sep=8pt,below=of fin] (blend)
{\textbf{3 \quad Intervention case}\hfill Is support additional, minimal and better than alternatives?};
\draw[-{Latex},thick,BFDeep] (econ.south)--(fin.north);
\draw[-{Latex},thick,BFDeep] (fin.south)--(blend.north);
\end{tikzpicture}
\caption{Three NPVs implicit in a blended-finance decision}
\label{fig:threecases}
\end{figure}
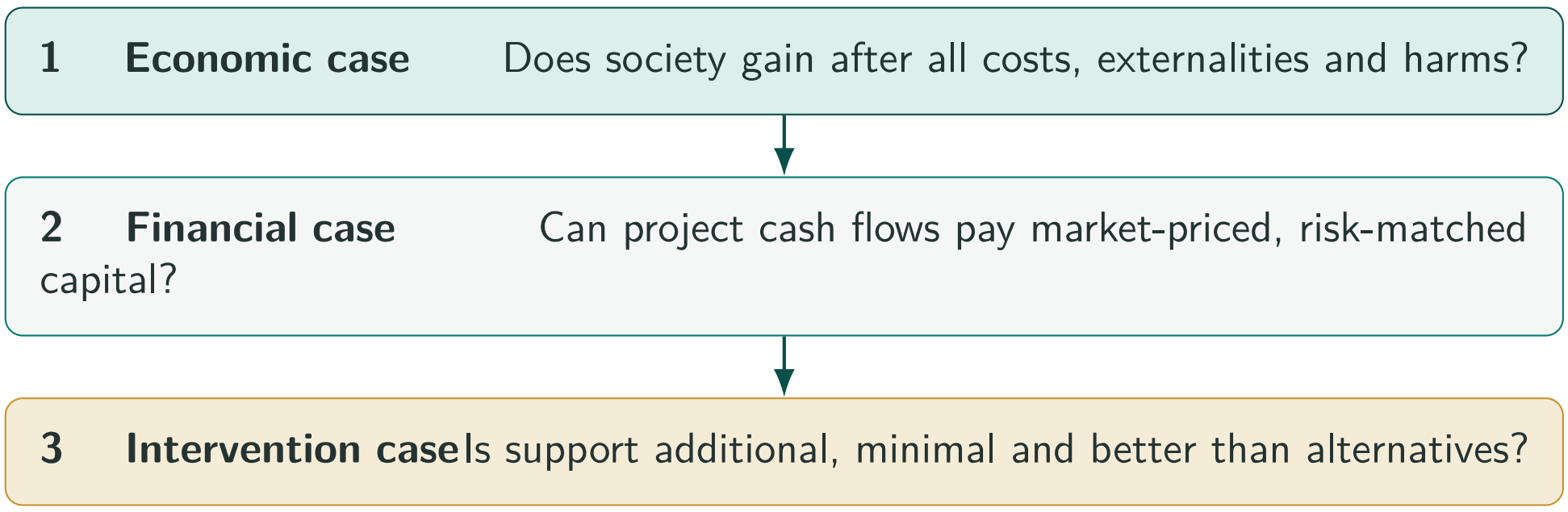

The International Energy Agency finds that the cost of capital for utility-scale solar in many EMDEs is more than twice that in advanced economies. It attributes the gap to broad macro and country risks as well as sector and project risks; it also stresses that risk-mitigation instruments cannot substitute for durable policy, institutional and local-market reform \citep{IEA2024Cost}.

\section{A discount-rate architecture}

A defensible model begins by naming the cash-flow owner. The same asset can have a positive economic net present value (ENPV), a negative project financial net present value (FNPV), and a positive equity NPV after concessional support. These are not competing answers; they are answers to different questions. ENPV converts taxes, subsidies and externalities into economic resource costs and benefits. Project FNPV asks whether operating cash flow services all financing at the required terms. Equity NPV asks whether residual distributions compensate the sponsor for the risk borne.

The discount rate must then be consistent on four dimensions:

\begin{enumerate}
  \item \textbf{Currency.} A dollar cash flow requires a dollar opportunity cost; a local-currency cash flow requires a rate that reflects local inflation, sovereign and market conditions.
  \item \textbf{Price basis.} Nominal cash flows include expected inflation and use a nominal rate. Real cash flows exclude inflation and use a real rate.
  \item \textbf{Risk treatment.} Either risk is reflected in expected cash flows through scenarios and probabilities, or it is reflected in the discount rate. Doing both without reconciliation double-counts risk.
  \item \textbf{Claim.} A project weighted-average cost of capital is not automatically an equity hurdle rate, a public social discount rate or a guarantee-pricing rate.
\end{enumerate}

The Fisher relation provides a useful consistency check:
\[
1+r_{\mathrm{nominal}}=(1+r_{\mathrm{real}})(1+\pi),
\]
where \(\pi\) is expected inflation. It is an identity for converting bases, not a complete method for estimating risk.

\section{From viability gap to public cost}

The minimum grant that makes a project financeable is not necessarily the economically efficient subsidy. Suppose a project has a market-rate FNPV of minus \USD18 million. A grant of \USD18 million paid at financial close closes the arithmetic gap, but the public decision still needs to ask whether procurement is competitive, whether cost estimates are efficient, whether the sponsor retains sufficient risk and whether a cheaper reform or guarantee could solve the same barrier.

For an instrument with future contingent payments, public cost should be measured on an expected present-value basis:
\[
PV_{\mathrm{public}}=C_0+\sum_{t=1}^{T}\frac{p_tL_t+A_t}{(1+r_p)^t},
\]
where \(C_0\) is upfront cash, \(p_tL_t\) is expected claim cost, \(A_t\) is administration and \(r_p\) is an appropriate public discount rate. Unexpected-loss capacity and liquidity should be reported beside this expected value, because a low expected payout can coexist with a severe tail exposure.

\begin{worked}{Subsidised tenor versus subsidised price}
A \USD10 million loan amortising over ten years at 9\% has a different grant equivalent from a ten-year loan at 6\% with a five-year grace period.

\begin{workedcalc}
Step 1: build both contractual payment schedules.\par
Step 2: compare each schedule with the same market benchmark.\par
Step 3: discount every payment difference to the valuation date.\par
\workedresult{Grant equivalent = present value of all benchmark differences}
\end{workedcalc}

\workedinsight Quoting only the coupon conceals the value of grace, maturity and repayment profile. A defensible comparison discloses the benchmark, valuation date and full cash-flow schedule.
\end{worked}

\section{Sensitivity is not a list of arbitrary shocks}

A useful sensitivity analysis begins with causal drivers. Construction delay affects interest during construction and revenue start; a tariff shock affects revenue; depreciation affects hard-currency debt service; an interest-rate shock affects floating-rate claims. A model should show the single-variable effect, a coherent downside case and a break-even value. The break-even tariff, utilisation rate or exchange rate is often more decision-useful than an isolated 10\% shock.

The International Energy Agency's evidence that utility-scale solar financing costs in many emerging and developing economies exceed those in advanced economies by more than a factor of two illustrates why the rate cannot be treated as a universal technology constant \citep{IEA2024Cost}. Country conditions, policy credibility, offtaker quality, currency and contract enforceability enter the financing problem even when the equipment is identical.

\begin{designcheck}
Every investment-committee paper should show the cash-flow owner, currency, nominal or real basis, discount-rate derivation, treatment of inflation and risk, and the reconciliation between economic, project and equity NPV.
\end{designcheck}

\begin{takeaways}
\begin{itemize}
  \item Discounting is a statement about opportunity cost and risk, not a neutral mechanical choice.
  \item Cash-flow currency, inflation and risk must match the discount rate.
  \item Blending reallocates risk; it does not erase the project's underlying uncertainty.
  \item A sound intervention begins with an economic case, a financial gap and a separate concessionality rationale.
\end{itemize}
\end{takeaways}
\begin{reviewbox}
\begin{enumerate}
  \item Why is it invalid to discount local-currency nominal revenue using a real US-dollar rate? \answerref{ans:1.1}
  \item A project has negative financial NPV but strong public benefits. What three tests should precede concessional support? \answerref{ans:1.2}
\end{enumerate}
\end{reviewbox}

\chapter{Debt and expected loss}
\learningobjectives{
  \item explain seniority, security, tenor and amortisation;
  \item calculate expected loss and distinguish it from stress loss;
  \item explain why guarantee design cannot be reduced to a coverage percentage.
}


A loan is a promise to repay, ranked and priced by the risk that the promise is broken. Understanding how that risk is measured --- and who gets paid first when it materializes --- is the foundation of everything blended finance does with debt.

Debt is the simplest promise in finance: I give you money now (the principal), and you agree to give it back later with interest. The interest --- the coupon on a bond, the rate on a loan --- is the lender's compensation for time and risk, exactly the price of capital from Chapter 1. The length of the promise is its tenor, and the date the principal is finally due is maturity. Some loans repay principal gradually over their life (they amortize); others pay interest only and return the whole principal at maturity (a bullet). None of this is exotic, but each lever --- a longer tenor, a grace period, a fixed rather than floating rate --- is something a development lender can offer that a local commercial bank often cannot, and we will return to that repeatedly.

\begin{keyterm}{Tenor}The length of time until a loan or bond must be repaid. Long-tenor finance (often 10--20 years) can be essential for infrastructure with slow cash-flow ramp-up, but is scarce in many developing markets. Providing an otherwise unavailable tenor is therefore a common form of DFI value additionality.\end{keyterm}

\subsection{Seniority: the order of the queue}

When a borrower cannot pay everyone, the question that decides who loses money is seniority --- the order in which claims are paid. Senior debt is paid first and is safest; subordinated (or junior) debt waits behind it and is paid only if money remains. Debt can also be secured against specific assets, giving the lender a claim on collateral, or unsecured, relying only on the borrower's general promise. Seniority is the single most important concept to carry forward from this chapter, because the entire architecture of blended finance is an argument about who volunteers to stand at the back of the queue.

\begin{keyterm}{Subordination}A contractual agreement that one claim ranks behind another for repayment. Subordinated capital absorbs losses first and is therefore riskier and more expensive --- which is precisely why placing cheap, risk-tolerant public capital in the subordinated position can make the senior position safe enough for commercial investors.\end{keyterm}

\subsection{The price of a promise: credit risk}

A lender's central worry is default --- the borrower failing to pay as agreed --- and the loss it causes. Practitioners decompose that worry into three measurable pieces. The probability of default (PD) is the chance the borrower fails within a given period. The loss given default (LGD) is the fraction of the exposure the lender actually loses after any recovery from collateral or restructuring. The exposure at default (EAD) is how much is at risk when it happens. Multiply them and you get the expected loss --- the average loss the lender should budget for.

\begin{keyterm}{Expected loss (EL)}The probability-weighted average loss on a credit exposure: EL = PD \(\times\) LGD \(\times\) EAD. Lenders price loans to cover expected loss plus a margin for unexpected loss and profit. When perceived PD and LGD are high --- as they are, rightly or wrongly, for frontier markets --- the required interest rate climbs until many borrowers are priced out entirely.\end{keyterm}

\begin{worked}{Expected loss and the interest rate it forces}
A bank considers a \$10,000,000 loan to a company in a frontier market. It estimates a 6\% annual probability of default and, given weak collateral and slow courts, a 60\% loss given default.

\begin{workedcalc}
EAD = \$10,000,000\par
PD = 6\%; LGD = 60\%\par
Expected loss = \(0.06 \times 0.60 \times 10{,}000{,}000\)\par
\workedresult{Expected loss = \$360,000 per year (3.6\%)}
\end{workedcalc}

To break even, the loan must earn its funding and operating costs plus 3.6\% just to cover expected loss --- before capital charges and profit. If those other components total an illustrative 10--12 percentage points, the all-in rate would be roughly 14--16\%. That range is an assumption for this example, not a consequence of expected loss alone.

\begin{workedcalc}
Guarantee coverage = 50\% of loss\par
Effective LGD = 30\%\par
\workedresult{Guaranteed expected loss = \$180,000 (1.8\%)}
\end{workedcalc}

\workedinsight The guarantee halves expected loss and can reduce the sustainable interest rate by several points. No cash changes hands unless default occurs, yet the loan becomes viable. That contingent risk transfer is credit enhancement.
\end{worked}

\subsection{Ratings and the investment-grade line}

Because no institution can analyse every borrower from first principles, many investors use credit ratings as one input to credit risk. The boundary between investment grade (roughly BBB--/Baa3 and above) and speculative grade is operationally important. Some pension and insurance mandates prohibit sub-investment-grade debt; others permit it with tighter limits or higher capital charges. Ratings therefore influence eligibility and price, but they do not replace due diligence or operate as a universal permission rule.

\begin{keyterm}{Investment grade}The rating band around BBB--/Baa3 and above. Crossing this threshold can widen the eligible investor base, although mandate, jurisdiction, capital treatment, liquidity and concentration constraints still apply.\end{keyterm}

\begin{evidence}{Connection to prior finance concepts}Everything in this chapter is ordinary credit analysis. One important blended-finance mechanism appears when a development-mandated party accepts first loss or provides a guarantee on terms a commercial provider would not offer, to achieve an additional development outcome. That party may be a government, foundation or concessional window. Other blended structures instead use grants, technical assistance, outcome payments or market-rate catalytic participation. In every case, the credit mechanics and the additionality test must be stated explicitly.\end{evidence}

\section{From expected loss to stress loss}
Credit analysis commonly decomposes one-period expected loss:
\[
EL=PD\times LGD\times EAD,
\]
where \(PD\) is probability of default, \(LGD\) is loss given default and \(EAD\) is exposure at default. Expected loss is an average, not a worst case. Capital and first-loss protection are usually calibrated to a distribution of losses under stress, not merely to expected loss.

The guarantee illustration above assumes a highly creditworthy guarantor pays exactly half of every net loss promptly. A live analysis must instead model the cap, deductible, coverage period, exclusions, recovery sharing, claim timing, currency and guarantor default risk.

\section{The investment-grade threshold is not universal}
Credit ratings summarise an agency's opinion of credit risk. The boundary around BBB--/Baa3 is operationally important, but institutional-investor rules differ. An insurer may be permitted to hold sub-investment-grade debt but face a higher capital charge; a pension mandate may prohibit it; a local investor may evaluate the asset under a different regime. ``Investment grade'' is therefore a useful gate, not a universal permission slip.

\begin{figure}[htbp]
\centering
\begin{tikzpicture}[x=.88cm,y=0.76cm,every node/.style={font=\sffamily\small}]
\fill[BFCoral] (0,0) rectangle (9,1);
\fill[BFGold] (0,1) rectangle (9,2);
\fill[BFBlue] (0,2) rectangle (9,3);
\fill[BFDeep] (0,3) rectangle (9,4);
\node[white,font=\sffamily\bfseries] at (4.5,3.5) {Senior debt: paid first, loses last};
\node[white,font=\sffamily\bfseries] at (4.5,2.5) {Mezzanine / subordinated debt};
\node[white,font=\sffamily\bfseries] at (4.5,1.5) {Equity / junior capital};
\node[white,font=\sffamily\bfseries] at (4.5,.5) {First-loss or catalytic overlay};
\draw[-{Latex},thick] (9.4,3.9) -- (9.4,.1) node[midway,right,align=left]{cash paid\\top down};
\draw[-{Latex},thick] (-.4,.1) -- (-.4,3.9) node[midway,left,align=right]{losses allocated\\bottom up};
\end{tikzpicture}
\caption{A generic capital stack and its two waterfalls}
\label{fig:stack}
\end{figure}
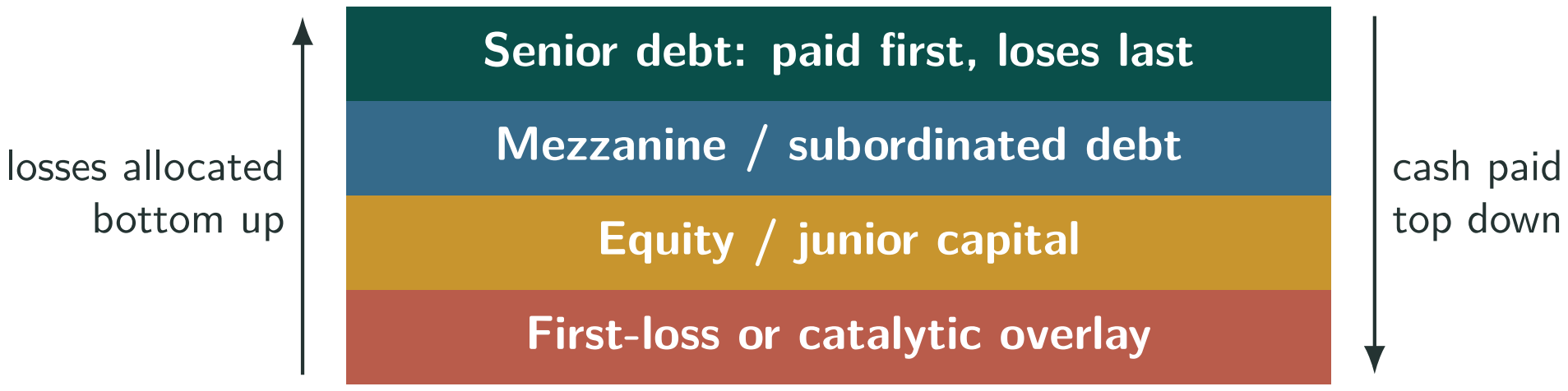

\section{Claims, not labels, determine risk}

Debt and equity are families of claims. A deeply subordinated shareholder loan with payment-in-kind interest may behave more like equity than a senior loan. Preferred equity with a fixed redemption right may behave more like debt than ordinary shares. The analysis should therefore map cash-flow priority, maturity, security, voting rights, cure rights, conversion features and loss absorption rather than rely on the instrument name.

For credit claims, expected loss is only the beginning:
\[
EL=PD\times LGD\times EAD.
\]
Probability of default must match the horizon and definition of default. Loss given default depends on collateral value, enforcement time, seniority, cure and recovery costs. Exposure at default changes as a facility draws and amortises. A guarantee that covers 50\% of principal does not necessarily halve expected loss if it excludes accrued interest, currency movements, restructuring costs or particular causes of default.

\section{Expected loss, unexpected loss and liquidity}

Expected loss should normally be priced or provisioned. Unexpected loss is the adverse deviation around that expectation and requires capital or risk-bearing capacity. Liquidity risk is separate: even a solvent guarantor can face concentrated cash calls before recoveries arrive. A robust guarantee model therefore reports:

\begin{itemize}
  \item expected annual and lifetime claims;
  \item stressed claims under correlated macroeconomic and sector shocks;
  \item timing of claims and recoveries;
  \item maximum probable exposure and available liquid resources;
  \item concentration by country, sector, intermediary and obligor;
  \item exclusions, claim procedures and dispute risk.
\end{itemize}

The 2025 IEG guarantee evaluation approach paper identified 434 World Bank Group guarantee projects over FY2015--24, with MIGA dominating value and project count. The large portfolio and limited completed evaluation coverage make transparent claims and outcome data essential before capital efficiency is inferred from face value alone \citep{IEG2025Guarantees}.

\section{Correlation defeats superficial diversification}

A portfolio of 500 small loans is not necessarily diversified. Borrowers may share the same rainfall pattern, commodity price, electricity tariff, bank funding source or foreign-exchange exposure. Default correlation tends to rise in downturns, precisely when a first-loss facility is called. Portfolio design should therefore combine obligor limits with common-factor stress tests.

\begin{worked}{A portfolio guarantee}
A lender originates \USD40 million across 2,000 eligible loans. A guarantee covers 50\% of each eligible loss after a 2\% first-loss amount retained by the lender, subject to a 10\% portfolio cap.

\begin{workedcalc}
Naive exposure = \(50\% \times\) \USD40m = \USD20m\par
Contractual cap = \(10\% \times\) \USD40m\par
\workedresult{Maximum public face exposure = \USD4m}
\end{workedcalc}

\workedinsight Expected claim cost still depends on portfolio loss, recoveries, timing and eligibility. If the lender relaxes underwriting because losses are shared, the realised distribution can differ from the historical book.
\end{worked}

\section{Incentives survive in documentation}

Risk allocation affects behaviour before and after default. The originator should retain meaningful exposure, service loans to a defined standard and report restructurings. Eligibility criteria should prevent substitution of an existing low-risk book merely to obtain protection. A guarantee should define when the lender must pursue recoveries, how later recoveries are shared, and whether claims can be denied for underwriting or reporting breaches.

\begin{caution}{Coverage is not risk removal}
Protection changes who bears a defined loss. It does not eliminate construction failure, weak demand, fraud, currency depreciation or social opposition. Any risk left outside the contract remains with the project, borrower, lender, user or public sector.
\end{caution}

\begin{takeaways}
\begin{itemize}
  \item Expected loss prices an average; stress loss sizes resilience.
  \item Guarantee coverage only becomes meaningful after the contract mechanics are modelled.
  \item Ratings are important, but investor constraints are mandate- and jurisdiction-specific.
\end{itemize}
\end{takeaways}
\begin{reviewbox}
\begin{enumerate}
  \item Why is \(EL\) insufficient for sizing a first-loss tranche? \answerref{ans:2.1}
  \item Name five guarantee terms that can prevent ``50\% coverage'' from halving the lender's LGD. \answerref{ans:2.2}
\end{enumerate}
\end{reviewbox}

\chapter{Equity, capital structure, WACC and project finance}
\learningobjectives{
  \item read a capital structure as a set of claims and incentives;
  \item calculate an illustrative weighted average cost of capital;
  \item distinguish corporate finance, project finance and fund finance.
}


Equity is ownership: the last claim to be paid, the first to absorb loss, and the only one with unlimited upside. It is also the original first-loss cushion --- the idea blended finance borrows and hands to the public purse.

If debt is a promise, equity is ownership. An equity holder does not lend the company money to be returned; she buys a share of the company itself, and with it a claim on whatever remains after everyone else has been paid. That word --- after --- defines everything about equity. Equity is the residual claim: employees, suppliers, and lenders are paid first, and the owners keep what is left. In a good year, what is left can be enormous, and the equity holder captures all of that upside. In a bad year, what is left can be nothing, and the equity holder is wiped out before any lender loses a cent.

\begin{keyterm}{Equity}An ownership claim on a business or asset, ordinarily ranking behind debt for distributions and absorbing losses before senior claims. Ordinary equity retains residual upside and usually requires a higher return than debt issued by the same enterprise.\end{keyterm}

\subsection{The equity cushion}

Because equity absorbs losses first, it functions as a cushion protecting the debt above it. Consider a \$100 asset financed with \$30 of equity and \$70 of debt. If the asset's value falls by 20\%, to \$80, the entire \$20 loss is borne by the equity, which shrinks from \$30 to \$10; the \$70 of debt is still fully covered. The lender's safety was manufactured by the equity holder's willingness to stand in front of the loss. The thicker the equity cushion, the safer the debt --- which is exactly why lenders demand a minimum equity contribution before they will lend at all.

\begin{worked}{Equity as the first-loss layer}
An asset worth \$100 is financed with \$30 equity and \$70 senior debt. Trace how declining asset value affects each party.

\begin{workedcalc}
Asset -10\% \(\rightarrow\) value 90 \(\rightarrow\) equity 20; debt \workedresult{100\% safe}\par
Asset -30\% \(\rightarrow\) value 70 \(\rightarrow\) equity \workedresult{0 (wiped out)}; debt covered\par
Asset -40\% \(\rightarrow\) value 60 \(\rightarrow\) debt recovers \workedresult{86 cents per dollar}
\end{workedcalc}

\workedinsight Equity absorbs the first 30\% of losses before the lender is affected. In Chapter 5 the same picture reappears with a junior tranche in place of equity; in Part III that layer is filled by a development agency accepting downside for a public purpose.
\end{worked}

\subsection{Why equity is expensive}

Since ordinary equity is a residual, first-loss claim, investors normally require a higher expected return than holders of senior debt in the same business. Owners earn through distributions and changes in the value of their stake. Both are residual, which makes equity returns volatile. Contractual features can blur the categories: preferred equity may behave more like debt, while deeply subordinated or payment-in-kind debt may behave more like equity.

\begin{keyterm}{Cost of equity}The return required for holding the residual ownership claim. It is normally higher than senior-debt cost for the same enterprise because of subordination and volatility. A concessional equity claim can lower the private financing hurdle, but the foregone return is a subsidy that should be measured.\end{keyterm}

\begin{evidence}{The through-line}Equity is the naturally occurring first-loss tranche of the corporate world, supplied by owners who want the upside. Blended finance asks a different question: what if someone would take the first-loss position without demanding the upside --- because their return is measured in megawatts or vaccinated children rather than dollars? That single move turns the equity cushion from a tool for owners into a tool for development, and it is the reason the rest of this book exists.\end{evidence}



Stack the instruments in order of who bears loss and you get the capital structure --- a ladder from safe, cheap senior debt down to risky, expensive equity. Blended finance is painted on exactly this canvas.

One law governs the whole of investing: to be persuaded to bear more risk, investors demand more expected return. This risk--return tradeoff is not a moral claim but a market fact, and it lets us line up every financing instrument on a single ladder. At the top sits senior debt --- first paid, best protected, lowest return. Below it, subordinated or mezzanine debt accepts a later claim for a higher rate. At the bottom sits equity, first to lose and last to be paid, demanding the highest return of all. This ordered ladder is the capital structure, or capital stack, and reading it fluently is the core skill of Part I.

\begin{keyterm}{Capital structure (the stack)}The full set of claims financing an asset or company, ranked by seniority and therefore by risk and required return: senior debt, then subordinated/mezzanine debt, then equity. Losses climb the ladder from the bottom; cash flows are paid from the top down.\end{keyterm}

Repayment priority runs from the senior claims downward, whereas loss absorption runs from equity upward. Every later chapter reuses this shape. In blended finance, the ordering remains conventional; what changes is the identity and purpose of the investor occupying the loss-absorbing layers.

\subsection{Leverage}

Because debt is cheaper than equity, financing with more debt and less equity can amplify the return on the equity that remains --- this is leverage. A project earning 10\% on its assets but paying only 6\% on its debt hands the surplus to equity holders, magnifying their return. The same mechanism magnifies losses on the way down, which is why leverage is powerful and dangerous in equal measure, and why regulators cap how much of it banks and insurers may take.

\subsection{The weighted average cost of capital}

If a project is financed by several layers, its overall cost of capital is the weighted average of the cost of each --- the WACC. Because the layers have different costs, the mix matters: shifting the structure toward cheaper capital lowers the WACC, and a lower WACC (a lower discount rate, from Chapter 1) raises the value of every future cash flow.

\begin{worked}{WACC, and what cheap junior capital does to it}
A project is financed with 70\% senior debt at 6\% and 30\% equity at 15\%.

\begin{workedcalc}
WACC = \((0.70 \times 6\%) + (0.30 \times 15\%)\)\par
\workedresult{WACC = 4.2\% + 4.5\% = 8.7\%}
\end{workedcalc}

Now a public agency injects a concessional junior layer: 60\% senior debt at 6\%, 20\% commercial equity at 15\%, and 20\% concessional capital at 2\%.

\begin{workedcalc}
WACC = \((0.60 \times 6\%) + (0.20 \times 15\%) + (0.20 \times 2\%)\)\par
\workedresult{WACC = 3.6\% + 3.0\% + 0.4\% = 7.0\%}
\end{workedcalc}

\workedinsight The cost of capital falls from 8.7\% to 7.0\%, not because the project improved, but because one layer accepts a below-market return. That transfer can turn a marginal NPV positive, but the subsidy must still be measured and justified.
\end{worked}

\subsection{Diversification}

A final principle will matter enormously later. When many risky exposures whose fortunes are not perfectly correlated are pooled, the portfolio is less risky than its average part, because good and bad outcomes partly cancel. Diversification is why a fund of fifty frontier loans can be safer than any single one, and --- combined with the tranching of Chapter 5 --- why a senior claim on such a pool can sometimes be rated investment grade even when no individual loan could be. Pooling and slicing are the two great risk-shaping tools, and blended finance uses both.

\begin{keyterm}{Diversification}The reduction in overall risk achieved by pooling exposures whose outcomes are imperfectly correlated. It underpins funds and securitisation: a diversified pool has a more predictable loss rate than its individual assets, which is what makes a safe senior tranche possible.\end{keyterm}

\section{Beyond a mechanical WACC}
Capital structure determines who supplies capital, who controls decisions, who receives cash first and who bears loss. A simplified pre-tax weighted average cost of capital is
\[
WACC=w_d r_d+w_e r_e,
\]
with market-value weights \(w\) and required returns \(r\). A standard after-tax corporate formulation uses \(w_d r_d(1-T)\), but tax shields, grants and concessional claims require transaction-specific treatment.

\begin{worked}{Cheap junior money does not make risk vanish}
Suppose 70\% senior debt costs 7\% and 30\% equity requires 16\%.

\begin{workedcalc}
Initial WACC = \((0.70 \times 7\%) + (0.30 \times 16\%)\)\par
\workedresult{Initial WACC = 9.7\%}\par
\medskip
Revised mix = 70\% senior at 7\%, 20\% equity at 16\%, 10\% junior at 2\%\par
\workedresult{Mechanical revised WACC = 8.3\%}
\end{workedcalc}

\workedinsight The constant-price assumption is a teaching device. In reality the senior rate, equity requirement, control rights, tax treatment and project behaviour may change. The subsidy is a transfer from the concessional provider and should be measured, disclosed and justified.
\end{worked}

\section{Three financing containers}
\begin{table}[htbp]
\caption{Corporate, project and fund finance}
\begin{tabularx}{\textwidth}{@{}p{0.2\textwidth}YYY@{}}
\toprule
& \textbf{Corporate finance} & \textbf{Project finance} & \textbf{Fund finance}\\
\midrule
Primary recourse & Operating company & Ring-fenced special-purpose vehicle & Portfolio and fund documents\\
Repayment & Enterprise cash flow & Contracted project cash flow & Distributions and asset exits\\
Key risk & Business and balance sheet & Construction, offtake, operations, country & Manager, pipeline, portfolio, liquidity\\
Typical blended use & Growth capital, on-lending & Infrastructure and energy & Aggregation for institutions\\
\bottomrule
\end{tabularx}
\end{table}

Project finance is particularly important because risk is allocated through contracts: engineering and construction agreements, offtake contracts, concessions, insurance, reserve accounts and direct agreements. A guarantee should cover the risk held by the party best able to control or absorb it. Covering every risk indiscriminately weakens incentives and wastes public capacity.

\begin{designcheck}
For each material risk, ask: Who controls it? Who can bear it? Who currently holds it? What evidence prices it? What happens after mitigation expires?
\end{designcheck}

\section{WACC is an output of a financing system}

The familiar expression
\[
WACC=w_dr_d(1-T)+w_er_e
\]
is useful only when its inputs are internally consistent. Weights should reflect the capital structure being valued; debt cost should reflect currency, tenor and risk; the tax shield should be legally usable; and equity cost should reflect the residual volatility after debt. A subsidised loan can mechanically lower WACC, but this does not prove value creation. It may simply transfer value from the concessional provider to existing shareholders.

Adjusted present value (APV) is often clearer for blended transactions. APV values the project as if all-equity financed, then adds separately the value of tax shields, concessional terms and other financing effects. This separation makes the public contribution visible and avoids embedding it invisibly in a blended discount rate.

\section{Project finance is contract-based credit}

In corporate finance, lenders rely on the diversified cash flows and balance sheet of the company. In project finance, a special-purpose vehicle owns the asset and lenders rely primarily on a defined set of project contracts and accounts. Limited recourse does not mean no recourse: sponsors commonly provide completion support, cost-overrun commitments, equity-first funding, warranties and undertakings.

A lender asks whether the contracts jointly create a credible cash-flow machine:

\begin{itemize}
  \item construction contract allocates delay, performance and cost-overrun risk;
  \item operating agreement defines availability and cost standards;
  \item offtake or concession agreement defines volume, price, indexation and payment;
  \item land, permits and interconnection rights are valid and durable;
  \item insurance covers insurable events without unfinanceable exclusions;
  \item direct agreements allow cure or replacement before key contracts terminate.
\end{itemize}

\section{Coverage ratios and cash traps}

Debt-service coverage ratio is a period measure:
\[
DSCR_t=\frac{CFADS_t}{\text{principal}_t+\text{interest}_t}.
\]
Loan-life coverage ratio compares the present value of cash available through final debt maturity with outstanding debt. Project-life coverage extends the cash-flow horizon to the end of the project. These ratios answer different questions and depend on the definition of cash flow available for debt service (CFADS).

A financing model should also show reserve accounts, distribution tests and cash sweeps. A project can meet a minimum annual DSCR yet face refinancing risk at maturity. Conversely, a temporary low DSCR may be manageable if a properly funded reserve covers the shortfall and the underlying cash flow recovers.

\begin{worked}{Sizing debt from the downside case}
Assume base-case annual CFADS of \USD15 million, downside CFADS of \USD11 million and a minimum downside DSCR of 1.30.

\begin{workedcalc}
Base-case debt service = \USD15m \(/\ 1.30 =\) \USD11.54m\par
Downside debt service = \USD11m \(/\ 1.30\)\par
\workedresult{Maximum annual debt service = \USD8.46m}
\end{workedcalc}

\workedinsight Sizing debt from the downside protects lenders but also increases the equity requirement and can change the amount of concessional support under consideration.
\end{worked}

\section{Refinancing is a risk allocation decision}

Mini-perm structures mature before the asset's economic life and assume refinancing after construction or ramp-up. They can reduce initial pricing but transfer interest-rate, market-access and valuation risk to the project. A blended provider should not treat expected refinancing proceeds as certain. The model needs a refinancing DSCR, assumed tenor, interest rate, fees, market window and a fallback if refinancing does not occur.

\begin{designcheck}
The capital structure should be tested under construction delay, cost overrun, operating underperformance, interest-rate increase, currency depreciation and refinancing failure. Each stress should identify the party that bears the first loss and the point at which public support is called.
\end{designcheck}

\begin{takeaways}
\begin{itemize}
  \item WACC is useful only when its weights, cash-flow basis and tax assumptions are coherent.
  \item A concessional layer changes distribution and incentives as well as price.
  \item Vehicle choice determines recourse, governance, reporting and the relevant risk analysis.
\end{itemize}
\end{takeaways}
\begin{reviewbox}
\begin{enumerate}
  \item Why can a mechanical fall in WACC overstate the economic benefit of concessional capital? \answerref{ans:3.1}
  \item Compare the central credit question in corporate finance with that in project finance. \answerref{ans:3.2}
\end{enumerate}
\end{reviewbox}

\chapter{Tranching, pooling and credit enhancement}
\learningobjectives{
  \item allocate losses through a tranched structure;
  \item explain diversification, correlation and attachment points;
  \item distinguish funded and unfunded credit enhancement.
}


Pool cash flows, slice them into ranked tranches, and add a cushion of first-loss capital or a guarantee: you can manufacture a safe security from risky parts. This is the exact machinery of blended finance --- learned first without the development motive.

Chapters 2 through 4 gave us seniority, the equity cushion, leverage, and diversification. This chapter combines them into the technique that structured finance has used for forty years and that blended finance adopts wholesale: tranching. Take a pool of cash-flow-producing assets --- mortgages, car loans, or emerging-market project loans --- and instead of financing it with a single class of claim, carve the claims into layers, or tranches, of differing seniority. Cash flows are distributed from the top down and losses absorbed from the bottom up, according to a strict contractual order called the waterfall.

\begin{keyterm}{Tranche}One of several layers of claim on a pool of assets, ranked by priority. The senior tranche is paid first and loses last; the junior (first-loss) tranche is paid last and loses first; mezzanine sits between. Tranching redistributes a fixed amount of risk unevenly across investors with different risk appetites.\end{keyterm}

\begin{keyterm}{Waterfall}The contractual order in which a pool's cash is paid out (senior first) and its losses are allocated (junior first). The waterfall is what makes a senior tranche safe: losses must exhaust every layer beneath it before they reach it.\end{keyterm}

\subsection{Why the senior tranche can be safe}

Here is the small miracle. Suppose a diversified pool of frontier loans is expected to lose, say, 4\% in an average year and perhaps 8\% in a bad one. If the bottom 10\% of the structure is a junior tranche that absorbs losses first, then even an 8\% loss never touches the senior tranche --- it is fully absorbed below. The senior claim, protected by both diversification (Chapter 4) and subordination (Chapter 2), can carry a materially higher credit rating than any single loan in the pool, potentially crossing the investment-grade line that institutional capital requires. Tranching does not make risk disappear; it concentrates risk in the junior tranche so the senior can be sold to investors who could never otherwise participate.

\begin{worked}{Who bears the loss in a tranched pool}
A \$100 million pool is financed with a \$10 million junior tranche, a \$20 million mezzanine tranche and a \$70 million senior tranche. First consider an 8\% pool loss.

\begin{workedcalc}
Pool loss = \$8 million\par
Junior = \$10m - \$8m = \workedresult{\$2m remaining}\par
Mezzanine = \workedresult{untouched}\par
Senior = \workedresult{untouched; 100\% principal preserved}
\end{workedcalc}

Now raise the pool loss to 15\% (\$15 million).

\begin{workedcalc}
Junior absorbs first \$10m = \workedresult{wiped out}\par
Mezzanine absorbs next \$5m = \workedresult{\$15m remaining}\par
Senior = \workedresult{still whole}
\end{workedcalc}

\workedinsight The senior tranche takes a loss only after cumulative pool losses exceed 30\%. Tranching has not removed risk; it has concentrated loss below the senior claim so a constrained institutional investor may be able to participate.
\end{worked}

\subsection{Credit enhancement}

Anything that improves the risk profile of a security is credit enhancement, and it comes in two families. Internal enhancement rearranges the deal's own resources: subordination (the junior tranche itself), overcollateralization (backing \$100 of notes with \$110 of assets), and excess spread (the pool earning more interest than it pays out, building a reserve). External enhancement brings in a third party's creditworthiness: a guarantee, insurance, or a letter of credit under which an outside party promises to cover losses up to some limit. A guarantee is especially efficient because it is often unfunded --- no cash is posted unless a loss actually occurs --- so a modest guarantee commitment can support a large amount of lending, as Worked Example 2.1 showed.

\begin{keyterm}{Credit enhancement}Any technique that improves a security's credit quality and rating. Internal: subordination, overcollateralization, excess spread. External: guarantees, insurance, letters of credit from a creditworthy third party. Blended finance is, in large part, the practice of supplying credit enhancement from public or philanthropic balance sheets.\end{keyterm}

\begin{keyterm}{First-loss capital}Capital that occupies the junior tranche and absorbs initial losses before any other investor. It is the most powerful single form of credit enhancement because it directly protects everyone above it --- and, filled by risk-tolerant public capital, it is the signature move of blended finance.\end{keyterm}

\begin{casebox}{Tranching in the development world --- BOAD's DOLI-P transaction}
In 2024 the West African Development Bank (BOAD) completed DOLI-P, a XOF~160 billion securitisation of non-sovereign receivables. The vehicle issued senior, mezzanine and junior tranches. The XOF~28.75 billion mezzanine tranche was rated AA+ on the regional scale and placed with institutional investors, including the Africa Local Currency Bond Fund; BOAD subscribed the other classes. The transaction shows both the promise and the limits of balance-sheet optimisation: it brought an outside investor into a defined risk layer and supported local-market development, but BOAD still retained most of the issued structure. It should therefore be analysed as an early originate-to-share step, not described as a complete transfer of the portfolio's risk \citep{BOAD2024DOLIP,ALCB2024BOAD}.
\end{casebox}

At this point, the financial mechanics are in place: time value and cost of capital; debt, seniority and expected loss; equity as a first-loss cushion; the capital stack and WACC; and tranching, waterfalls and credit enhancement. The next part changes the cast and the purpose. Public or philanthropic actors may occupy the loss-bearing layer, write a guarantee or prepare a pipeline so that commercial capital can finance outcomes the unassisted market would not.

\section{Attachment points and correlation}
A tranche attaching at 10\% and detaching at 25\% begins to lose principal only after portfolio losses exceed 10\%, and is exhausted at 25\%. Pooling is not magic. Diversification reduces risk only when exposures are not perfectly correlated. A portfolio of projects dependent on the same sovereign offtaker, rainfall pattern or foreign-exchange regime may look numerous but remain concentrated.

\begin{keyterm}{Credit enhancement}
\textbf{Internal} enhancement includes subordination, over-collateralisation, excess spread and reserves. \textbf{External} enhancement includes guarantees, insurance and letters of credit. Funded protection places cash or capital into the structure; unfunded protection is a contingent obligation.
\end{keyterm}

\begin{casebox}{Room2Run: capital relief through risk transfer}
Published transaction analysis describes the African Development Bank's 2018 Room2Run reference portfolio as 45 performing loans across 36 obligors. The transaction transferred credit risk without selling the underlying assets. AfDB retained the first-loss and senior pieces; private investors and Africa50 supplied funded mezzanine protection, and the European Commission supplied unfunded protection. The structure sought to release regulatory capital for additional lending. The case is valuable because the attachment points were driven by portfolio loss modelling and rating treatment, not a round first-loss percentage \citep{Mariner2019Room2Run}.
\end{casebox}

\begin{figure}[htbp]
\centering
\begin{tikzpicture}[node distance=10mm and 18mm,every node/.style={font=\sffamily\small,align=center},
box/.style={draw=BFDeep,rounded corners,text width=3.2cm,minimum height=1.05cm,inner sep=5pt}]
\node[box,fill=BFVeryLight] (loans) {1. MDB retains and services\\the loan portfolio};
\node[box,fill=BFLightGold,right=of loans] (risk) {2. A defined loss tranche\\is transferred};
\node[box,fill=BFLightBlue,below=of loans] (headroom) {4. Recognised risk transfer\\releases lending capacity};
\node[box,fill=BFMint,right=of headroom] (investor) {3. Risk investors provide\\protection for a premium};
\draw[-{Latex},thick,BFDeep] (loans)--node[above,font=\sffamily\footnotesize]{reference risk}(risk);
\draw[-{Latex},thick,BFDeep] (risk)--(investor);
\draw[-{Latex},thick,BFDeep] (investor)--(headroom);
\draw[-{Latex},thick,BFDeep] (headroom)--(loans);
\end{tikzpicture}
\caption{The originate-to-share logic of a synthetic securitisation}
\end{figure}
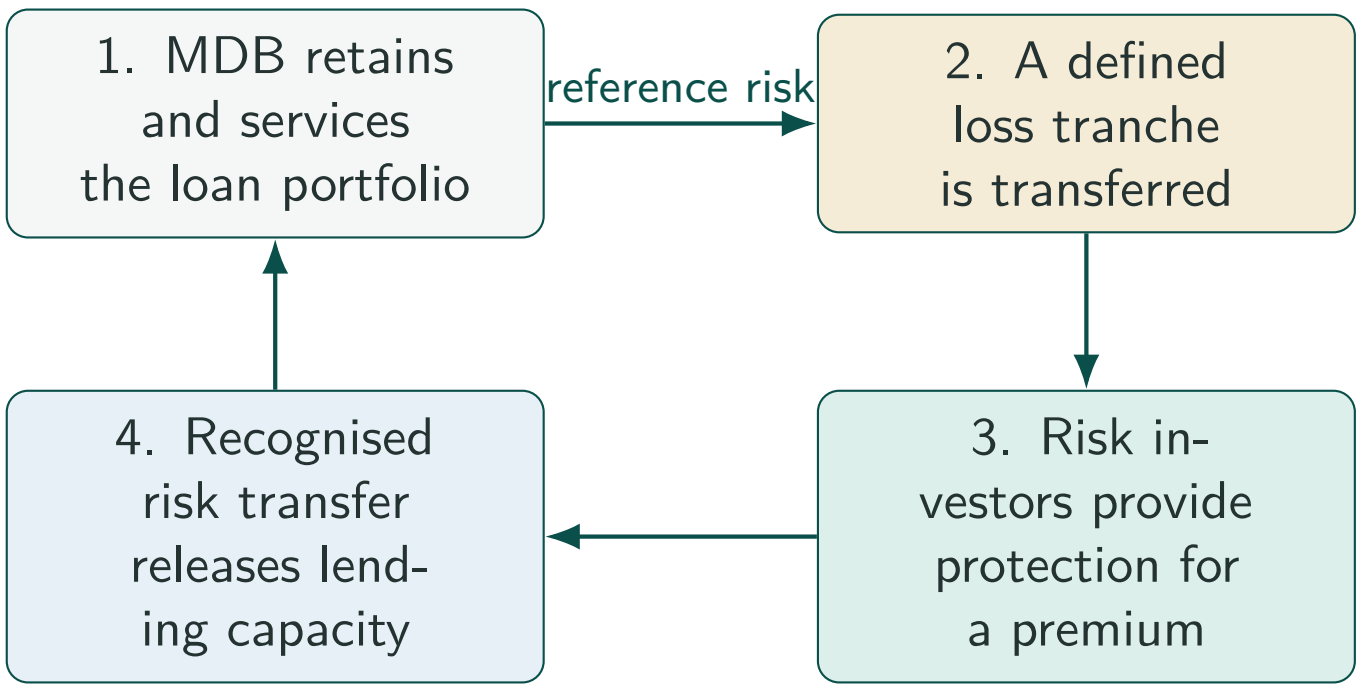

\section{Tranche geometry}

A tranche is defined by an attachment point and a detachment point. A 2--7\% tranche begins to lose when portfolio losses exceed 2\% and is exhausted when losses reach 7\%. Its thickness is 5\% of the reference portfolio. If portfolio loss is \(L\), tranche loss as a share of portfolio principal is:
\[
\min\{\max(L-A,0),D-A\},
\]
where \(A\) and \(D\) are attachment and detachment points. This simple geometry prevents a common error: describing all junior capital as first loss even when another party retains losses below the attachment point.

Subordination can be funded or unfunded. A funded investor contributes cash or eligible collateral that is available for losses. An unfunded guarantor promises to pay after a covered event. The latter introduces counterparty, claim and liquidity risk that must be assessed alongside the credit protection.

\section{From loan data to a loss distribution}

Portfolio modelling requires more than an average default rate. The model should capture borrower concentration, maturity, recovery, sector and geography; distinguish through-the-cycle from point-in-time probabilities; and model dependence among borrowers. Stress testing should include common shocks such as commodity prices, drought, conflict, interest rates or depreciation.

The shape of the loss distribution drives each tranche:

\begin{itemize}
  \item expected losses determine the economically anticipated cost;
  \item tail losses determine the capital required from junior and mezzanine investors;
  \item uncertainty and model risk justify margins, triggers and conservative attachment points;
  \item recovery timing affects liquidity and investor return even if ultimate loss is unchanged.
\end{itemize}

\section{True risk transfer}

Capital relief is only credible if the originator has transferred material risk for a meaningful period and cannot readily reclaim it through side agreements. Documentation should address maturity mismatch, early termination, replenishment, credit events, verification and settlement. The originator should retain enough exposure to preserve underwriting and servicing incentives without retaining so much risk that the transaction fails to achieve its purpose.

Room2Run illustrates the logic. The structure transferred a defined mezzanine slice of an AfDB reference portfolio while AfDB retained the assets and borrower relationships. Published analysis links tranche design to portfolio risk and rating treatment; the transaction reportedly created additional lending headroom rather than directly funding new borrowers on day one \citep{Mariner2019Room2Run}. This distinction matters when measuring mobilisation: risk capital supplied to a reference portfolio and subsequent lending enabled by capital relief are different flows.

\begin{worked}{Loss allocation across three tranches}
Consider a \USD500 million portfolio with a 0--2\% first-loss piece, a 2--8\% mezzanine piece and a senior piece above 8\%.

\begin{workedcalc}
At 5\% loss (\USD25m):\par
\quad first loss absorbs \USD10m = \workedresult{exhausted}\par
\quad mezzanine absorbs \USD15m = \workedresult{\USD15m remaining}\par
\quad senior loss = \workedresult{\USD0}\par
\medskip
At 11\% loss (\USD55m):\par
\quad first loss and mezzanine = \workedresult{exhausted}\par
\quad senior loss = \workedresult{\USD15m}
\end{workedcalc}

\workedinsight Attachment points determine exactly when each investor begins to lose. They should be tested against stressed loss, not selected as comfortable round numbers.
\end{worked}

\section{Pooling creates governance duties}

Investors need continuing access to stratification, arrears, restructurings, defaults, recoveries and covenant compliance. An independent calculation agent may be needed where payouts depend on portfolio tests. Replenishing pools require eligibility and substitution rules so the originator cannot replace maturing assets with weaker loans. Data definitions must remain fixed or changes must be reconciled.

\begin{caution}{Do not confuse notional with capital}
A \USD1 billion reference portfolio is not the same as \USD1 billion of private capital mobilised. Report the protected tranche, funded amount, guarantee exposure, attribution method and any lending headroom separately.
\end{caution}

\begin{takeaways}
\begin{itemize}
  \item Attachment points describe when a tranche begins to lose.
  \item Diversification must be tested against common risk drivers.
  \item Synthetic securitisation transfers risk while assets remain on the originator's balance sheet.
\end{itemize}
\end{takeaways}
\begin{reviewbox}
\begin{enumerate}
  \item A mezzanine tranche attaches at 8\% and detaches at 22\%. What happens at portfolio losses of 5\%, 15\% and 25\%? \answerref{ans:4.1}
  \item Why might 100 loans to solar projects with one state utility fail to diversify credit risk? \answerref{ans:4.2}
\end{enumerate}
\end{reviewbox}

\partopener{II}{The development-finance problem}{Why investable capital does not automatically reach high-need markets, and why no financial structure can substitute for institutions and policy.}

\chapter{The financing gap and the risk-return wall}
\learningobjectives{
  \item interpret financing-gap estimates without treating them as precise invoices;
  \item decompose the cost of capital into base, country, currency, sector and project components;
  \item decide which risks require reform, mitigation, transfer or acceptance.
}

The problem blended finance exists to address is not a literal shortage of money in the world. It is the combination of unmet development need, a limited pipeline of investable projects and a risk--return profile that prevents capital from crossing into particular markets, sectors and stages.

\subsection{A multi-trillion-dollar arithmetic problem}

The United Nations estimates an annual SDG financing and investment gap in developing countries of roughly US\$4 trillion. This is a directional aggregate assembled from sector estimates and assumptions, not an invoice and not a portfolio ready for financing \citep{UNDESA2026FSDR}. It includes needs that require public expenditure or grants as well as activities that may support commercial finance.

\begin{keyterm}{SDG financing gap}
The estimated difference between financing required for specified Sustainable Development Goal outcomes and financing expected under the study's baseline. Its value depends on scope, methodology, prices and time horizon.
\end{keyterm}

Official development assistance is much smaller than the estimated gap and contracted materially in 2025 \citep{OECD2026ODA}. That comparison demonstrates the need to use every appropriate source of finance, but it does not imply that all development needs should be converted into private investments. Domestic revenue, public budgets, regulation, grants, ODA and commercial capital play different roles.

\begin{keyterm}{Official Development Assistance (ODA)}
Flows meeting OECD Development Assistance Committee rules on provider, recipient, development purpose and concessional character. Grant-equivalent and net-cash reporting bases should not be mixed without explanation.
\end{keyterm}

\subsection{The risk--return wall}

An investor's required return reflects base interest rates, inflation, country and currency risk, sector and project risk, illiquidity, transaction cost and portfolio constraints. When the required return exceeds what the project's cash flow can sustain, the project meets a risk--return wall. The correct response begins by decomposing that wall.

\begin{keyterm}{Emerging markets and developing economies (EMDEs)}
A broad analytical grouping whose membership varies by institution and purpose. Country income, market depth, fragility and access to external finance differ widely within the category.
\end{keyterm}

Some risk is genuine and should not be subsidised away: weak governance, unrealistic tariffs, poor construction planning or an incapable sponsor require reform or redesign. Some risk can be mitigated or transferred: currency mismatch, a defined payment obligation or concentrated portfolio loss may be addressed through local-currency finance, a guarantee, insurance or diversification. Some apparent risk reflects thin data or reliance on sovereign ratings as a proxy for asset-level performance.

The GEMs consortium publishes default and recovery experience from participating MDB and DFI portfolios. OECD guidance cites differences between observed private-obligor defaults in these portfolios and sovereign-rating-implied risk in some country groups \citep{OECD2025Guidance}. The evidence can challenge broad-brush perceptions, but it must be interpreted carefully: development institutions select, structure and monitor transactions, and their portfolios are not random samples of all EMDE borrowers.

\begin{keyterm}{Perception premium}
The portion of a required return attributable to uncertainty, limited data, broad country proxies or unfamiliarity beyond the risk supported by relevant asset-level evidence.
\end{keyterm}

\begin{caution}{Do not label every spread a misperception}
Illiquidity, currency convertibility, legal enforcement, regulatory capital and concentration limits can rationally raise the cost of capital even when historical default is moderate. Blended finance should target a diagnosed residual barrier rather than assume the market is simply wrong.
\end{caution}

\subsection{How the cost of capital changes value}

The mechanism is the discounting arithmetic introduced in Part I. A higher discount rate reduces the present value of the same future cash flow. Clean-energy financing costs vary widely across countries, with macroeconomic conditions, base rates and country risk explaining much of the difference \citep{IEA2024Cost}.

\begin{worked}{The same illustrative project at two discount rates}
Consider a project requiring US\$100 million today and producing US\$12 million a year for twenty years. Ignore taxes, inflation and residual value so the example isolates the discount rate.

\begin{workedcalc}
\[
NPV_{7\%}=12\left(\frac{1-(1.07)^{-20}}{0.07}\right)-100
=\workedresult{+\text{US\$27.1m}}
\]

\[
NPV_{15\%}=12\left(\frac{1-(1.15)^{-20}}{0.15}\right)-100
=\workedresult{-\text{US\$24.9m}}
\]
\end{workedcalc}

\workedinsight The cash flows are identical; the financing hurdle changes the investment decision. The example does not prove that 7\% or 15\% is appropriate for a real project. A live appraisal must derive the rate from currency, inflation, capital structure and risk.
\end{worked}

\subsection{From ``billions to trillions'' to a narrower claim}

The Addis Ababa financing agenda popularised the ambition to use public development resources to mobilise much larger pools of private capital. The slogan correctly highlighted scale but encouraged an overly simple interpretation: that financial engineering could convert most development needs into investable assets. A decade of experience shows that mobilisation remains far below the trillions and is weakest where revenue and institutions are most constrained.

The defensible claim is narrower. Public or philanthropic support can be valuable when it changes a specific financing decision, produces development additionality and creates more public value than alternative uses of the same risk or subsidy. A dollar that mobilises several private dollars is not automatically superior to a grant: the conclusion depends on what was financed, whether the private capital was additional, who bore the risk and what outcomes resulted.

The size of the financing gap therefore dictates a portfolio of responses, not a universal leverage target. Policy reform and public finance create the foundations; project preparation turns need into a pipeline; blended instruments address selected residual barriers; ordinary commercial finance should enter without subsidy where it can.

\begin{figure}[htbp]
\centering
\begin{tikzpicture}[x=.88cm,y=.78cm,every node/.style={font=\sffamily\footnotesize}]
\fill[BFLightGold,opacity=.65] (5.7,1.8) rectangle (9.2,4.45);
\draw[-{Latex},thick] (0,0)--(9.7,0) node[right]{risk};
\draw[-{Latex},thick] (0,0)--(0,5.1) node[above,align=center]{required\\return};
\draw[very thick,BFCoral] (0.5,.8) .. controls (4,1.35) and (6.2,3.3) .. (9.2,4.7);
\draw[very thick,BFTeal,dashed] (0.5,1.8)--(9.2,1.8);
\node[align=center,text width=2.7cm] at (7.45,3.0) {financing gap at the available project yield};
\draw[-{Latex},thick,BFDeep] (6.1,4.1)--(6.1,2.15);
\node[align=left,text width=3.1cm] at (2.4,4.15) {
  \tikz\draw[very thick,BFCoral] (0,0)--(.55,0); investor hurdle\\[2pt]
  \tikz\draw[very thick,BFTeal,dashed] (0,0)--(.55,0); project cash yield\\[2pt]
  \(\downarrow\) targeted risk reduction};
\end{tikzpicture}
\caption{The risk-return wall}
\end{figure}
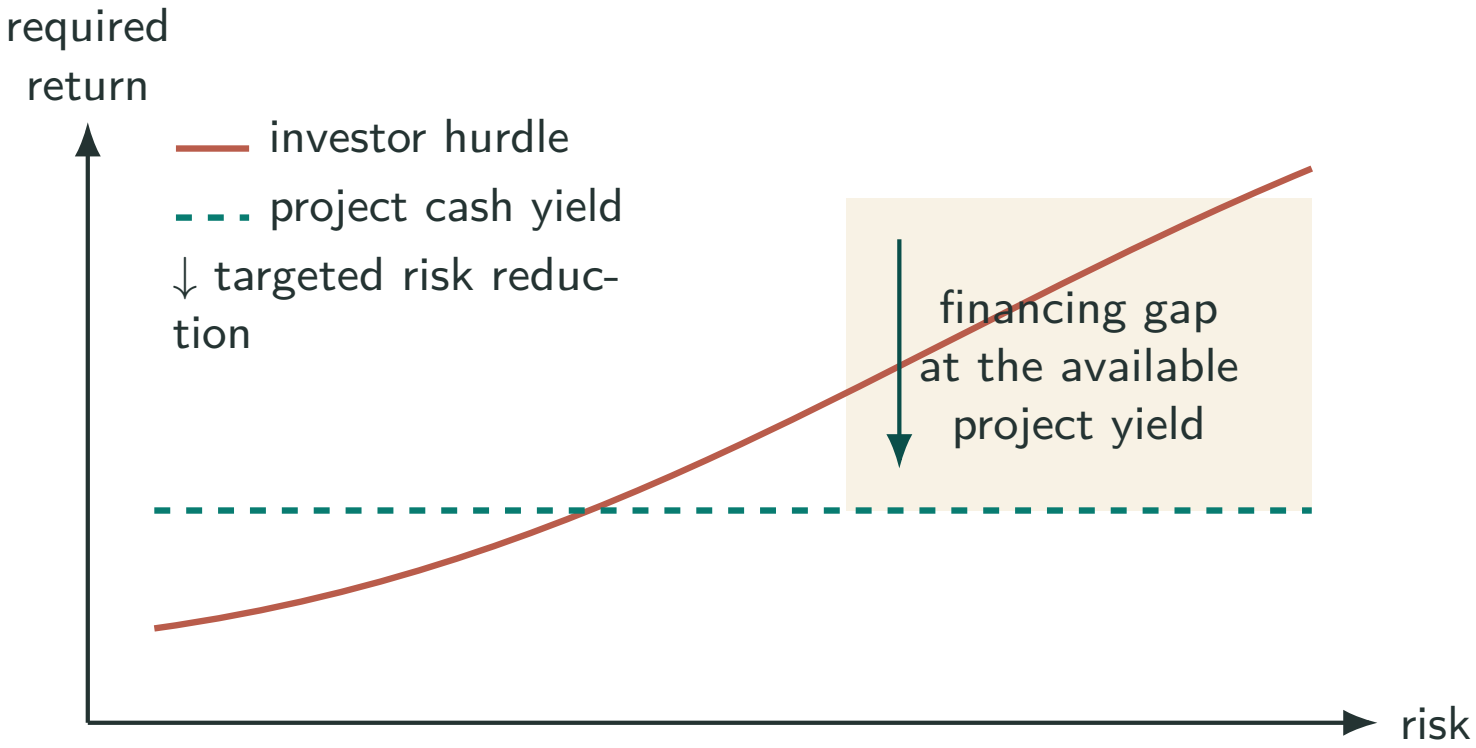

\section{A disciplined risk diagnosis}
\begin{table}[htbp]
\caption{Diagnose before choosing an instrument}
\begin{tabularx}{\textwidth}{@{}p{0.2\textwidth}YYp{0.25\textwidth}@{}}
\toprule
\textbf{Risk layer} & \textbf{Examples} & \textbf{Durable response} & \textbf{Possible transaction tool}\\
\midrule
Macro/country & Inflation, rule of law, convertibility & Policy and institutional reform & Political-risk cover, local currency\\
Sector & Tariff design, licensing, offtaker weakness & Regulation and utility reform & Payment guarantee, liquidity facility\\
Project & Construction, technology, sponsor & Better allocation and due diligence & Completion support, reserves\\
Market & Thin data, small tickets, illiquidity & Data, standardisation, aggregation & Fund, warehouse, securitisation\\
Affordability & Users cannot pay cost-reflective price & Public service policy & Viability-gap grant, outcome payment\\
\bottomrule
\end{tabularx}
\end{table}

The IEA concludes that macro factors and base rates explain much cross-country variation in clean-energy financing cost. Guarantees and hedging can mitigate defined risks, but durable reduction requires stronger institutions, lower and more predictable inflation, credible regulation and deeper domestic markets \citep{IEA2024Cost}.

\begin{evidence}{Perceived and realised risk}
The 2025 OECD guidance reports GEMs statistics for 1994--2023 showing average private-obligor default rates of 6.3\% in low-income countries versus a sovereign-rating-implied 14.2\%, and 4.4\% in lower-middle-income countries versus an implied 14.6\%. This does not prove that every EMDE asset is mispriced: MDB portfolios are selected, structured and monitored differently from the wider market. It does demonstrate that asset-level evidence can challenge sovereign-rating proxies \citep{OECD2025Guidance}.
\end{evidence}

\section{A deeper diagnosis of the financing gap}

A financing gap is an accounting residual, not an investable asset class. It combines projects that could become bankable after a specific risk is corrected, projects that require a continuing subsidy because users cannot pay cost-reflective prices, and public goods for which private repayment is structurally unavailable. The first category may justify blending; the second may require transparent viability-gap funding or outcome purchasing; the third normally belongs in taxation, grants, or public provision. Treating the entire gap as a mobilisation target invites both exaggerated leverage claims and inappropriate financial engineering.

\subsection{From country risk to project cash flow}

The phrase ``country risk'' should be decomposed into transmission channels. Sovereign stress can reach a project through convertibility restrictions, arrears by a public offtaker, currency depreciation, higher refinancing spreads, import-cost inflation, or delayed permits. Each channel affects a different line in the model and suggests a different response. A political-risk guarantee may address expropriation but not an insolvent utility; a liquidity reserve can bridge late payment but cannot repair a tariff that never covers efficient cost.

\begin{designcheck}{The risk-return wall as a sequence}
\begin{enumerate}
  \item Identify the cash-flow shortfall or volatility that blocks investment.
  \item Trace it to a legal, market, technical, institutional, or macroeconomic cause.
  \item Decide whether the cause should be reformed, mitigated, transferred, or retained.
  \item Price the residual risk after intervention.
  \item Test whether the project crosses an actual investor constraint.
\end{enumerate}
If the intervention changes neither expected cash flow nor the distribution of loss, it may improve presentation without improving investability.
\end{designcheck}

The cost-of-capital differential between advanced and emerging markets is also not purely a measure of underlying default probability. Market depth, benchmark scarcity, liquidity, data quality, regulatory capital treatment, and home bias can produce a wedge between perceived and realised risk. The correct response is evidence, standardisation, and market infrastructure where possible---not automatically a larger public loss position. \citeauthor{IEA2024Cost} documents how financing costs materially shape clean-energy economics in emerging markets, illustrating why risk diagnosis is inseparable from sector affordability \citeyearpar{IEA2024Cost}.

\begin{takeaways}
\begin{itemize}
  \item A financing gap measures need; it does not establish a pipeline.
  \item The risk-return wall should be decomposed before it is subsidised.
  \item Transaction tools can bridge residual barriers but cannot sustainably compensate for weak policy and institutions.
\end{itemize}
\end{takeaways}
\begin{reviewbox}
\begin{enumerate}
  \item Why is a \USD4 trillion financing gap not equivalent to a \USD4 trillion investable pipeline? \answerref{ans:5.1}
  \item Classify foreign-exchange volatility as a risk to reform, mitigate, transfer or accept. Why may the answer differ by country? \answerref{ans:5.2}
\end{enumerate}
\end{reviewbox}

\chapter{What blended finance is---and is not}
\learningobjectives{
  \item compare the OECD, Convergence and DFI definitions;
  \item distinguish blended finance from impact investing, PPPs and ordinary co-financing;
  \item state the composite rationale for using concessional resources.
}


Before you can build a blended structure, you must know precisely what the words mean --- and whose meaning you are using.

\subsection{Two canonical definitions}

Few terms in development finance are used as loosely as ``blended finance.'' Two definitions dominate the field, and a professional should learn both because they identify overlapping but different populations of transactions. The OECD Development Assistance Committee centres its definition on the strategic use of development finance to mobilise additional finance toward sustainable development in developing countries. Concessional terms are not a necessary element of that broad definition \citep{OECD2025Guidance}.

\begin{keyterm}{Blended finance}The strategic combination of development, public, or philanthropic capital with commercial capital in a single structure, so that the former mobilises the latter toward development goals.\end{keyterm}

Convergence centres its definition on catalytic capital from public or philanthropic sources used to increase private-sector investment in sustainable development. This is a more structural lens: it asks whether a party deliberately accepts disproportionate risk or return so that commercial investors can participate \citep{Convergence2025State}.

\begin{keyterm}{Catalytic capital}Capital from public or philanthropic sources that deliberately accepts disproportionate risk or a below-market return in order to make a transaction attractive to commercial investors.\end{keyterm}

\begin{keyterm}{Concessional capital}Funding provided on terms more favourable than an appropriate market benchmark---through price, tenor, subordination, return, collateral or risk coverage---for an additional development purpose.\end{keyterm}

The gap between the two is not academic. A market-rate loan from a development finance institution (DFI) sitting alongside a commercial loan can be counted as "blended" under the OECD's mobilisation lens, while many practitioners would not call it blended at all, reserving the term for structures that contain genuinely catalytic or concessional capital.

\begin{caution}{Analytical note}When you encounter a headline blended-finance number, always ask which definition underlies it. An OECD-style mobilisation count and a Convergence-style structural count describe overlapping but not identical universes of deals, and the difference can be large.\end{caution}

\subsection{The core mental model: leverage, not substitution}

Strip away the vocabulary and blended finance rests on a single idea. Concessional and catalytic capital are scarce --- there is far too little grant and public risk-bearing money to fund development directly. So the point is not to substitute public money for private money but to use a small amount of the scarce kind to mobilise a much larger amount of the abundant kind. One dollar of first-loss capital that unlocks four dollars of commercial investment has done more than five dollars spent directly.

\begin{keyterm}{Mobilisation}The additional private commercial capital drawn into a transaction that would not have been committed without the development or catalytic finance; the quantity the OECD definition takes as its central test.\end{keyterm}

This is where Part I pays off. A commercial investor funds a project only when its expected return clears a hurdle rate that compensates for risk (Chapter 1), and only when the deal shows a positive net present value once its cash flows are discounted at that investor's cost of capital (Chapter 4). Many development projects fail this test not because they are bad but because their risk is too high, or too uncertain, for the return on offer. Catalytic capital changes the arithmetic --- absorbing first losses, guaranteeing a floor, or lending long and cheap --- so that the risk-return profile facing the commercial investor improves enough to clear the hurdle. Blended finance, in this sense, is applied cost-of-capital engineering.

\begin{evidence}{Connection to prior finance concepts}A blended structure is just a capital stack with differentiated terms across its tranches, exactly as in Part I, where senior lenders, subordinated debt, and equity each price their own risk. The only novelty is that here one party accepts worse terms on purpose, so that another party will accept terms it otherwise would not.\end{evidence}

\begin{keyterm}{Additionality}The requirement that public or concessional capital achieve something the market would not have financed on its own. A full treatment of how additionality is defined, tested, and abused appears in Chapter 12.\end{keyterm}

\subsection{What blended finance is not}

Because the field borrows language from mainstream finance, blended finance is easily conflated with neighbouring concepts. Impact investing describes an investor's intention to pursue measurable impact alongside financial return; it does not by itself require a multi-party structure. Environmental, social and governance investing applies risk, stewardship or screening considerations to investment decisions; it does not necessarily mobilise capital into an otherwise unfinanceable transaction. A public--private partnership is a procurement and service-delivery arrangement; blended finance may appear in its capital structure, but the two concepts are not synonymous. A concessional loan is below-market finance; it becomes part of a blend only when combined with additional commercial finance toward a development purpose. These distinctions follow the transaction's function rather than its marketing label \citep{OECD2025Guidance,WBG2025Role}.

\subsection{The market in context}

How large is this market? Convergence reported approximately US\$18 billion across 123 transactions in 2024 and approximately US\$249 billion across about 1,350 transactions in its historical dataset. These figures describe the coverage and structural definition of that database; they are not a complete census of every transaction another institution might classify as blended finance \citep{Convergence2025State}. Compared with an annual SDG financing gap measured in trillions of dollars, the market remains small. The relevant policy question is therefore not whether blending can replace public finance, but where replicable structures can address a specific risk or coordination failure without weakening additionality or development impact \citep{UNDESA2026FSDR}.

\section{A composite working definition}
\begin{keyterm}{Blended finance}
For this book: a structured intervention in which development-mandated capital changes risk, return, cost, capacity or coordination sufficiently to mobilise additional commercial finance toward measurable sustainable-development outcomes.
\end{keyterm}

\begin{table}[htbp]
\caption{Adjacent concepts}
\begin{tabularx}{\textwidth}{@{}p{0.23\textwidth}Y Y@{}}
\toprule
\textbf{Concept} & \textbf{Defining feature} & \textbf{Why not automatically blended finance}\\
\midrule
Impact investing & Investor seeks impact with return & No catalytic party or mobilisation is required\\
ESG integration & Environmental, social and governance factors inform investment & It may change selection without mobilising additional capital\\
PPP & Public and private parties allocate project responsibilities & A commercially financed PPP may contain no concessional or catalytic layer\\
Co-financing & Several financiers fund the same transaction & Capital can sit side-by-side without one changing another's participation\\
Concessional finance & Below-market support & It becomes blended only when it mobilises additional commercial finance\\
\bottomrule
\end{tabularx}
\end{table}

\section{The composite rationale}
Positive development impact is necessary but insufficient. Ordinary DFI additionality is also insufficient if the DFI could close the deal on commercial terms. The World Bank/IFC analytical framework separates three propositions: a development rationale, DFI additionality and a residual concessionality rationale \citep{IFC2021WhyHow}.

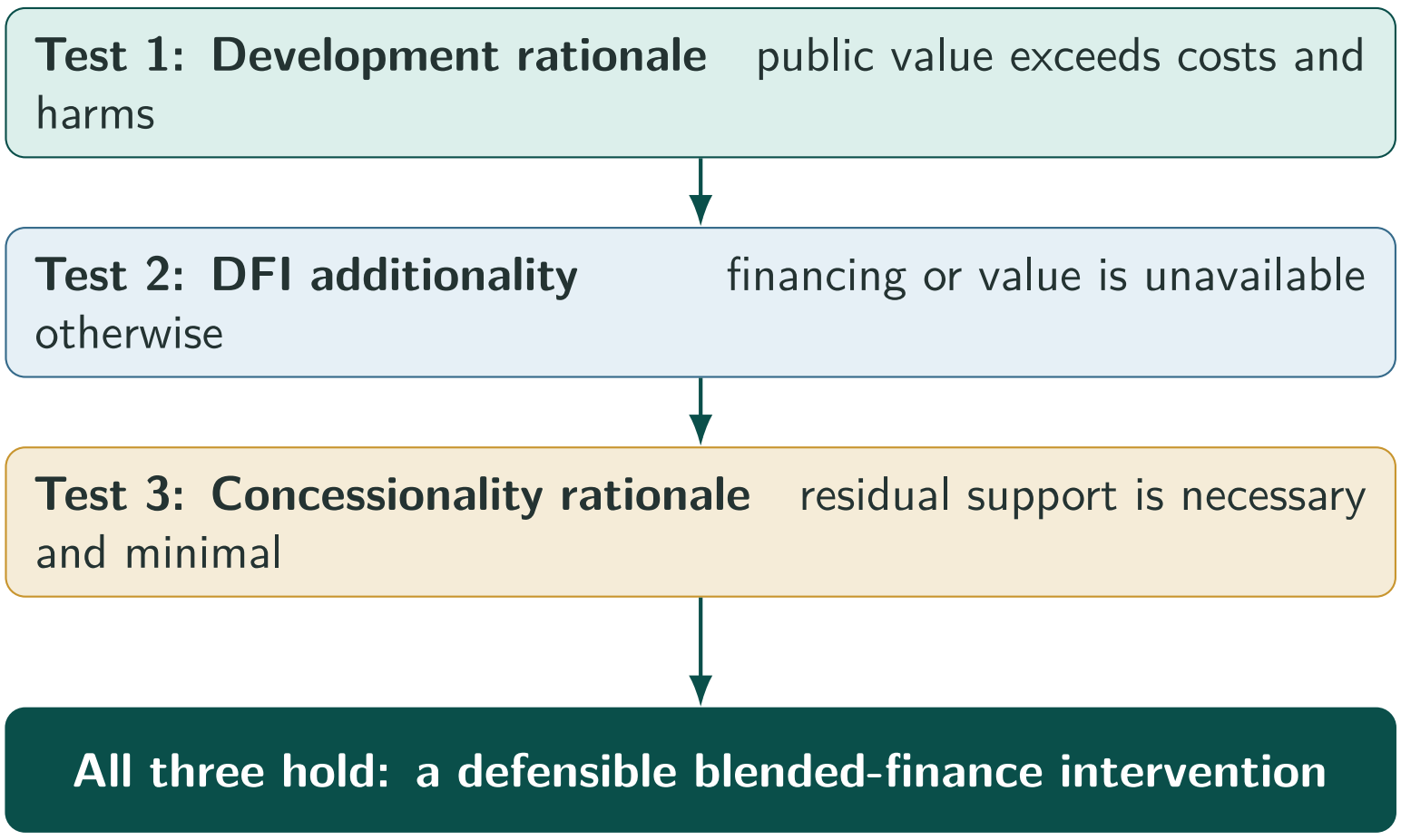
\begin{figure}[htbp]
\centering
\begin{tikzpicture}[node distance=5mm,every node/.style={font=\sffamily\small,align=left},
test/.style={rounded corners,text width=.70\textwidth,minimum height=9mm,inner sep=6pt}]
\node[test,draw=BFDeep,fill=BFMint] (d) {\textbf{Test 1: Development rationale}\hfill public value exceeds costs and harms};
\node[test,draw=BFBlue,fill=BFLightBlue,below=of d] (a) {\textbf{Test 2: DFI additionality}\hfill financing or value is unavailable otherwise};
\node[test,draw=BFGold,fill=BFLightGold,below=of a] (c) {\textbf{Test 3: Concessionality rationale}\hfill residual support is necessary and minimal};
\node[draw=BFDeep,fill=BFDeep,text=white,rounded corners,text width=.70\textwidth,minimum height=9mm,inner sep=6pt,below=8mm of c,align=center] (result) {\textbf{All three hold: a defensible blended-finance intervention}};
\draw[-{Latex},thick,BFDeep] (d)--(a);
\draw[-{Latex},thick,BFDeep] (a)--(c);
\draw[-{Latex},thick,BFDeep] (c)--(result);
\end{tikzpicture}
\caption{All three rationales should hold}
\end{figure}

\begin{caution}{Mobilisation is a means}
A transaction is not good merely because private capital participates. It must create development value after subsidy cost, market distortion, fiscal risk and negative externalities are considered.
\end{caution}

\section{Definition as an accountability boundary}

The boundary around blended finance determines which transactions receive the legitimacy associated with development resources. The 2025 OECD guidance treats blending as a development-finance approach in which development finance is used strategically to mobilise additional commercial finance toward sustainable development, subject to development rationale, additionality, tailored context, partnership, monitoring, and transparency \citep{OECD2025Guidance}. The definition therefore has three cumulative elements: a development objective, an intentional catalytic intervention, and commercial finance that would not participate on comparable terms without it.

Ordinary co-financing is not necessarily blending. A profitable asset financed by a public bank and a commercial bank can be a useful partnership while lacking any catalytic mechanism. Nor is every subsidy blended finance: a public grant that funds a public service without mobilising commercial capital may be excellent development policy but belongs to a different category. Precision protects both categories from being judged by the wrong standard.

\subsection{A counterfactual test}

Ask what would happen without the development-finance intervention. Four answers are possible:

\begin{enumerate}
  \item the same capital would invest on the same terms;
  \item capital would invest, but at smaller scale or shorter tenor;
  \item capital would wait until information, regulation, or capacity improved;
  \item capital would not invest under plausible commercial terms.
\end{enumerate}

Only the last three can support a catalytic claim, and each implies a different instrument. The counterfactual must be documented before approval because, after closing, transaction success makes the original constraint easy to forget.

\begin{caution}{Impact is necessary but insufficient}
A project may have strong climate or social benefits and still fail the blended-finance test if commercial capital was already available. Conversely, a genuinely additional transaction may still be poor policy if its development impact is weak, its subsidy is excessive, or its safeguards are inadequate. Additionality, impact, and minimum concessionality are separate gates.
\end{caution}

The multilateral development banks' 2025 technical note emphasises that blending should address specific barriers while preserving commercial sustainability and avoiding unnecessary distortion \citep{WBG2025Role}. This is why the definition functions less like a marketing label and more like an accountability contract.

\begin{takeaways}
\begin{itemize}
  \item Definitions differ mainly in the breadth of development and commercial capital counted.
  \item Catalytic intent is not enough; additional commercial participation and development purpose must be evidenced.
  \item The case for the project, the DFI and the concession are three separate propositions.
\end{itemize}
\end{takeaways}
\begin{reviewbox}
\begin{enumerate}
  \item A profitable toll-road PPP has public land and private debt but no catalytic intervention. Is it blended finance? \answerref{ans:6.1}
  \item Why can a highly impactful project fail the concessionality-rationale test? \answerref{ans:6.2}
\end{enumerate}
\end{reviewbox}

\chapter{The ecosystem and the recipient-country lens}
\learningobjectives{
  \item map actors by mandate, risk capacity and accountability;
  \item explain why local capital and country ownership matter;
  \item identify principal-agent tensions in a blended transaction.
}


Blended finance is a coalition product, and to read a deal you must first read the people in it, each ranked by how much return they can afford to give up.

In Part I you learned to build a capital structure: senior debt, mezzanine, junior equity, each priced to its risk. This chapter changes the question. Instead of asking what a security costs, we ask who is willing to hold it, and why. Blended finance is a coalition product. Several parties, each with a different goal, agree to sit in one structure, and a deal only closes when every seat is filled by a party whose motive matches the risk and return that seat carries. Learning to read those motives is the practical skill of this chapter.

\subsection{The objective function is the unit of analysis}

In corporate finance you can usually assume a single goal: maximise the risk-adjusted return to the owners. Development finance breaks that assumption. The parties around the table optimise for different things. Some want financial return, some want measurable social or environmental outcomes, some want a blend of the two, and a few pursue outcomes almost regardless of return. Economists call the thing a party maximises its objective function. Read the objective function first, and the rest of a party's behaviour follows: what risk it will hold, what return it will accept, and where in the stack it will sit. The most useful way to line the actors up is by a single variable: how much return each can afford to surrender. We call that tolerance concessionality, the willingness to accept a below-market, or even negative, financial return in exchange for a nonfinancial goal. Some actors can bear a great deal of it; others, by law, can bear almost none. The sections that follow walk the cast from the most flexible capital to the least.

\subsection{Public investors: DFIs and MDBs}

The public backbone of the system is a family of government-owned investors. Two types dominate.

\begin{keyterm}{Development Finance Institution (DFI)}A government-owned investor that channels capital into private-sector projects in developing countries, seeking both development impact and, usually, a real financial return.\end{keyterm}

DFIs are typically bilateral, owned by one country and often deploying part of that country's development budget on commercial-style terms. Examples include FMO (Netherlands), British International Investment, or BII (the UK institution formerly called CDC), the U.S. International Development Finance Corporation (DFC), Proparco (France), DEG (Germany), Norfund (Norway), and FinDev Canada. Because a DFI must eventually recycle its capital, it sits closer to the commercial end of the spectrum than a foundation does. It can accept more risk and a thinner return than a pension fund, but it is not indifferent to losing money.

\begin{keyterm}{Multilateral Development Bank (MDB)}A development bank owned by many governments that lends both to sovereign governments and to the private sector.\end{keyterm}

The multilaterals operate at larger scale and with the convening power of many shareholders. The World Bank Group is the archetype; within it, the IFC is the private-sector arm and MIGA supplies political-risk insurance. Other major institutions include the European Investment Bank (EIB) and the EBRD, alongside the regional banks: the African Development Bank (AfDB), the Asian Development Bank (ADB), and the Inter-American Development Bank (IDB), whose private-sector arm is IDB Invest. For our purposes the private-sector arms matter most, because they are the ones that co-invest alongside commercial money in blended structures.

\begin{caution}{Analytical note}In everyday usage the line between the two terms is blurred. Practitioners often say "the DFIs" loosely to mean all public development investors, multilateral ones included. When precision matters, keep the distinction: one government or many.\end{caution}

\subsection{Flexible money: philanthropy, impact capital, and concessional windows}

At the flexible end sit foundations. Because a foundation's financial return is subordinate to its mission, it can accept below-market terms or even a total loss that a fiduciary investor could not justify. This flexibility makes philanthropy potentially catalytic: a small amount of loss-absorbing or contingent capital can unlock a larger pool of commercial capital. Philanthropic commitments nevertheless remain a small share of the market reported by Convergence, so their influence comes mainly from where and how they are placed rather than from their aggregate volume \citep{Convergence2025State}. Between foundations and the commercial market sit impact investors and specialist fund managers, whose mandates combine measurable impact with financial return. Governments add flexible capital through another channel.

\begin{keyterm}{Official Development Assistance (ODA)}Government-provided development assistance meeting the OECD Development Assistance Committee's eligibility and concessionality rules. ODA can finance grants, technical assistance, concessional windows and other catalytic interventions, but its accounting basis must always be stated \citep{OECD2026Methods}.\end{keyterm}

Some of that aid is routed into finance through concessional windows: dedicated facilities that let an institution lend on soft, below-market terms without impairing its own balance sheet. The World Bank's IDA Private Sector Window (IDA PSW) is the standard example, supplying subsidized capacity that the IFC and MIGA can use to make deals work in the poorest countries. A concessional window, in effect, imports donor flexibility into an institution that would otherwise have to lend on commercial terms.

\subsection{The capital at the far end: institutional investors}

Everything so far exists to reach one destination: the deep pool of private commercial capital.

\begin{keyterm}{Institutional investor}A fiduciary-bound pool of private capital, such as a pension fund, insurer, bank, or asset manager, that must earn a market, risk-adjusted return for its beneficiaries.\end{keyterm}

These investors, among them Allianz, Skandia, CDPQ, GIC, Temasek, and Prudential Financial, control far more money than every DFI, MDB, and foundation combined. But they are bound by fiduciary duty: they manage other people's savings and cannot accept a below-market return to advance someone else's mission. They are, in the language of this chapter, the actors with essentially no tolerance for concessionality. The entire architecture of blended finance exists to present them with a risk-return package they are permitted to accept.

\begin{evidence}{Connection to prior finance concepts}From Part I you can read a capital structure on sight: senior sits above junior, the junior tranche absorbs the first losses, and equity is wiped out before senior debt is touched. The new idea here is subtle but decisive. Which party takes the junior, first-loss seat is determined by its objective function, not by the size of its balance sheet. A small foundation, not a large pension fund, belongs in the first-loss position, because it is the one that can afford to lose. Capacity to bear loss, not capacity to write a check, decides the seating.\end{evidence}

\subsection{The concessionality gradient and a shifting donor map}

Put the actors in order of how much financial return they can surrender and a concessionality gradient emerges. Philanthropic capital may tolerate a complete financial loss in pursuit of mission. Donor-funded concessional windows can accept soft terms for policy outcomes. DFI and MDB own-account capital normally seeks impact alongside capital preservation and a positive return. Impact funds vary by mandate. Commercial banks, insurers and pension funds generally require a market, risk-adjusted return because they invest on behalf of depositors, policyholders or beneficiaries.

A blended structure assigns each actor to the barrier it is best able to address. This is a useful mental model, not a law: a foundation need not always provide first loss, and a DFI can invest in senior debt when its value lies in tenor, signalling, structuring capability or country knowledge. The correct allocation follows the diagnosed constraint and each actor's mandate, using the minimum concessionality required for additionality \citep{OECD2025Guidance,DFI2020Joint}.

The identities of catalytic providers also change over time. Singapore's Financing Asia's Transition Partnership (FAST-P), for example, combines government matching concessional funding with private and development-finance participation. The lesson for practitioners is to read objective functions and contractual terms rather than memorise a fixed roster of institutions \citep{MAS2024FASTP,MAS2025GIP}.

\begin{casebox}{ALT\'ERRA and the new catalytic-provider map}
ALT\'ERRA was launched with a US\$30 billion commitment from the United Arab Emirates and a stated ambition to mobilise substantially more climate finance by 2030. Its structure separates a larger acceleration mandate from a catalytic transformation mandate for underserved markets. In Brookfield's Catalytic Transition Fund, up to US\$1 billion of ALT\'ERRA capital was designed with a capped return to improve the risk-adjusted proposition for other investors. This is analytically more informative than the label ``sovereign climate vehicle'': the capped-return term reveals where and how ALT\'ERRA supplies concessionality \citep{Brookfield2024CTF}.
\end{casebox}

A final group neither invests nor gives but shapes how everyone else behaves: networks, data providers and standard-setters. Convergence tracks a transaction dataset; the Global Impact Investing Network, ODI Global and the Center for Global Development publish methods and evidence; the OECD DAC and the DFI Working Group issue official guidance and principles. Their datasets and definitions are not interchangeable, which is why every market statistic in this book names its source and scope.

A blended transaction is a coalition of actors with different objective functions. Donors and foundations can accept a grant-equivalent loss; DFIs seek impact and capital preservation; fund managers owe contractual duties to investors; commercial banks price credit and liquidity; institutional investors operate under mandates and regulation; governments answer for service quality, fiscal exposure and public value; communities experience the project's benefits and harms.

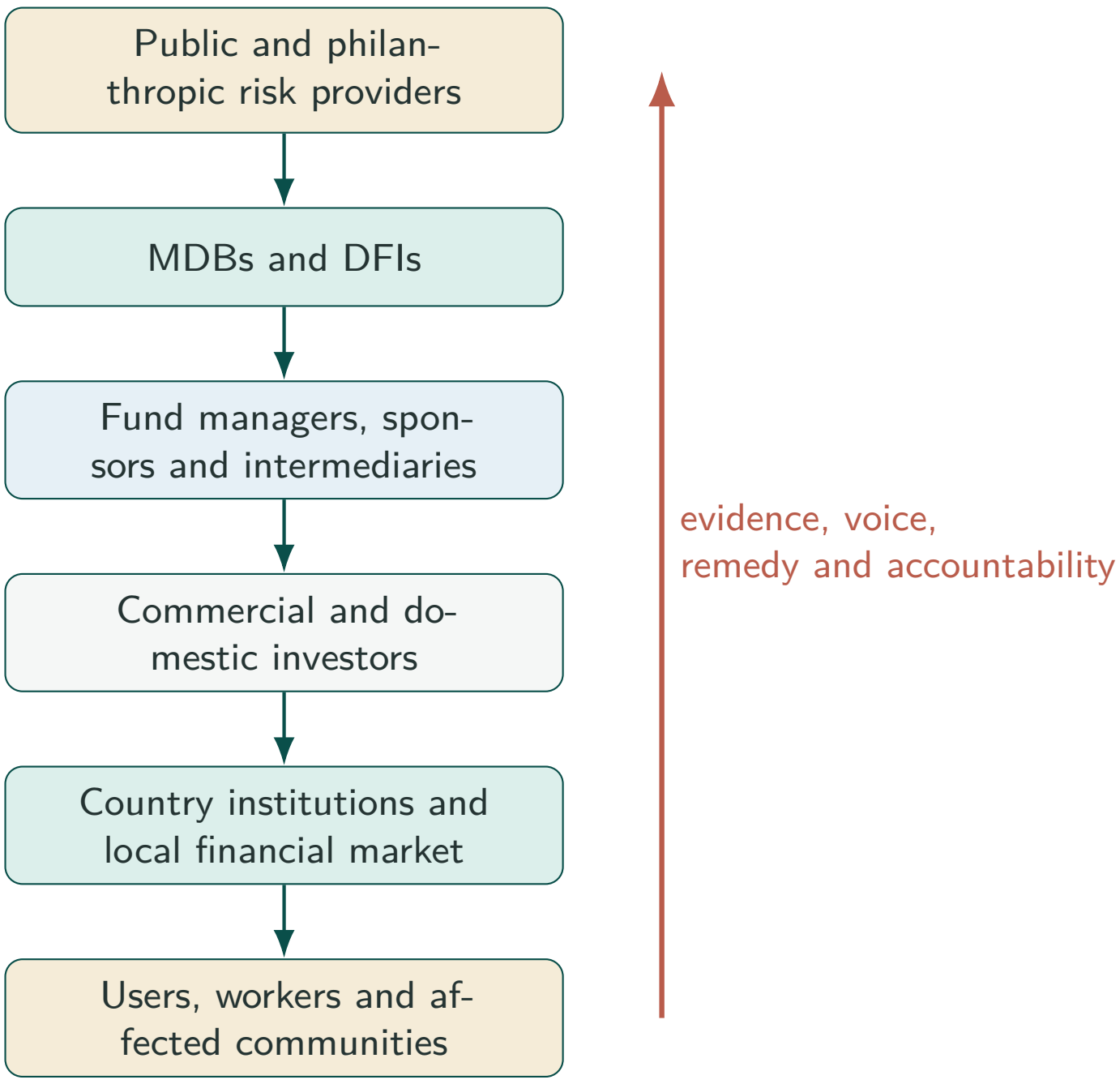
\begin{figure}[htbp]
\centering
\begin{tikzpicture}[node distance=6mm,every node/.style={font=\sffamily\footnotesize,align=center},
actor/.style={draw=BFDeep,rounded corners,text width=4.2cm,minimum height=8mm,inner sep=5pt}]
\node[actor,fill=BFLightGold] (providers) {Public and philanthropic risk providers};
\node[actor,fill=BFMint,below=of providers] (dfi) {MDBs and DFIs};
\node[actor,fill=BFLightBlue,below=of dfi] (mgr) {Fund managers, sponsors and intermediaries};
\node[actor,fill=BFVeryLight,below=of mgr] (market) {Commercial and domestic investors};
\node[actor,fill=BFMint,below=of market] (country) {Country institutions and local financial market};
\node[actor,fill=BFLightGold,below=of country] (people) {Users, workers and affected communities};
\foreach \a/\b in {providers/dfi,dfi/mgr,mgr/market,market/country,country/people}
  \draw[-{Latex},thick,BFDeep] (\a)--(\b);
\draw[-{Latex},very thick,BFCoral] ($(people.east)+(8mm,0)$)--($(providers.east)+(8mm,0)$)
 node[midway,right,align=left]{evidence, voice,\\remedy and accountability};
\end{tikzpicture}
\caption{Capital flows downward; accountability must flow back}
\end{figure}

\section{The concessionality gradient}
Risk tolerance does not map perfectly to labels. A foundation may provide a guarantee rather than a grant. A DFI may invest senior or junior. An impact investor may require market return. The relevant questions are mandate, source of capital, loss capacity, return target, liquidity need and decision rights.

\section{Country ownership is an investment discipline}
Country ownership is not ceremonial consultation. It means alignment with credible national priorities, transparent treatment of contingent liabilities, use of local knowledge, fair allocation of currency and demand risks, and institutional capacity that survives the transaction.

The 2025 OECD guidance places partner-country context, local financial markets and transparency at the centre of good blended finance \citep{OECD2025Guidance}. The 2026 UN report similarly calls for country-led platforms and a shift from leverage alone toward development impact per public dollar \citep{UNDESA2026FSDR}.

\begin{designcheck}
Before approving a structure, ask whose currency it uses, whose law governs it, who bears tariff and demand shortfalls, whether the fiscal authority records contingent exposure, whether local investors were offered a viable role, and whether affected communities can challenge implementation.
\end{designcheck}

\section{Domestic capital}
Local banks, pension funds and insurers can reduce currency mismatch and retain financial capability in the market. Their participation is not automatically easier: local markets may be shallow, duration-constrained or exposed to the same sovereign and sector risks. Blending should build local intermediation rather than simply import foreign capital.

\section{Power, incentives and country ownership}

The ecosystem is not merely a list of institutions. It is a network of principals, agents, beneficiaries, and risk bearers whose incentives are not naturally aligned. Donors may be rewarded for commitments; fund managers for assets under management; lenders for protected volume; governments for visible infrastructure; and investees for low-cost capital. Beneficiaries may carry tariff, displacement, or service-quality consequences without occupying a formal seat at the investment committee.

\subsection{Follow the decision rights}

Country ownership is strongest when national institutions shape problem definition, procurement, currency choice, affordability limits, and monitoring---not when they are invited to endorse a structure designed elsewhere. A practical governance map should identify:

\begin{itemize}
  \item who selects projects and defines eligibility;
  \item who prices concessionality and can reduce it;
  \item who approves exceptions and conflicts;
  \item who bears first loss, contingent liability, and reputational risk;
  \item who receives data and can publish results; and
  \item who represents affected communities and can seek remedy.
\end{itemize}

\begin{evidence}{Recipient-country balance sheet}
A structure can appear inexpensive to an international investor while imposing foreign-exchange, offtaker, or guarantee exposure on the host state. The consolidated public-sector view should include explicit debt, guarantees, termination payments, minimum-revenue undertakings, and any obligation to recapitalise a public utility. A low coupon is not a low public cost if depreciation or contingent liabilities are transferred to taxpayers.
\end{evidence}

Local financial institutions are often treated as distribution channels, yet they can be the durable carriers of underwriting knowledge and local-currency mobilisation. The fact that an estimated 80--90\% of MDB and DFI financing remains denominated in foreign currency highlights the distance between transaction-level capital supply and locally sustainable finance \citep{OECD2025LocalCurrency}. Deepening domestic markets may initially mobilise less headline volume but create more enduring capacity.

\begin{takeaways}
\begin{itemize}
  \item Actor labels are less useful than mandates, constraints and incentives.
  \item Country ownership changes risk allocation, fiscal accountability and market durability.
  \item Local capital can reduce FX mismatch, but may need aggregation, credit enhancement and regulatory reform.
\end{itemize}
\end{takeaways}
\begin{reviewbox}
\begin{enumerate}
  \item Why can a foreign-currency structure with a low headline interest rate be expensive for the host country? \answerref{ans:7.1}
  \item What would distinguish genuine country ownership from post-design consultation? \answerref{ans:7.2}
\end{enumerate}
\end{reviewbox}

\partopener{III}{The structuring toolkit}{Instruments are answers. The difficult work is diagnosing the question precisely enough to choose the smallest effective answer.}

\chapter{The blended capital stack}
\learningobjectives{
  \item map investors to layers by risk-bearing capacity;
  \item distinguish return enhancement from risk reduction;
  \item identify incentive problems created by over-protection.
}


\subsection{The blended capital stack}

Part I taught you to read a capital structure from the top down: senior debt is paid before junior capital, while losses move in the opposite direction. A blended structure can use the same architecture, but the actor map is not fixed. Commercial and institutional investors often occupy senior claims; DFIs and impact investors may invest at several levels; and philanthropic or donor capital may provide first loss, a reserve or a guarantee. The defining analytical question is not whether a familiar label sits in a customary layer. It is whether a development-mandated party accepts a measurable disadvantage or performs a catalytic function that is necessary for additional commercial participation.

Repayment priority still runs from the senior claims downward and loss absorption from the junior claims upward. The architecture is an ordinary tranched waterfall. The development-finance question is which actor occupies each layer, on what terms, and whether the resulting protection is truly necessary to mobilise an additional commercial investor.

\begin{keyterm}{First-loss (junior) tranche}The layer of a capital structure that absorbs the initial losses of the pool before more senior investors are touched. In some blended structures it is filled by development-mandated capital that accepts this downside position to protect the layers above; in others, commercial equity remains first loss and the catalytic support takes another form.\end{keyterm}

\begin{keyterm}{Catalytic first-loss capital (CFLC)}Concessional money --- philanthropy, donor windows, some DFI concessional lines --- placed in the junior position specifically to improve the risk--return profile of the senior tranches and mobilise commercial investors, accepting a below-market or zero return in exchange for that catalytic effect.\end{keyterm}

\begin{evidence}{Connection to prior finance concepts}This is exactly the tranched loss waterfall of Chapter 5. The mechanics of repayment priority and loss absorption have not changed by one comma. We have simply seated an impact-motivated investor in the junior tranche --- an investor willing to be paid last and lose first in return for the development impact the structure unlocks.\end{evidence}

\subsection{The risk--return engine: buying down the tail}

Recall the loss waterfall from Chapter 5: losses strike the junior tranche first, then the mezzanine, and reach senior investors only once the layers beneath them are exhausted. A first-loss cushion therefore does something precise to the senior tranche's risk. For the senior to lose a single dollar, losses must first burn through the entire junior layer. Now bring in expected loss from Chapter 2. The senior tranche's expected loss is the loss it suffers averaged across all possible outcomes. If much of the modelled loss distribution sits below the height of the cushion, the senior's expected loss can fall materially. Only outcomes worse than the cushion can reach the senior investor. That is the engine, but expected loss is not the whole price: tail risk, correlation, uncertainty, liquidity, capital treatment, legal enforceability and investor constraints also matter. A well-sized concessional layer can therefore lower the senior claim's required return without making the asset risk-free.

\begin{keyterm}{De-risking}The use of a concessional layer (or of guarantees) to lower the expected loss and the volatility of loss borne by senior investors, so that the senior claim clears their hurdle rate and can be held at a market price.\end{keyterm}

\begin{worked}{A first-loss cushion and the senior tranche's expected loss}
Consider an illustrative \$100 million diversified loan pool with expected annual loss of about 4\% and a bad-year loss of roughly 8\%. A \$15 million concessional first-loss tranche sits beneath an \$85 million senior tranche.

\begin{workedcalc}
Bad-year pool loss = \(8\% \times \$100m = \$8m\)\par
First-loss cushion = \(15\% \times \$100m = \$15m\)\par
Senior loss = \(\max(0,\$8m-\$15m)\)\par
\workedresult{Senior loss = \$0}
\end{workedcalc}

\workedinsight The junior tranche absorbs the bad-year loss in full. The senior begins to lose only when pool losses exceed 15\%, although rating and investor eligibility must still consider correlation, recovery timing and model risk.
\end{worked}

\subsection{From lower loss to lower cost of capital}

The preceding worked example did not establish a credit rating; it showed only where loss attaches. A live rating and price would require the full loss distribution, correlation, recoveries, legal analysis and liquidity assessment. The next calculation therefore makes a transparent teaching assumption: senior debt can be placed at 6 percent, while commercial equity requires 15 percent. Feeding those assumed costs into the weighted average cost of capital shows the mechanical effect of the capital stack.

\begin{worked}{The cost-of-capital effect}
Start with 70\% senior debt at 6\% and 30\% commercial equity at 15\%.

\begin{workedcalc}
\((0.70 \times 6\%) + (0.30 \times 15\%)\)\par
\workedresult{WACC = 8.7\%}
\end{workedcalc}

Re-cut the project as 60\% senior debt at 6\%, 20\% commercial equity at 15\% and 20\% concessional capital at 2\%.

\begin{workedcalc}
\((0.60 \times 6\%) + (0.20 \times 15\%) + (0.20 \times 2\%)\)\par
\workedresult{Blended WACC = 7.0\%}
\end{workedcalc}

\workedinsight Seating one-fifth of the stack in patient, below-market capital reduces the illustrative WACC by 1.7 percentage points. The reduction is a subsidy, not a disappearance of risk.
\end{worked}

\begin{caution}{Analytical note}To isolate the concessional effect, these figures are pre-tax and illustrative. In a live analysis, use the after-tax cost of debt introduced in Chapter 4; it lowers both numbers but leaves the direction of the effect unchanged.\end{caution}

The point to hold onto --- and it reaches straight back to Chapter 1 --- is that nothing about the project's cash flows has changed. The same revenues, the same costs, the same risks sit in the ground. What changed is the rate at which those cash flows are discounted. Feed 7.0 percent into a marginal net present value that was negative at 8.7 percent, and it can flip positive. The project did not improve; its cost of capital did.

\begin{keyterm}{Crowding-in}Mobilising private capital that would not otherwise have participated. It is a defining test of a blend: the commercial investors the structure attracts must be genuinely additional, not investors who would have come anyway. Its opposite, crowding-out, is the failure the discipline of the next section exists to prevent.\end{keyterm}

\subsection{Minimum concessionality and the discipline of crowding-in}

This engine creates an obligation as much as an opportunity. The purpose of the concessional layer is to bring in private capital that was not otherwise coming --- to crowd it in. A blend succeeds when the commercial investors it attracts are genuinely additional, and it fails, expensively, when scarce concessional money merely subsidizes investors who would have shown up on their own. The opposite error is over-cushioning. A junior tranche larger than required by the evidenced loss threshold wastes concessional capital, flatters returns for commercial investors at donors' expense, and can distort the very market it was meant to build. The discipline that answers both errors is minimum concessionality: use the smallest robust concessional support that still achieves the additional transaction and intended outcome.

\begin{caution}{Analytical note}Chapter 12 covers minimum concessionality and the measurement of crowding-in fully. For now it is enough to see that the risk--return engine is powerful precisely because it can be overused: the same lever that unlocks a good deal can quietly subsidize a deal that needed no help.\end{caution}

\section{Mapping funded and contingent protection}
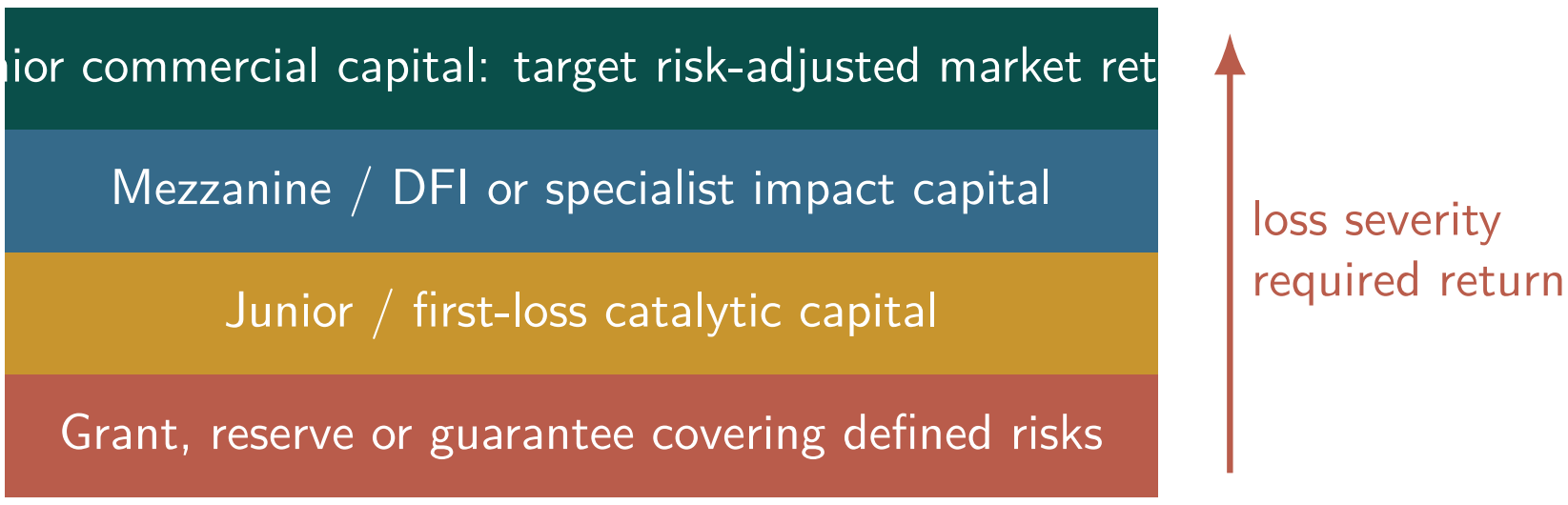
\begin{figure}[htbp]
\centering
\begin{tikzpicture}[x=1cm,y=.85cm,every node/.style={font=\sffamily\small}]
\fill[BFDeep] (0,3) rectangle (8,4); \node[white] at (4,3.5) {Senior commercial capital: target risk-adjusted market return};
\fill[BFBlue] (0,2) rectangle (8,3); \node[white] at (4,2.5) {Mezzanine / DFI or specialist impact capital};
\fill[BFGold] (0,1) rectangle (8,2); \node[white] at (4,1.5) {Junior / first-loss catalytic capital};
\fill[BFCoral] (0,0) rectangle (8,1); \node[white] at (4,.5) {Grant, reserve or guarantee covering defined risks};
\draw[-{Latex},very thick,BFCoral] (8.5,.2)--(8.5,3.8) node[midway,right,align=left]{loss severity\\required return};
\end{tikzpicture}
\caption{Illustrative---not universal---blended capital stack}
\end{figure}

\section{Four mechanisms}
\begin{enumerate}
  \item \textbf{Subordination} changes the order of loss.
  \item \textbf{Guarantee or insurance} transfers defined loss to a third party.
  \item \textbf{Price or return concession} improves economics without necessarily changing loss order.
  \item \textbf{Capacity and design support} changes the probability of success rather than the waterfall.
\end{enumerate}

\begin{worked}{Attachment-point logic}
A \USD100 million diversified loan portfolio has a modelled 10-year cumulative loss distribution. Private investors require protection through the loss level associated with the target rating, estimated at 12\%.

\begin{workedcalc}
Target attachment point = 12\%\par
\workedresult{Initial first-loss estimate = \USD12m}
\end{workedcalc}

\workedinsight This is an initial structural answer, not the final one. The committee must test concentration, correlation, recovery lag, excess spread, model error and whether a competitive process could achieve commitment with less protection.
\end{worked}

\begin{caution}{First loss is not free insurance}
If senior investors retain no meaningful exposure to asset selection, servicing or monitoring, the structure may create moral hazard. Protection should preserve appropriate risk sharing, eligibility rules, covenants, reporting and manager incentives.
\end{caution}

\begin{casebox}{The SDG Loan Fund}
FMO's official project disclosure describes \USD1 billion of Class A institutional capital, \USD111 million of FMO first-loss capital and a \USD25 million unfunded MacArthur Foundation guarantee. The fund intends to invest in roughly 100 FMO-originated loan participations and targets jobs and avoided emissions. These are ex-ante objectives, not yet independently verified outcomes. The official structure implies approximately nine dollars of institutional capital per dollar of FMO first-loss capital; the guarantee should not be described as the only catalytic input \citep{FMO2023SDG,Allianz2023SDG}.
\end{casebox}

\section{Designing the capital stack from loss allocation}

The capital stack should be derived from a loss distribution, not copied from another fund. Begin with the underlying assets: probability of default, recovery timing, correlation, prepayment, currency mismatch, concentration, and operating costs. Then specify which loss states each tranche absorbs and what return compensates its holder.

For a tranche attaching at \(a\) and detaching at \(d\), loss at portfolio loss rate \(L\) is:
\[
\ell(L)=\min\{\max(L-a,0),\,d-a\}.
\]
The formula is simple; estimating the distribution of \(L\) is not. Sparse data, structural breaks, and common exposures can make historical averages falsely reassuring. Stress cases should therefore include correlated defaults, delayed recoveries, and simultaneous currency or offtaker shocks.

\subsection{Return waterfalls are behavioural rules}

A waterfall determines not only who gets paid, but how parties behave before loss. If senior investors receive all cash until a hurdle is met, junior investors may lack cash to fund workouts. If the manager's fee is based solely on committed capital, incentives may favour rapid deployment. If concessional capital cannot vote on mandate changes, it may bear losses without controlling mission drift.

\begin{designcheck}{Capital-stack audit}
\begin{itemize}
  \item Is the junior layer sized from stressed loss, or from an arbitrary percentage?
  \item Does the commercial tranche remain exposed to material loss?
  \item Are fees and carried interest calculated on gross or net performance?
  \item Are reserves available when assets require remediation?
  \item Do replenishment and recycling provisions preserve the original risk budget?
  \item Is the concessional layer reduced when data and performance improve?
\end{itemize}
\end{designcheck}

Risk must be genuinely transferred to qualify as catalytic protection. A guarantee with broad exclusions, slow claim procedures, or an unreliable guarantor may provide less economic protection than its face value suggests. Conversely, a partial guarantee paired with credible workout obligations can preserve lender discipline more effectively than full coverage.

\begin{takeaways}
\begin{itemize}
  \item A capital stack is a distribution of loss, cash flow, control and accountability.
  \item First-loss size should follow a target and a loss distribution, not a customary percentage.
  \item Protection must preserve incentives and be reported as a public or philanthropic cost.
\end{itemize}
\end{takeaways}
\begin{reviewbox}
\begin{enumerate}
  \item Why is ``10\% first loss'' not a sufficient structuring rationale? \answerref{ans:8.1}
  \item How can senior protection create moral hazard, and which terms mitigate it? \answerref{ans:8.2}
\end{enumerate}
\end{reviewbox}

\chapter{The instrument decision tree}
\learningobjectives{
  \item match instruments to return, credit, preparation, currency and affordability barriers;
  \item explain the fiscal cost of funded and unfunded tools;
  \item reject unnecessary instrument stacking.
}


Every chapter so far has pointed toward a single decision: which instrument to use, and why. In Chapter 8 we defined blended finance as the use of catalytic public or philanthropic capital to mobilise private investment; in Chapters 2 and 4 we learned to price risk and read a capital structure. This chapter assembles the toolkit itself. Its central lesson is not a list of products but a habit of mind --- a diagnostic sequence that begins with the barrier, not the instrument.

\subsection{Start with the barrier, not the instrument}

The commonest error in blended finance is to fall in love with an instrument --- a first-loss tranche, a guarantee, a technical-assistance grant --- and then look for a deal to attach it to. The discipline runs the other way. First ask, with precision: what exactly stops commercial capital from financing this on its own? Naming the barrier narrows the candidate instrument set; pricing, incentives, legal feasibility and alternatives must still be tested. A misdiagnosis wastes scarce public money and, worse, can subsidize capital that would have arrived anyway.

The diagnostic rule is to match the instrument to the barrier. If the return gap is the problem --- the risk-adjusted return is too thin for commercial investors --- consider a priced concessional tranche. If a single, identifiable and contractible risk is the dealbreaker --- a covered default event, political interference or an uncertain offtake --- consider a guarantee or insurance. If the borrower or project is not yet investment-ready, test whether technical assistance addresses the binding deficiency. If the transaction is too costly to structure before close, a design-stage grant may be appropriate. In each case, compare the instrument with reform, redesign, ordinary market finance, grants and public provision.

\subsection{The four archetypes}

Convergence groups the field's instruments into four archetypes. Each answers a different barrier, and many transactions combine two or more \citep{Convergence2025State}.

\subsubsection*{1. Concessional capital}
Public or philanthropic investors provide debt or equity on deliberately below-market terms---through a reduced return, longer tenor, subordinate position or greater risk absorption. The instrument should be sized against the financing gap or risk it is intended to address.

\begin{keyterm}{Concessional capital}
Capital carrying a measurable financial advantage relative to an appropriate market benchmark, provided to achieve an additional development purpose.
\end{keyterm}

\subsubsection*{2. Guarantees and risk insurance}
A guarantor agrees to absorb defined losses. The family includes partial credit guarantees, partial risk guarantees and political-risk insurance. Because a guarantee is often unfunded at commitment, it can support a larger reference exposure than an equivalent cash grant. Its economic cost nevertheless includes expected and stress loss, capital, administration and claims liquidity.

\begin{keyterm}{Guarantee}
A contractual commitment to pay after a defined covered event, subject to coverage limits, exclusions, claim conditions and recovery provisions.
\end{keyterm}

\begin{keyterm}{Political-risk insurance}
Cover for specified government-related events such as expropriation, currency inconvertibility, breach of contract or political violence, rather than ordinary commercial underperformance.
\end{keyterm}

Convergence reported that guarantees represented a material and growing share of tracked blended transactions in 2024 \citep{Convergence2025State}. The World Bank Group has also consolidated access to guarantee products across its institutions. These developments support a claim about product direction, not a presumption that every guarantee is capital efficient. Claims experience and public capital allocation must be evaluated alongside face-value mobilisation \citep{IEG2025Guarantees,WBG2025Role}.

\subsubsection*{3. Technical-assistance facilities}
Some projects are sound in principle but not yet investment-ready. Technical assistance can strengthen a borrower's systems, improve underwriting, develop a pipeline or support environmental and social performance. It should have defined outputs, an accountable provider and a plan for the capability to persist after the grant.

\begin{keyterm}{Technical assistance}
Grant-funded expertise or capability-building delivered before or alongside finance to address a specified knowledge, systems, pipeline or implementation constraint.
\end{keyterm}

\subsubsection*{4. Design and preparation-stage grants}
Before a transaction reaches close, someone must pay for feasibility, legal, financial, safeguard and structuring work. A design-stage grant funds this work where the probability of close is too uncertain for commercial finance. Programmes should disclose failed as well as successful designs.

\begin{keyterm}{Design-stage grant}
A grant financing the preparation of a transaction or fund before binding capital commitments exist.
\end{keyterm}

Bridge to Chapter 5. Recall the distinction we drew between internal credit enhancement --- subordination built into the capital stack itself --- and external credit enhancement supplied by a third party. A guarantee is external credit enhancement in its purest form: the guarantor's balance sheet, not the deal's own structure, stands behind the senior investor. The worked example shows precisely how that third-party promise reshapes expected loss.

\begin{worked}{A guarantee reshaping expected loss}
A senior lender considers a US\$10 million loan with a 6\% probability of default (PD) and a 60\% loss given default (LGD).

\begin{workedcalc}
Unguaranteed EL = \(6\% \times 60\% \times\) US\$10,000,000\par
\workedresult{Unguaranteed EL = US\$360,000 (3.6\%)}
\end{workedcalc}

A guarantor covers 50\% of each eligible loss, reducing effective LGD to 30\%.

\begin{workedcalc}
Guaranteed EL = \(6\% \times 30\% \times\) US\$10,000,000\par
\workedresult{Guaranteed EL = US\$180,000 (1.8\%)}
\end{workedcalc}

\workedinsight The guarantee halves the lender's modelled expected loss and can lower the required risk premium. It remains a contingent commitment: no cash moves at closing, but the guarantor must hold capacity for claims if default occurs.
\end{worked}

\subsection{Adjacent tools}

Three further instruments sit just outside the core taxonomy but belong in any practitioner's kit. The first is currency hedging. Many frontier investments earn revenue in local currency while their financing is denominated in hard currency; a devaluation can erase returns even when the underlying project performs. Dedicated facilities such as The Currency Exchange Fund (TCX) provide hedges in currencies for which no commercial market exists, neutralizing a risk that would otherwise be uninsurable.

FX hedging. The use of derivatives or dedicated facilities --- such as The Currency Exchange Fund (TCX) --- to neutralize the risk that local-currency revenues lose value against the hard currency in which financing is denominated.

The second is results-based or outcome finance, in which payment is contingent on independently verified outcomes rather than on inputs or activities. A Development Impact Bond (DIB) applies this logic to a blended structure: an investor funds delivery up front and is repaid, with a return, by an outcome funder only if agreed results are achieved and verified --- shifting delivery risk onto the investor. The third is viability gap funding, a capital grant that bridges the gap between a project's cost and what its users or tariffs can bear. Common in infrastructure, it turns a socially valuable but unbankable project into a financeable one.

\begin{casebox}{FMO's Nasira}
Nasira is a risk-sharing programme managed by FMO and supported by European Commission guarantees and the Dutch government's MASSIF fund. Local financial institutions originate portfolios for underserved MSMEs, including women, young people, migrants and agricultural or rural enterprises. FMO's programme description states that the risk-sharing structure can cover a high proportion of losses after the local institution's first-loss position. This makes verification especially important: evaluation should test whether lenders expanded eligible lending, changed underwriting capability and continued serving the segments after protection declined \citep{FMO2026Nasira}.
\end{casebox}

\begin{figure}[htbp]
\centering
\begin{tikzpicture}[node distance=5mm,every node/.style={font=\sffamily\footnotesize,align=left},
row/.style={draw=BFDeep,rounded corners,text width=.86\textwidth,minimum height=9mm,inner sep=6pt}]
\node[row,fill=BFVeryLight] (r1) {\textbf{1. Is preparation or capability binding?}\hfill Use technical assistance or a design grant.};
\node[row,fill=BFLightBlue,below=of r1] (r2) {\textbf{2. Is a defined risk contractible?}\hfill Use a partial guarantee, insurance or risk sharing.};
\node[row,fill=BFMint,below=of r2] (r3) {\textbf{3. Is tenor or loss absorption binding?}\hfill Consider subordinated debt or junior capital.};
\node[row,fill=BFLightGold,below=of r3] (r4) {\textbf{4. Is there a permanent affordability gap?}\hfill Use a transparent grant or outcome payment.};
\node[row,fill=white,draw=BFCoral,below=of r4] (r5) {\textbf{5. Does no targeted tool solve the cause?}\hfill Reform, redesign, use public provision, or do not finance.};
\foreach \a/\b in {r1/r2,r2/r3,r3/r4,r4/r5}\draw[-{Latex},thick,BFDeep] (\a)--(\b);
\end{tikzpicture}
\caption{An instrument decision tree}
\label{fig:decisiontree}
\end{figure}
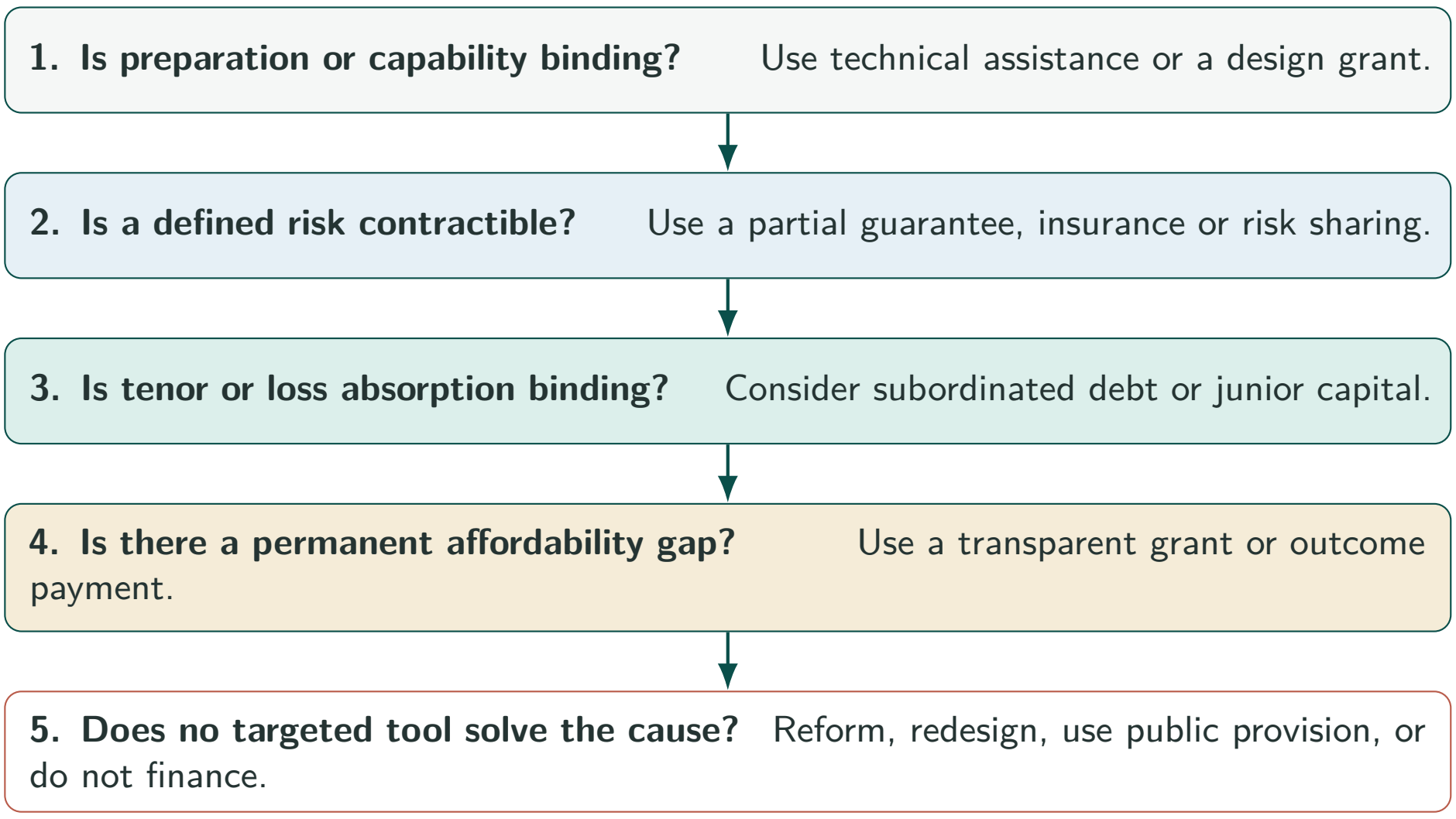

\section{Concessional debt and equity}
Below-market loans can reduce interest cost, lengthen tenor or provide grace periods. Subordinated debt can absorb loss before senior claims. Concessional equity can accept capped or delayed returns. These tools are fully funded: their face value cannot simultaneously support another transaction, although repayments and exits may recycle.

\section{Guarantees and insurance}
Guarantees can be capital-efficient because cash is paid only after a covered event. The correct public cost is not zero. It includes expected payout, unexpected-loss capital, administration, liquidity, concentration, correlation and opportunity cost. A guarantee portfolio must also be stress-tested for simultaneous calls during a crisis.

\section{Technical assistance and design funding}
Technical assistance can improve accounting, operations, E\&S systems, data and pipeline quality. Design grants finance legal, technical and commercial preparation before an investable vehicle exists. Both should have outputs, milestones and an exit path; otherwise they become permanent operating subsidies.

\section{Viability-gap and outcome funding}
Where user revenue cannot support socially valuable infrastructure or services, a capital grant can reduce the asset base that tariffs must remunerate. Outcome payments create a revenue stream after verified results. Neither instrument should obscure the public choice: government or donors are purchasing affordability or outcomes.

\begin{worked}{Compare fiscal cost, not face value}
A \USD20 million concessional loan, \USD20 million first-loss commitment and \USD20 million guarantee have the same face value but different economics.

\begin{workedcalc}
Concessional loan: cash funded today; principal may be repaid.\par
First loss: cash funded today; absorbs loss before other capital.\par
Guarantee: no initial funding; creates a contingent, potentially correlated call.
\end{workedcalc}

\workedinsight Compare present-value subsidy, expected loss, stress loss, liquidity and capital usage. Face value alone cannot identify the cheapest public intervention.
\end{worked}

\section{Instrument choice as constraint matching}

Instrument selection is a constrained optimisation problem: achieve the development counterfactual with the least costly and least distortive intervention. The sequence begins with the constraint, not the available funding window.

\begin{longtable}{P{0.27\textwidth}P{0.29\textwidth}P{0.34\textwidth}}
\toprule
\textbf{Binding constraint} & \textbf{Candidate response} & \textbf{Evidence required}\\
\midrule
Insufficient project preparation & reimbursable grant or technical assistance & preparation budget, milestones, procurement and conversion probability\\
Short tenor or refinancing risk & subordinated debt, take-out facility, or partial guarantee & cash-flow ramp, refinancing market, maturity stress\\
Credit loss uncertainty & partial credit guarantee or risk-sharing facility & default and recovery data, lender retention, claim rules\\
Currency mismatch & local-currency funding, indexed revenue, or swap support & currency of revenue and costs, hedge tenor and tail risk\\
Affordability gap & transparent viability-gap grant or outcome payment & efficient cost, willingness and ability to pay, fiscal incidence\\
\bottomrule
\end{longtable}

\subsection{Compare the instrument with the reform}

Before transferring a risk, ask whether its source can be reduced. A guarantee for persistent payment arrears may postpone utility reform. A subsidised currency hedge may be justified while domestic markets develop, but it should not substitute indefinitely for credible monetary and capital-market policy. Technical assistance is often catalytic when lack of information or capacity is the binding constraint; adding first-loss capital in that situation merely pays investors for a risk that better underwriting could resolve.

\begin{caution}{Contingent liabilities are not free}
An unfunded guarantee uses no cash at signing but creates an option written by the public or philanthropic provider. Its economic cost includes expected payout, capital for unexpected loss, administration, and correlation with fiscal stress. Pricing and reporting should therefore use a present-value or risk-equivalent measure, not zero.
\end{caution}

The decision rule is ``minimum effective intervention,'' not ``minimum face value.'' A small guarantee with poorly aligned coverage may cost more per dollar mobilised than a larger but tightly priced facility.

\begin{takeaways}
\begin{itemize}
  \item Match the tool to a diagnosed barrier; avoid decorative complexity.
  \item Unfunded does not mean costless.
  \item Affordability gaps require an explicit payer, not merely credit enhancement.
\end{itemize}
\end{takeaways}
\begin{reviewbox}
\begin{enumerate}
  \item A creditworthy local bank refuses a new agricultural segment because it lacks data and underwriting capacity. What is the minimum initial intervention? \answerref{ans:9.1}
  \item Why can an unfunded guarantee create greater fiscal stress than a funded grant? \answerref{ans:9.2}
\end{enumerate}
\end{reviewbox}

\chapter{Foreign-exchange risk and local-currency finance}
\learningobjectives{
  \item explain currency mismatch at project and investor level;
  \item compare swaps, forwards, local-currency lending and risk-sharing;
  \item evaluate who ultimately bears devaluation risk.
}

Many EMDE assets earn local-currency revenue while international debt is denominated in dollars or euros. If the local currency depreciates, debt service rises in revenue terms even when the project performs operationally. Passing the risk to users through tariffs may be politically or socially impossible.

\begin{worked}{A simple currency shock}
A project earns 120 million local-currency units and owes \USD10 million annually.

\begin{workedcalc}
At 10 local units/\USD: debt service = 100m; coverage = \workedresult{1.20x}\par
After a 25\% adverse rise in the quoted rate to 12.5 local units/\USD: debt service = 125m; coverage = \(120/125\)\par
\workedresult{Post-shock coverage = 0.96x}
\end{workedcalc}

\workedinsight Nothing changed operationally; the financing currency changed the credit result. The quote convention matters: moving from 10 to 12.5 local units per dollar is a 25\% rise in that quoted rate and a 20\% fall in the dollar value of one local-currency unit.
\end{worked}

\section{The available responses}
\begin{table}[htbp]
\caption{Currency-risk tools}
\begin{tabularx}{\textwidth}{@{}p{0.21\textwidth}YY@{}}
\toprule
\textbf{Tool} & \textbf{Strength} & \textbf{Limitation}\\
\midrule
Local-currency loan & Matches project revenue & Local tenor and liquidity may be scarce or expensive\\
Cross-currency swap & Converts hard-currency liability & Pricing, collateral and long maturity can be prohibitive\\
Forward contract & Fixes specified future exchange & Rollover and liquidity risk; shorter tenors\\
Guarantee / swap-cost subsidy & Makes hedge or local funding affordable & Transfers cost or tail risk to public capital\\
Indexation / tariff pass-through & Places risk on users or offtaker & Affordability and political sustainability\\
Natural hedge & Matches currency through local inputs or portfolio & Rarely complete; correlations change in crises\\
\bottomrule
\end{tabularx}
\end{table}

The IEA notes that commercial hedging is typically available in larger, more liquid middle-income markets, while poorer markets face limited tenor and high cost. TCX pools exposures across currencies, but users still face hedge cost and complexity \citep{IEA2024Cost}. The long-run solution is deeper domestic finance; a subsidised hedge should build toward that objective rather than create permanent dependence.

\begin{designcheck}
Report the unhedged exposure, hedge tenor, collateral calls, basis risk, counterparty credit, subsidy to hedge cost, renewal assumptions and residual FX risk. State explicitly whether government, users, investors or donors bear the tail.
\end{designcheck}

\section{Currency risk beyond the exchange-rate path}

Foreign-exchange risk is a balance-sheet mismatch: cash available for debt service is generated in one currency while obligations are fixed in another. The relevant stress is therefore not simply depreciation, but depreciation combined with the project's ability to raise nominal local revenue, substitute imports, preserve demand, and access convertibility.

A complete hedge-cost comparison includes the forward or swap rate, collateral and margin requirements, counterparty credit, early-termination exposure, liquidity under stress, and the possibility that the hedge matures before the loan. The World Bank, Global Infrastructure Facility, and IMF describe this as an ecosystem problem involving macroeconomic credibility, local markets, project allocation, and risk-sharing rather than a single missing product \citep{WBG2024FX}.

\subsection{Allocate currency risk to the best absorber}

Households are usually poor absorbers of abrupt tariff indexation; governments may be poor absorbers when depreciation coincides with fiscal stress; and private sponsors may not survive unlimited mismatch. The solution can combine several partial absorbers: local-currency debt, inflation-linked tariffs with affordability protection, reserve accounts, limited liquidity support, and a long-tenor hedge.

\begin{worked}{Tail-aware debt-service stress}
Suppose local-currency EBITDA is 150 and foreign-currency debt service is 100 at the initial exchange rate. An adverse exchange-rate movement raises the local-currency cost of debt service by 30\%, to 130, and also increases operating costs by 20, reducing cash available to 130.

\begin{workedcalc}
Tail-aware DSCR = \(130/130 = \workedresult{1.00}\)\par
Loan-only shock = \(150/130 = \workedresult{1.15}\)
\end{workedcalc}

\workedinsight The project has reached distress even though the local-currency cost of debt service rose by less than one third. A model that shocks the loan but not operating costs materially overstates resilience. State the exchange-rate quote explicitly: a percentage rise in local-currency units per dollar is not numerically identical to the percentage depreciation of the local currency under the reciprocal quote.
\end{worked}

The OECD estimates that roughly 80--90\% of MDB and DFI financing is still foreign-currency denominated \citep{OECD2025LocalCurrency}. This makes local-currency mobilisation and domestic institutional investors central to market development, not secondary refinements.

Specialist facilities can intermediate otherwise unavailable long-dated currency risk, but their impact claims should be read together with hedge pricing, subsidy sources, tenor, and realised client outcomes. TCX's institutional impact report provides a transparent example of how one such facility reports currency-risk absorption and market-development activity \citep{TCX2024Impact}.

\begin{takeaways}
\begin{itemize}
  \item Currency mismatch can turn a sound operating asset into a defaulting borrower.
  \item Hedging moves and prices risk; it does not remove system-wide devaluation.
  \item Local-currency finance is a market-development objective as well as a transaction feature.
\end{itemize}
\end{takeaways}
\begin{reviewbox}
\begin{enumerate}
  \item Why may a subsidised long-term swap be preferable to a dollar loan with tariff indexation? \answerref{ans:10.1}
  \item What risks remain after a project executes a currency swap? \answerref{ans:10.2}
\end{enumerate}
\end{reviewbox}

\chapter{Vehicles, aggregation and standardisation}
\learningobjectives{
  \item choose among project vehicles, funds, platforms, bonds and risk-sharing facilities;
  \item explain warehousing and aggregation;
  \item distinguish repeatable components from genuinely standard transactions.
}

The same economic intervention can be housed in different legal vehicles. The choice determines investor eligibility, governance, tax, accounting, reporting, liquidity and transaction cost.

\begin{table}[htbp]
\caption{Vehicle choice}
\begin{tabularx}{\textwidth}{@{}p{0.2\textwidth}YYY@{}}
\toprule
\textbf{Vehicle} & \textbf{Best suited to} & \textbf{Scale advantage} & \textbf{Principal weakness}\\
\midrule
Project SPV & One ring-fenced asset & Contractual risk allocation & Bespoke, concentrated\\
Fund & Portfolio and professional manager & Diversification and repeat investors & Manager and blind-pool risk\\
Risk-sharing facility & Local-bank portfolio & Distribution through existing channels & Attribution and underwriting quality\\
Bond / securitisation & Seasoned, standard cash flows & Capital-market scale and liquidity & Data, rating and standardisation demands\\
Country platform & Policy-linked pipeline across programmes & Coordination and national ownership & Governance and execution complexity\\
\bottomrule
\end{tabularx}
\end{table}

\section{Warehousing}
A sponsor may originate assets before a fund closes, demonstrating pipeline and reducing blind-pool risk. Warehousing creates its own risks: who funds the assets, at what transfer price, under which eligibility rules, and what happens if the fund does not close?

\section{Standardisation without pretending uniformity}
Standardisation can reuse legal documents, data fields, eligibility criteria, reporting and risk-allocation patterns. It cannot make countries, currencies or projects identical. The SDG Loan Fund reportedly took several years to structure; that experience supports describing its components as potentially repeatable, not the transaction as non-bespoke \citep{Allianz2023SDG}.

\begin{casebox}{Climate Investor One: replication has limits}
Climate Investor One bundles development and construction financing for renewable-energy projects. An independent mid-term evaluation reported a \USD930 million facility, 20 contracted projects by March 2023, 15 active projects, several cancellations or stalls, and lower-than-forecast development-fund write-offs at that stage. It found the model relevant and broadly effective, but noted that its complexity and scale limited full replication. This is stronger evidence than an announcement at first close because it reports implementation as well as design \citep{FMO2023CIOEvaluation}.
\end{casebox}

\section{Aggregation without hiding heterogeneity}

Aggregation can reduce transaction cost, diversify idiosyncratic exposure, and create an investable ticket size. It can also conceal weak assets inside a portfolio. The value of a vehicle therefore depends on standardised eligibility and data, independent verification, servicing capacity, and concentration controls.

\subsection{The unit economics of a platform}

A platform should be modelled at two levels. Asset-level cash flow determines credit quality. Vehicle-level cash flow includes management fees, warehousing interest, hedging, legal cost, reserves, taxes, and the timing lag between origination and refinancing. A portfolio of positive-NPV assets can still produce a negative-NPV vehicle if fixed costs are high or deployment is slow.

\begin{designcheck}{Readiness for securitisation or refinancing}
\begin{itemize}
  \item Are asset definitions, contracts, and performance data comparable?
  \item Is legal assignment of receivables enforceable?
  \item Can the servicer report arrears, recoveries, and modifications consistently?
  \item Are obligor, sector, geography, currency, and offtaker concentrations capped?
  \item Does the warehouse have a credible take-out route?
  \item Who provides liquidity if refinancing markets close?
\end{itemize}
\end{designcheck}

Standardisation should focus first on information and process. Identical term sheets imposed across countries can misprice local risk, while a common data dictionary permits comparison without forcing identical contracts. The World Bank's Indonesia Infrastructure Finance Facility illustrates how a platform can use demonstration, institutional development, and a refinancing channel as part of a wider market-building objective \citep{WorldBank2024IIF}.

\begin{takeaways}
\begin{itemize}
  \item Vehicle choice determines which risks can be pooled and which investors can participate.
  \item Warehousing can prove pipeline but creates transfer-pricing and funding risk.
  \item Standardisation should reduce repeated work without suppressing local context.
\end{itemize}
\end{takeaways}
\begin{reviewbox}
\begin{enumerate}
  \item When is a risk-sharing facility preferable to a project-by-project fund? \answerref{ans:11.1}
  \item Why is a standard data schema often more scalable than a standard capital stack? \answerref{ans:11.2}
\end{enumerate}
\end{reviewbox}

\partopener{IV}{From concept to financial close}{A practice-oriented sequence for origination, diligence, modelling, negotiation, documentation and monitoring.}

\chapter{The transaction lifecycle}
\learningobjectives{
  \item move a transaction through eight gated stages;
  \item distinguish early investor engagement from final commitment;
  \item identify where a transaction should stop.
}


Earlier chapters assembled the raw materials of blended finance one at a time: the instruments that shift and share risk, the case for concessional capital, and the investors who supply each layer. This chapter puts those parts in motion. It follows a transaction from its first concept to its final report. The sequence matters, but it is iterative: commercial investors, guarantors, public authorities and managers may test the design several times before the terms can close.

\subsection{The lifecycle of a blended transaction}

Every blended deal travels, in principle, through the same five stages, though the calendar time spent in each varies enormously. It opens with origination and concept, when a sponsor, development finance institution, or fund manager spots a barrier --- a market that private capital keeps avoiding --- and, just as importantly, a pipeline of real projects ready to absorb money once that barrier falls. Without a credible pipeline, even an elegant structure has nothing to finance.

\begin{keyterm}{Origination}
The stage in which a sponsor, DFI or fund manager identifies a specific market barrier and a pipeline of eligible projects capable of absorbing finance if that barrier is addressed.
\end{keyterm}

Design and structuring follow. The team selects the vehicle, instruments, eligibility rules, governance and impact thesis, then tests whether the proposed allocation is investable for each party. Coalition-building and design usually overlap: an anchor investor may identify a term that must change; a guarantor may narrow coverage; a donor may require stronger additionality evidence. Financial close occurs only after the commercial and development terms, conditions precedent and legal documents are agreed. Deployment, monitoring, claims management and evaluation then test whether the ex-ante thesis survives implementation.

Note. "Close" is not always a single date. A fund may reach a first close once it has secured enough commitments to begin investing, then keep fundraising toward a final close months later. A project financing, by contrast, usually aims for one decisive close on which every condition depends.

\begin{keyterm}{Financial close}
The point at which the specified financing agreements become binding and the relevant conditions to effectiveness or first disbursement are satisfied or clearly scheduled. A fund may have first and final closes; a project financing may have one coordinated close.
\end{keyterm}

\subsection{Who sits at the table}

A blended transaction gathers an unusually diverse cast, and part of the craft lies in reconciling their different mandates.

\begin{itemize}

\item Sponsor or originator --- conceives the deal and champions it, often contributing the pipeline or the first tranche of equity.

\item DFI or MDB --- a development finance institution or multilateral development bank that lends credibility, capital, and frequently concessional or anchoring funds.

\item Fund manager --- the asset manager and/or portfolio manager who builds and runs the vehicle, selects the underlying projects, and reports to investors.

\item Concessional or first-loss provider --- usually a donor, foundation, or DFI that accepts the subordinate, first-loss position introduced in earlier chapters, absorbing early losses so others need not.

\item Guarantor --- pledges to cover defined losses, converting open-ended uncertainty into a priced, bounded risk.

\item Technical-assistance provider --- grant-funded support that strengthens investees and pipeline, improving the odds that projects actually perform.

\item Anchor commercial or institutional investor --- a market-rate investor whose early engagement can test price, rating, liquidity and governance terms and whose commitment may support later fundraising.

\end{itemize}

\begin{keyterm}{Anchor investor}
A material early investor whose commitment supports fundraising, price discovery or confidence in a vehicle. An anchor may be commercial or catalytic and may enter before the final structure is fixed; the term does not itself imply additionality.
\end{keyterm}

Institutional mandates often impose rating, duration, currency, concentration and liquidity constraints. The design must therefore be tested with intended investors early enough to avoid constructing protection for a product they still cannot hold. The coalition is assembled through feedback, not through a universal rule that one class of investor must always commit last.

\subsection{Choosing the vehicle}

The same economic logic can be placed in different legal containers, and the choice shapes who can participate. A transaction may be structured as a fund, project vehicle, company-level investment, facility or bond. A project vehicle ring-fences one asset; a company-level investment supports an operating business; a fund pools exposures under one governance and reporting framework; a bond presents standardised claims to capital-market buyers. Convergence reported rising median fund and transaction sizes through 2024, but scale alone does not establish replicability: concentration, pipeline, manager capacity and investor liquidity still determine whether a vehicle can be repeated \citep{Convergence2025State}.

\begin{keyterm}{Warehousing}
The temporary funding or holding of eligible assets before transfer to a permanent vehicle. Warehousing can reduce blind-pool and deployment risk, while creating its own eligibility, transfer-pricing and concentration risks.
\end{keyterm}

\subsection{Why blended deals are slow and expensive}

For all the elegance of the finished product, the process is punishing. Each blended deal is a bespoke negotiation among parties with different mandates, currencies, risk limits, and reporting rules. Harmonizing them takes specialist legal and financial work, drives transaction costs high, and stretches timelines across several years. This, more than any scarcity of capital, is the central obstacle to scale: the market cannot grow quickly if every deal must be reinvented from scratch. The remedy is standardisation --- a shift toward programmatic, repeatable approaches that reuse proven structures across markets rather than negotiating each one afresh. Convergence's "Private Investment

Mobilisation Models," or PIMMs, catalog such repeatable templates, so that a structure which worked once can be adapted rather than rebuilt. Chapter 18 returns to these models and to what standardisation would take.

\begin{keyterm}{Programmatic approach}
The repeated use of a tested structure, documentation set or facility across multiple assets or transactions. Standardisation should preserve country, sector and additionality analysis rather than impose identical subsidy terms.
\end{keyterm}

\subsection{The leverage of design funding}

If structuring is the slowest and riskiest stage, someone must be willing to pay for work that may never reach close. That is the role of design funding: grant capital spent on legal design, feasibility, and impact modelling before any investable vehicle exists. Because it absorbs the cost and uncertainty of the earliest stage, it behaves less like a subsidy than like seed infrastructure for the market itself.

\begin{keyterm}{Design funding}
Grant capital for legal design, feasibility, pipeline development and impact analysis before an investable vehicle exists. Because not every design reaches close, a programme should report the full cohort, including unsuccessful grants.
\end{keyterm}

\begin{casebox}{How to evaluate a design grant}
Design funding can pay for work that no later-stage investor will finance before a vehicle exists. Its performance should not be judged only by the average commitments associated with successful grants. A credible evaluation reports the entire cohort: grants awarded, concepts abandoned, time to close, capital legally committed, capital deployed, development quality and whether the resulting structure was reused. This avoids survivorship bias and separates useful market infrastructure from promotional leverage.
\end{casebox}

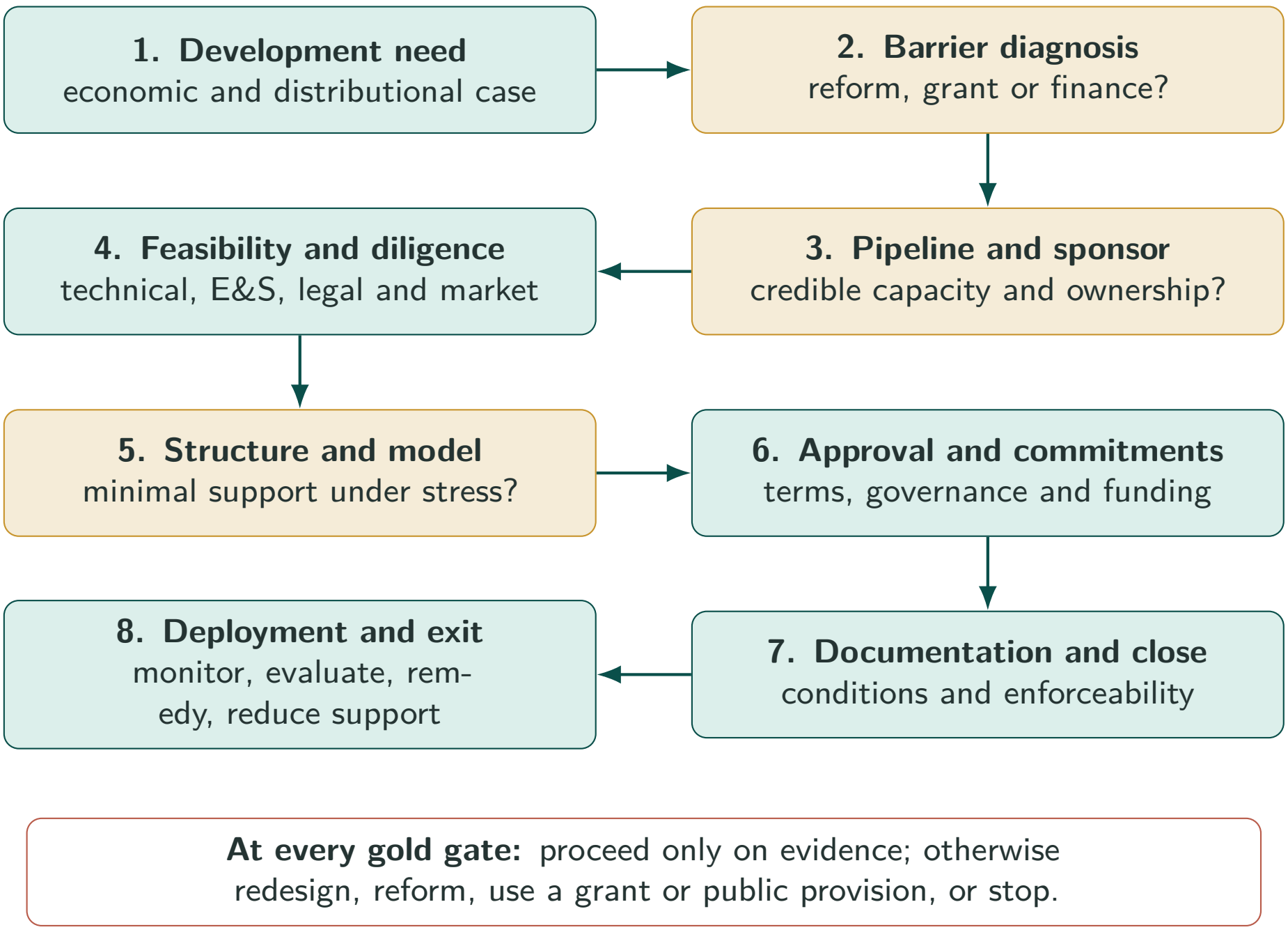
\begin{figure}[htbp]
\centering
\begin{tikzpicture}[node distance=7mm and 9mm,every node/.style={font=\sffamily\footnotesize,align=center},
stage/.style={draw=BFDeep,fill=BFMint,rounded corners,text width=.38\textwidth,minimum height=12mm,inner sep=5pt},
gate/.style={draw=BFGold,fill=BFLightGold}]
\node[stage] (s1) {\textbf{1. Development need}\\economic and distributional case};
\node[stage,gate,right=of s1] (s2) {\textbf{2. Barrier diagnosis}\\reform, grant or finance?};
\node[stage,gate,below=of s2] (s3) {\textbf{3. Pipeline and sponsor}\\credible capacity and ownership?};
\node[stage,left=of s3] (s4) {\textbf{4. Feasibility and diligence}\\technical, E\&S, legal and market};
\node[stage,gate,below=of s4] (s5) {\textbf{5. Structure and model}\\minimal support under stress?};
\node[stage,right=of s5] (s6) {\textbf{6. Approval and commitments}\\terms, governance and funding};
\node[stage,below=of s6] (s7) {\textbf{7. Documentation and close}\\conditions and enforceability};
\node[stage,left=of s7] (s8) {\textbf{8. Deployment and exit}\\monitor, evaluate, remedy, reduce support};
\draw[-{Latex},thick,BFDeep] (s1)--(s2);
\draw[-{Latex},thick,BFDeep] (s2)--(s3);
\draw[-{Latex},thick,BFDeep] (s3)--(s4);
\draw[-{Latex},thick,BFDeep] (s4)--(s5);
\draw[-{Latex},thick,BFDeep] (s5)--(s6);
\draw[-{Latex},thick,BFDeep] (s6)--(s7);
\draw[-{Latex},thick,BFDeep] (s7)--(s8);
\coordinate (lastrow) at ($(s7.south)!0.5!(s8.south)$);
\node[draw=BFCoral,fill=white,rounded corners,text width=.82\textwidth,inner sep=5pt,below=7mm of lastrow]
{\textbf{At every gold gate:} proceed only on evidence; otherwise redesign, reform, use a grant or public provision, or stop.};
\end{tikzpicture}
\caption{A gated blended-finance transaction lifecycle}
\label{fig:lifecycle}
\end{figure}

\section{Origination is not instrument selection}
Origination should begin with a development result and a documented barrier. A proposal that begins ``we have a guarantee facility; find projects'' risks fitting markets to an instrument rather than instruments to markets.

\section{Build the coalition iteratively}
Concessional providers, DFIs, managers, government and commercial investors should be engaged early enough to test assumptions. The final commercial commitment may come after protective terms are defined, but the prospective anchor should not first see the structure at the end. Early market sounding reveals mandate, ticket size, rating, liquidity, reporting and return constraints before the deal becomes expensive to change.

\section{Decision gates}
Stopping a transaction is an outcome, not a failure. A weak economic case, absent pipeline, unaffordable service, unmanageable E\&S risk, excessive subsidy or lack of country ownership should trigger redesign or termination.

\begin{caution}{Financial close is not success}
Close proves that documents were signed and capital committed. It does not prove deployment, additionality, service quality, impact, repayment or market transformation.
\end{caution}

\section{The lifecycle as a sequence of falsifiable claims}

Every stage should test a proposition that could cause the deal to stop. Concept screening tests whether a public objective and a plausible counterfactual exist. Diligence tests whether cash flows and implementation are credible. Structuring tests whether the intervention changes the binding constraint. Negotiation tests whether incentives survive documentation. Monitoring tests whether the promised counterfactual and impact occur.

\subsection{Stage gates and evidence maturity}

Evidence should become progressively more specific. An early concept may use sector benchmarks and ranges; credit approval requires reconciled contracts, model assumptions, and downside cases; financial close requires satisfaction of conditions precedent; disbursement requires verified use of proceeds and continuing compliance.

\begin{designcheck}{Minimum stage-gate record}
\begin{enumerate}
  \item decision and date;
  \item evidence reviewed and unresolved gaps;
  \item counterfactual and additionality claim;
  \item financial, development, safeguard, and integrity conditions;
  \item owner and deadline for each condition; and
  \item escalation or stop criteria.
\end{enumerate}
\end{designcheck}

Independent review matters most where the originating team benefits from closing. Credit, impact, concessionality, and integrity functions should have explicit authority to challenge or stop a transaction. Post-close waivers should receive the same scrutiny as initial terms, because repeated waivers can transfer more value than the headline subsidy.

\begin{takeaways}
\begin{itemize}
  \item Use gates that allow the process to stop before sunk costs dominate judgement.
  \item Engage constrained investors early, even if they commit late.
  \item Treat deployment, outcomes and exit as part of the transaction---not an afterthought.
\end{itemize}
\end{takeaways}
\begin{reviewbox}
\begin{enumerate}
  \item Why should an anchor investor be sounded early but commit after structural protection is defined? \answerref{ans:12.1}
  \item Name four conditions that should cause a transaction to stop or redesign. \answerref{ans:12.2}
\end{enumerate}
\end{reviewbox}

\chapter{Commercial, technical and E\&S due diligence}
\learningobjectives{
  \item construct a risk register with ownership and mitigants;
  \item separate project risk from financing risk;
  \item integrate environmental, social and governance diligence into value and credit analysis.
}

Due diligence tests whether the assumptions in the model and development thesis are supported. It should be proportionate to risk but never reduced to document collection.

\begin{table}[htbp]
\caption{Core due-diligence workstreams}
\begin{tabularx}{\textwidth}{@{}p{0.2\textwidth}YY@{}}
\toprule
\textbf{Workstream} & \textbf{Questions} & \textbf{Typical evidence}\\
\midrule
Market and demand & Who pays, why and under what price elasticity? & Contracts, surveys, comparables, affordability analysis\\
Sponsor and governance & Capability, integrity, incentives and capital at risk? & Track record, references, ownership, related parties\\
Technical & Can the asset be built and operated to specification? & Independent engineer, permits, schedule, contingency\\
Financial & Are revenue, cost, tax and working-capital assumptions coherent? & Model audit, sensitivities, accounts, tax advice\\
Legal and regulatory & Are rights enforceable and approvals valid? & Legal opinions, licences, concession, security package\\
E\&S and climate & Who may be harmed; is transition/resilience credible? & ESIA, stakeholder engagement, grievance mechanism\\
Development impact & What changes, for whom, versus what counterfactual? & Theory of change, baseline, evaluation design\\
\bottomrule
\end{tabularx}
\end{table}

\section{The risk register}
Each risk should have a cause, event, consequence, probability, severity, owner, mitigant, residual rating, trigger and monitoring indicator. ``Political risk'' is too broad. Expropriation, breach of an offtake agreement, currency inconvertibility and civil disturbance are distinct events with different instruments and evidence.

\begin{worked}{From vague risk to contractible risk}
\begin{workedcalc}
\workedresult{Vague claim}\par
``The government may not pay.''\par
\medskip
\workedresult{Contractible claim}\par
``The state-owned utility fails to pay an undisputed invoice within 90 days; a funded liquidity reserve covers the next six months, followed by a partial-risk guarantee after the cure period.''
\end{workedcalc}

\workedinsight The second formulation identifies the triggering event, timing, sequencing and residual exposure. Those details can be priced, documented and monitored.
\end{worked}

\section{E\&S is not separate from finance}
Land conflict can delay construction; weak labour practice can halt operations; climate hazard can impair asset life; poor community engagement can invalidate a concession. E\&S diligence therefore protects people and credit quality. A transaction should identify negative as well as positive impacts and publish a credible grievance mechanism.

\section{Integrated diligence: one risk register, many disciplines}

Commercial, technical, environmental, social, legal, tax, integrity, and financial diligence should converge in a single causal risk register. The test is not whether each adviser delivered a report, but whether each material finding changes cash flow, covenants, conditions, reserves, insurance, monitoring, or the decision itself.

\subsection{Commercial evidence}

Demand forecasts should separate addressable need from willingness and ability to pay. Anchor contracts require counterparty analysis, termination rights, indexation, and enforceability. In infrastructure, offtaker credit can dominate engineering quality; in SME portfolios, underwriting and servicing can dominate the average borrower's business plan.

\subsection{Climate and social transmission}

Physical climate risk affects downtime, maintenance, insurance, input cost, and asset life. Transition risk affects demand, regulation, technology, and stranded value. Environmental and social failures can stop construction, trigger litigation, invalidate permits, harm communities, and impair lender recovery. They belong inside credit analysis, not beside it.

\begin{caution}{A monitorable statement}
Replace ``community opposition is high'' with: ``Land access for 18 of 74 sites remains unsigned; if fewer than 90\% are secured by 30 September, construction is delayed by at least one quarter and the EPC price escalator adds 3\%.'' A risk becomes governable when it has a cause, exposure, indicator, threshold, owner, and response.
\end{caution}

Integrity diligence should identify beneficial ownership, related-party transactions, procurement conflicts, sanctions exposure, politically exposed persons, and unexplained use of intermediaries. A blended structure attracts public legitimacy; failures of integrity therefore damage both the transaction and the wider market.

\begin{takeaways}
\begin{itemize}
  \item A risk register assigns owners and monitoring, not merely labels.
  \item Financing can transfer risk but cannot repair an unviable project.
  \item E\&S quality is a development requirement and a financial risk control.
\end{itemize}
\end{takeaways}
\begin{reviewbox}
\begin{enumerate}
  \item Rewrite ``currency risk is high'' as a monitorable risk statement. \answerref{ans:13.1}
  \item Give two examples of E\&S failure becoming credit loss. \answerref{ans:13.2}
\end{enumerate}
\end{reviewbox}

\chapter{Financial modelling and minimum concessionality}
\learningobjectives{
  \item build a base, downside and stress case;
  \item size support using loss, return and market tests;
  \item calculate grant-equivalent and risk-adjusted public cost.
}

A blended-finance model should integrate operations, financing, subsidy and impact. The base case is not the expected truth; it is one internally consistent scenario. Downside and stress cases test resilience and protection.

\section{Model architecture}
\begin{enumerate}
  \item Assumptions, sources and dates.
  \item Operating model: volume, price, revenue, cost, capex, working capital and tax.
  \item Financing: drawdown, interest, amortisation, reserves, waterfall and covenants.
  \item Credit: PD, LGD, EAD, correlations, recoveries and guarantee mechanics.
  \item Returns: project, equity and tranche cash flows.
  \item Impact: outputs, outcomes, beneficiaries and negative effects.
  \item Public cost: grant equivalent, expected payout, stress payout and opportunity cost.
\end{enumerate}

\begin{worked}{Sizing support with three tests}
A loan fund needs a private senior tranche. Credit modelling, market sounding and a competitive call produce different support levels.

\begin{workedcalc}
Credit-model attachment point = 9.0\%\par
Market-sounding request = 10.0\%\par
Fully subscribed competitive result = \workedresult{8.5\%}
\end{workedcalc}

\workedinsight The final decision should not automatically choose 10\%. The competitive result is evidence that less support works, but bidder quality, assumptions and concentration still require review. The documented minimum is the lowest robust level, not the lowest theoretical output.
\end{worked}

\section{Expected loss is a reference point}
The 2025 OECD guidance recommends quantitative methods such as expected-loss models as a reference for debt, alongside market benchmarks and competitive processes. It explicitly recognises that minimum concessionality is difficult because investors have no incentive to reveal the least favourable terms they would accept \citep{OECD2025Guidance}.

\begin{figure}[htbp]
\centering
\begin{tikzpicture}[x=.80cm,y=.62cm,every node/.style={font=\sffamily\footnotesize}]
\fill[BFLightGold,opacity=.55] (5.35,0) rectangle (6.05,4.55);
\draw[-{Latex}] (0,0)--(10,0) node[right]{support};
\draw[-{Latex}] (0,0)--(0,5) node[above,align=center]{probability\\or value};
\draw[very thick,BFBlue] plot[smooth] coordinates {(0,.2)(2,.5)(4,1.5)(5,3.5)(6,4.3)(8,4.6)(10,4.7)};
\draw[very thick,BFCoral] plot[smooth] coordinates {(0,0)(2,.1)(4,.4)(6,1.2)(8,2.8)(10,4.5)};
\draw[dashed,BFGold,thick] (5.7,0)--(5.7,4.5);
\node[below,BFGold,align=center,text width=2.4cm] at (5.7,0) {minimum robust support};
\node[align=left,text width=3.8cm] at (2.55,4.15) {
  \tikz\draw[very thick,BFBlue] (0,0)--(.55,0); probability of close\\[3pt]
  \tikz\draw[very thick,BFCoral] (0,0)--(.55,0); distortion or windfall};
\end{tikzpicture}
\caption{The minimum-concessionality trade-off}
\end{figure}
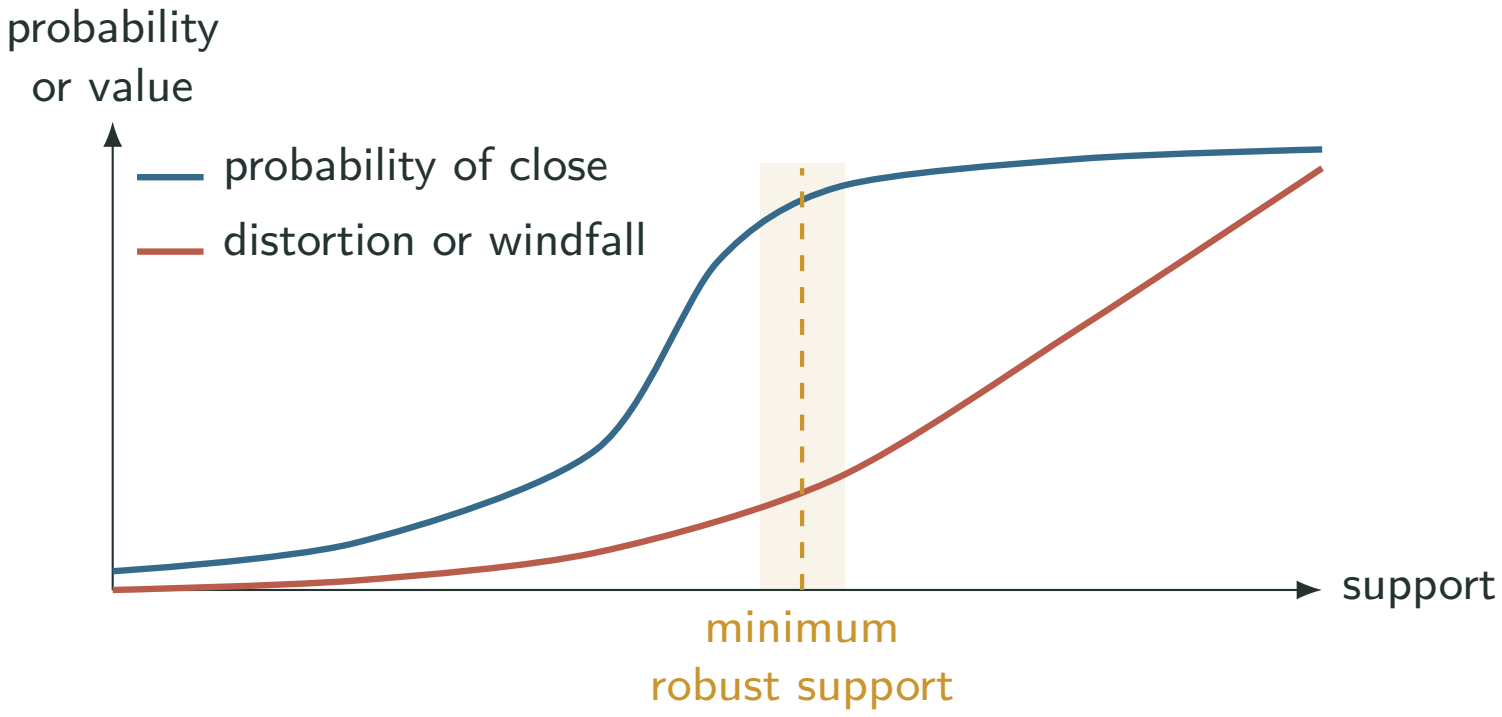

\section{Step-downs and auctions}
Support can decline as a portfolio seasons, an asset reaches operations or a market gains data. Reverse auctions, open calls and competitive tenders can reveal the subsidy required by qualified bidders better than bilateral negotiation.

\begin{caution}{Do not optimise mobilisation alone}
A higher leverage ratio may be obtained by supporting the easiest project. Optimise public value: additional development impact, durability and distribution, net of subsidy, fiscal risk and distortion.
\end{caution}

\section{Concessionality as an option-pricing and bargaining problem}

Concessionality may appear as a below-market coupon, longer tenor, grace period, subordinated claim, capped return, guarantee, grant, or absorbed transaction cost. These forms are not comparable by face value. Each should be translated into a present-value or risk-equivalent subsidy.

For a concessional loan, grant equivalent can be approximated as:
\[
GE=P-\sum_{t=1}^{T}\frac{CF_t^{\mathrm{concessional}}}{(1+r_m)^t},
\]
where \(P\) is principal and \(r_m\) is the market-consistent discount rate. For a guarantee, the equivalent cost should include expected loss, unexpected-loss capital, administration, and any underpriced option value.

\subsection{The minimum-support curve}

Run the model without support, then vary one public intervention at a time until the transaction just satisfies independently defined constraints: minimum DSCR, lender loss tolerance, investor return, affordability, and development outcomes. Competitive price discovery can reveal willingness to accept less support, but bids must be compared on identical risk allocation and service obligations.

\begin{evidence}{Additionality is not inferred from closing}
In its evaluation of IFC additionality in middle-income countries, the Independent Evaluation Group reviewed 579 evaluated projects. It found that 96\% realised at least one type of additionality. Although 82\% anticipated both financial and nonfinancial additionality, only 60\% delivered both; financial additionality was realised more often than nonfinancial additionality \citep{IEG2023Additionality}. The result supports explicit ex-ante claims and ex-post testing rather than assuming that participation itself proves additionality.
\end{evidence}

Support should have step-down, repricing, or sunset rules tied to observable market maturity: realised loss, repeat private participation, tenor extension, local-currency mobilisation, or declining preparation cost. A permanent subsidy may be justified for a permanent public-service gap, but it should then be budgeted and named transparently rather than described as temporary market creation.

\begin{takeaways}
\begin{itemize}
  \item Minimum concessionality requires model, market and competitive evidence.
  \item Public cost includes contingent and opportunity cost, not only cash disbursed.
  \item Step-downs convert a static subsidy into a market-development path.
\end{itemize}
\end{takeaways}
\begin{reviewbox}
\begin{enumerate}
  \item Why should competitive price discovery complement, not replace, a credit model? \answerref{ans:14.1}
  \item What should trigger a reduction in concessional support over time? \answerref{ans:14.2}
\end{enumerate}
\end{reviewbox}

\chapter{Term sheets, governance and financial close}
\learningobjectives{
  \item identify the economic and control terms of a blended transaction;
  \item design governance that protects public purpose without paralysing the manager;
  \item specify conditions precedent, reporting and remedies.
}

A term sheet translates policy intent into enforceable economics. The most consequential provisions are often not the headline interest rate: loss allocation, eligible assets, manager discretion, conflicts, reporting, amendments and exit determine how the structure behaves.

\section{Term-sheet anatomy}
\begin{table}[htbp]
\caption{Terms that require explicit treatment}
\begin{tabularx}{\textwidth}{@{}p{0.22\textwidth}Y Y@{}}
\toprule
\textbf{Area} & \textbf{Core terms} & \textbf{Public-purpose question}\\
\midrule
Capital & Size, currency, ranking, price, tenor & What subsidy and risk are supplied?\\
Loss and cash flow & Waterfall, attachment, recoveries, reserves & Who bears which loss and when?\\
Eligibility & Geography, sector, exclusions, concentration & Does capital reach the intended market?\\
Governance & Board, committees, reserved matters, conflicts & Who can change purpose or risk?\\
Performance & Covenants, impact KPIs, E\&S action plan & Which obligations are enforceable?\\
Reporting & Financial, mobilisation, subsidy and impact data & Can stakeholders verify the claims?\\
Exit and remedies & Step-down, call, removal, termination & How does support end or respond to failure?\\
\bottomrule
\end{tabularx}
\end{table}

\section{Governance}
Concessional providers need protection against mission drift and excess risk, but vetoes on ordinary investment decisions can undermine manager accountability. Good governance reserves fundamental matters---strategy, eligibility, conflicts, changes to waterfall and impact framework---while delegating portfolio execution within agreed limits.

\section{Conditions precedent}
Financial close should depend on legal formation, capital commitments, licences, verified equity, security, key contracts, insurance, E\&S plans, reporting systems and, where relevant, government approvals. Conditions that remain after close should be tracked as dated conditions subsequent with consequences.

\begin{designcheck}
Read the term sheet twice: first as a financier asking how cash and loss move; then as a citizen asking how purpose, subsidy, transparency and remedy are protected.
\end{designcheck}

\section{Documentation as the executable version of the theory}

A term sheet converts a development thesis into rights, cash flows, and remedies. If the additionality claim depends on long tenor, the maturity and amortisation schedule must preserve it. If impact depends on affordability, tariff or customer-protection terms must be enforceable. If the subsidy is temporary, step-down provisions must survive amendments and refinancing.

\subsection{Three linked waterfalls}

Every structure has a cash waterfall, a loss waterfall, and a decision waterfall. The first allocates receipts; the second allocates impairment and recovery; the third allocates consent rights during ordinary operation and distress. Weak documents describe the first and leave the other two ambiguous.

\begin{designcheck}{Clauses that deserve economic review}
\begin{itemize}
  \item eligibility, exclusions, and use of proceeds;
  \item draw conditions and coverage calculation;
  \item ranking, subordination, and recovery sharing;
  \item representations, covenants, and reporting;
  \item events of default, cure, waiver, and acceleration;
  \item valuation and foreign-exchange conventions;
  \item impact underperformance and remediation;
  \item conflicts, related parties, and key-person risk;
  \item transfer, refinancing, termination, and wind-down.
\end{itemize}
\end{designcheck}

Reserved matters should protect public purpose without turning the concessional investor into the de facto manager. Routine credit decisions belong with qualified management under agreed policy; mandate change, related-party dealings, material waiver of impact requirements, replenishment of first loss, and alteration of the waterfall normally require protected consent.

\begin{takeaways}
\begin{itemize}
  \item Economic substance resides in waterfalls, eligibility, governance and remedies.
  \item Public-purpose rights should be specific and enforceable.
  \item Close is a gate to implementation, not proof of outcome.
\end{itemize}
\end{takeaways}
\begin{reviewbox}
\begin{enumerate}
  \item Which matters should a concessional provider reserve, and which should remain with the manager? \answerref{ans:15.1}
  \item Why are reporting obligations part of economic design rather than administrative boilerplate? \answerref{ans:15.2}
\end{enumerate}
\end{reviewbox}

\partopener{V}{Legitimacy, measurement and critique}{A transaction is defensible only if it changes the outcome, uses no more support than necessary, and produces verifiable public value.}

\chapter{Additionality and market development}
\learningobjectives{
  \item assess financial, value and development additionality;
  \item distinguish transaction additionality from market transformation;
  \item design an ex-post test of the original counterfactual.
}


Part I gave you the machinery: debt and equity, tranching, expected loss, the weighted average cost of capital. This chapter supplies the conscience. Blended finance spends concessional capital that is scarce and, once committed to one deal, unavailable for the next. Two disciplines keep that spending honest. Additionality asks whether the public money actually changed the outcome. Minimum concessionality asks whether it used no more subsidy than the outcome required. Get both right and blended finance mobilises private capital that would never have shown up; get them wrong and it quietly subsidises deals the market would have done anyway.

\subsection{Additionality: proof the public money mattered}

Additionality is the evidence that a public intervention made something happen that would not have happened otherwise. It is a counterfactual claim and must be argued, not assumed. Practitioners test several forms. Financial additionality asks whether the amount, tenor, currency, risk cover or price was unavailable on commercial terms. Value additionality asks what non-financial contribution the development institution made. Development additionality asks whether the intervention produced outcomes beyond the relevant counterfactual \citep{OECD2025Guidance,IEG2023Additionality}.

\begin{keyterm}{Financial additionality}The condition that the capital or risk cover supplied by a public party was not available commercially on those terms --- the same amount, tenor, currency, or price could not have been raised from private sources at the time.\end{keyterm}

Value additionality captures what the public party contributes beyond financing: stronger environmental and social systems, governance, knowledge, standards, demonstration or market development. These claims require evidence. The presence of a DFI or the adoption of a standard does not establish that the contribution was unavailable elsewhere or persisted after the transaction.

\begin{keyterm}{Development (value) additionality}Value a public party adds beyond the financing itself --- improved E\&S and governance standards, a demonstration effect, or the opening of a new market or instrument --- that private capital alone would not have delivered.\end{keyterm}

\subsection{Minimum concessionality: the least subsidy that still closes the deal}

Concessional capital provides a measurable financial advantage relative to an appropriate market benchmark---through price, tenor, grace, subordination, return or risk coverage. Because this advantage is scarce and can distort markets, the governing rule is minimum concessionality: use the least support required to achieve the additional transaction and development outcome \citep{OECD2025Guidance,DFI2020Joint,IFC2021WhyHow}.

\begin{keyterm}{Concessionality (grant element)}The degree to which financing is offered below market terms; the grant element is the present-value gap between the instrument's terms and what a commercial provider would require for the same risk.\end{keyterm}

\begin{keyterm}{Minimum concessionality}The principle of using the smallest robust subsidy or risk transfer sufficient to achieve the additional transaction and intended outcome. Closing the deal is necessary but not the only threshold.\end{keyterm}

The rule cuts both ways. Too little concessionality and the deal simply dies: the senior tranche never reaches the rating private investors require, and no private money moves. Too much and two things go wrong at once. Scarce subsidy is wasted, since that same envelope could have closed another deal, and commercial investors receive a windfall, protected against risk they were willing to bear. That second failure is the root of the "subsidizing private profit" critique we examine in Chapter 15.

\begin{evidence}{Connection to prior finance concepts}Sizing a first-loss tranche to expected loss plus a margin is exactly the credit- analysis logic from Chapter 2. You are asking how thick the equity cushion must be so that the senior claim's remaining risk clears a target rating --- the identical question, now asked with public money and a public purpose.\end{evidence}

\begin{worked}{Sizing the minimum first-loss tranche}
A DFI must size the concessional first-loss layer required for private investors to buy a senior tranche. All figures are illustrative. Pool expected loss is 7\%, while rating analysis places the target attachment point at 10\% of pool losses.

\begin{workedcalc}
Expected loss = 7\%\par
Unexpected-loss buffer = +3\%\par
\workedresult{Modelled minimum first loss = 10\%}\par
Committee round-number proposal = 20\%\par
\workedresult{Excess concessionality = 10 percentage points}
\end{workedcalc}

\workedinsight The 10\% tranche is tied to an evidenced threshold. A 20\% tranche doubles scarce first-loss capital and protects returns beyond the modelled need. At portfolio scale, that can halve the number of deals supported by the same concessional envelope.
\end{worked}

\subsection{Crowding-in versus crowding-out}

Additionality and minimum concessionality converge on a single pass/fail test: does the public money crowd private capital in or crowd it out? Crowding-in is the goal --- public capital brings private money to a deal, or a market, that private money was not coming to. Crowding-out is the failure mode --- public capital displaces private capital that was already willing to fund, or, more insidiously, trains a market to wait for subsidy before it will move.

\begin{keyterm}{Crowding-in}The mobilisation of private capital that would not otherwise have participated, drawn in by a public intervention that changes the risk-return profile enough to make commercial participation rational.\end{keyterm}

\begin{keyterm}{Crowding-out}The displacement of private capital that was already willing to fund a transaction, or the conditioning of a market to withhold capital until subsidy appears.\end{keyterm}

The crucial point for a newcomer: a non-additional blended deal is not neutral. It is harmful. It burns scarce concessional capital that another, genuinely additional transaction needed, and it can distort the local market by depressing the price of risk, displacing local lenders, and teaching participants that the sensible move is to wait for the next subsidized round rather than to price and fund risk themselves. "Did no harm" is the wrong test. The test is whether the intervention produced private participation that would not otherwise exist.

\begin{caution}{Analytical note}A counter-intuitive red flag: if the commercial investors are delighted with their returns, worry. Outsized enthusiasm often signals that the concessionality was too generous --- the public party absorbed risk the market would have taken, or priced the subsidy too cheaply. Comfortable commercial returns can be the fingerprint of weak additionality, not the mark of a successful deal.\end{caution}

\subsection{The DFI Enhanced Principles}

This discipline is codified in the DFI Enhanced Principles for Blended Concessional Finance \citep{DFI2020Joint,DFI2023Joint}. In brief, they require:

\begin{itemize}

\item Development rationale. A clear development goal that justifies using concessional resources at all.

\item Crowding-in and minimum concessionality. Evidence the intervention mobilises private capital, using no more subsidy than necessary.

\item Commercial sustainability. A path to a self-sustaining, unsubsidized market over time, so the intervention need not be repeated forever.

\item Reinforcing, not distorting, markets. Structures that strengthen local markets and competition rather than undercut them.

\item Promoting high standards. High standards of governance, transparency, and E\&S conduct (treated fully in Chapter 14). Read together, the principles are simply additionality and minimum concessionality turned into an operating procedure --- a way to ask, before the money moves, whether it will change the outcome and whether it is the smallest amount that can.

\end{itemize}

\section{Turning additionality into an evidence file}
Additionality is a counterfactual claim: the intervention caused financing, terms, standards or outcomes that would not otherwise have occurred. The 2025 OECD guidance distinguishes financial, value and development additionality and calls for ex-ante assessment, documentation, disclosure and ex-post evaluation \citep{OECD2025Guidance}.

\begin{table}[htbp]
\caption{Three additionalities}
\begin{tabularx}{\textwidth}{@{}p{0.22\textwidth}YY@{}}
\toprule
\textbf{Type} & \textbf{Question} & \textbf{Evidence}\\
\midrule
Financial & Were amount, tenor, currency, risk cover or price unavailable commercially? & Declined offers, market sounding, comparables, competitive process\\
Value & What knowledge, standards, governance or capacity did the public party add? & Action plans, adopted systems, verified changes\\
Development & Which outcomes exceed the counterfactual? & Baseline, theory of change, evaluation or credible contribution analysis\\
\bottomrule
\end{tabularx}
\end{table}

\begin{figure}[htbp]
\centering
\begin{tikzpicture}[x=1cm,y=1cm,every node/.style={font=\sffamily\small,align=center}]
\draw[-{Latex}] (0,0)--(8.8,0) node[right]{commercial availability};
\draw[-{Latex}] (0,0)--(0,5.1) node[above]{development value};
\fill[BFLightGold] (.3,.3) rectangle (4.2,2.4);
\fill[BFMint] (.3,2.5) rectangle (4.2,4.8);
\fill[BFLightBlue] (4.3,2.5) rectangle (8.5,4.8);
\fill[BFVeryLight] (4.3,.3) rectangle (8.5,2.4);
\node at (2.25,1.35) {grant or public\\provision may fit};
\node at (2.25,3.65) {strong candidate for\\blended intervention};
\node at (6.4,3.65) {finance may be commercial;\\seek value additionality};
\node at (6.4,1.35) {do not subsidise};
\end{tikzpicture}
\caption{A simplified additionality screen}
\end{figure}
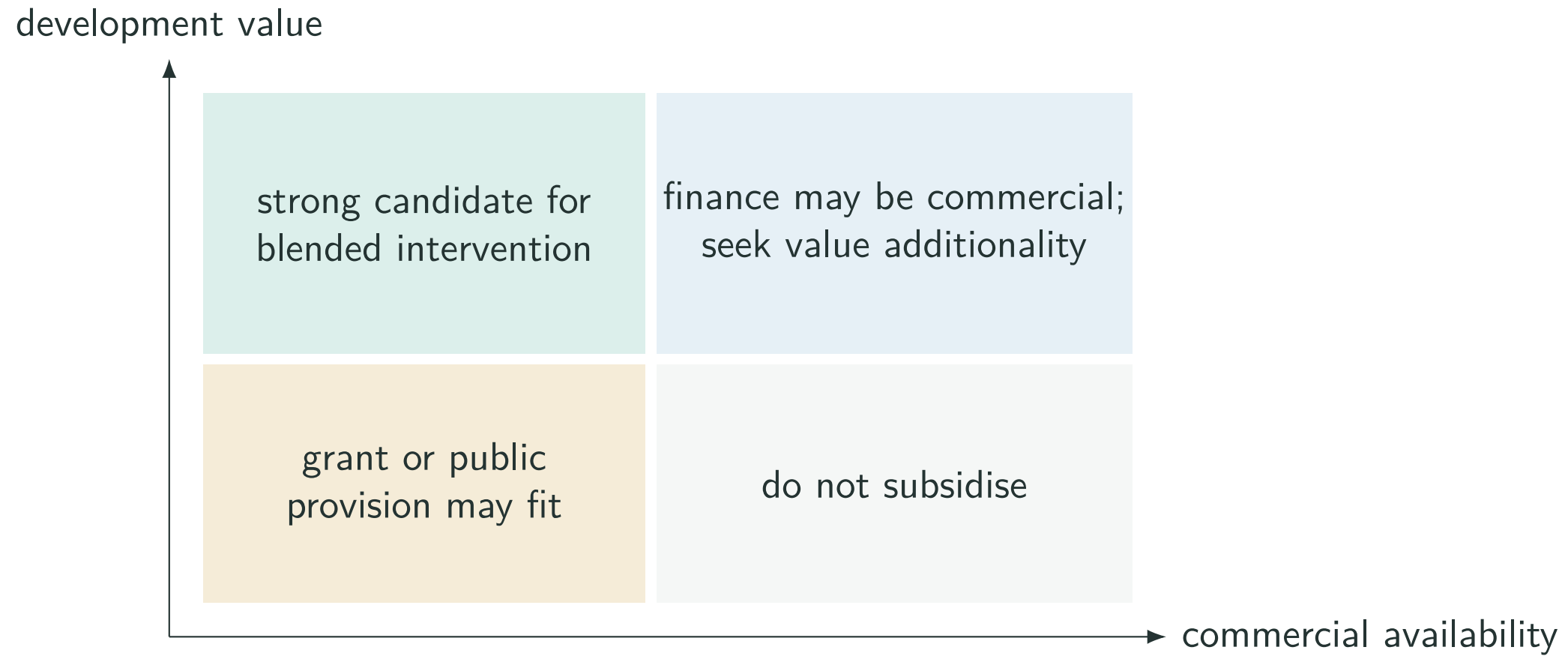

\section{Ex-post testing}
At approval, record the counterfactual, evidence, uncertainty and expiry date. During implementation, compare actual commercial participation and terms with the baseline. At exit, ask whether the market now finances similar assets with less support. A transaction that remains permanently dependent may still deliver services, but it has not demonstrated market development.

\begin{caution}{Investor enthusiasm is ambiguous}
Strong demand can indicate a well-designed structure or excessive protection. Test whether price discovery, oversubscription and secondary-market evidence support a step-down in subsidy.
\end{caution}

\section{Additionality as a portfolio of claims}

Additionality is strongest when decomposed into specific claims: volume, tenor, currency, risk appetite, knowledge, standards, demonstration, or policy influence. Each claim needs a counterfactual, an indicator, and an expiry condition.

\begin{longtable}{P{0.23\textwidth}P{0.34\textwidth}P{0.33\textwidth}}
\toprule
\textbf{Claim} & \textbf{Ex-ante test} & \textbf{Ex-post evidence}\\
\midrule
Financial & credible offers unavailable on comparable terms & terms achieved, retained risk, investor surveys, rejected alternatives\\
Operational & capacity or standards would not be supplied by the market & adoption, performance, and continuation after support\\
Demonstration & uncertainty prevents entry & repeat transactions without equivalent subsidy\\
Policy & investment enables a specific reform process & enacted rules, implementation, and attribution narrative\\
\bottomrule
\end{longtable}

\subsection{Disclosure and contestability}

External stakeholders cannot assess additionality when only the conclusion is published. Publish What You Fund's 2025 review focuses on whether DFIs disclose the evidence and reasoning that support project-level additionality claims \citep{PWYF2025Additionality}. Legitimate confidentiality can protect commercial details while still allowing disclosure of the barrier, intervention, counterfactual method, and expected market-development result.

\begin{caution}{Circular proof}
``The investor participated because we de-risked the investment; therefore de-risking was necessary'' is circular. Evidence must come from market sounding, comparable financings, price discovery, internal investment constraints, or documented alternatives---not the existence of the final structure.
\end{caution}

At portfolio level, teams should track false positives (support where capital would have invested anyway) and false negatives (deals rejected although a small intervention could have worked). This turns additionality from a compliance declaration into a learning system.

\begin{takeaways}
\begin{itemize}
  \item Additionality is evidence about a counterfactual, not a label attached by the provider.
  \item Record the claim at approval so it can be evaluated later.
  \item Market transformation should reduce future dependence on concession.
\end{itemize}
\end{takeaways}
\begin{reviewbox}
\begin{enumerate}
  \item A project receives cheaper public debt even though two banks offered equivalent tenor at market price. Which additionality may remain, and which is absent? \answerref{ans:16.1}
  \item What ex-post evidence would demonstrate a market-development effect? \answerref{ans:16.2}
\end{enumerate}
\end{reviewbox}

\chapter{Mobilisation without metric theatre}
\learningobjectives{
  \item distinguish volume, leverage, mobilisation, public cost and attribution;
  \item calculate ratios under explicit denominator rules;
  \item interpret high and low ratios in context.
}

Blended finance is sold on a promise: a limited pool of public and philanthropic risk-bearing capital can draw larger amounts of commercial capital toward development goals. Whether a transaction delivers on that promise is a measurement question. The answer depends on the numerator, denominator, attribution rule, unit of analysis and treatment of contingent instruments.

\subsection{Two families of metrics}

A leverage ratio compares one defined category of finance with another. A sponsor might divide all non-concessional capital by concessional capital, or private capital by a first-loss tranche. The result can be useful, but only after both categories are disclosed.

\begin{keyterm}{Leverage ratio}
A ratio between explicitly defined financing categories. Because organisations use different numerators and denominators, the term has no reliable meaning without the formula, scope, date and treatment of guarantees.
\end{keyterm}

A mobilisation measure is narrower in purpose: it attempts to attribute private finance to a public or development-finance intervention. OECD methodologies allocate mobilised private finance across official participants by instrument-specific rules. These rules improve comparability, but they do not eliminate the counterfactual question of whether the private investor would have participated without the intervention \citep{OECD2026Methods}.

\begin{keyterm}{Private-finance mobilisation}
Private finance attributed to a public or development-finance intervention under a disclosed method. It is an attribution measure, not automatic proof of causal additionality.
\end{keyterm}

Convergence reported several market-level ratios for its historical transaction dataset, including a median private capital mobilisation ratio below 1:1 and substantially higher ratios for the upper tail of transactions. The distribution is strongly skewed: a limited number of large transactions lift aggregate results, while many transactions mobilise little or no strictly private capital. These are properties of the Convergence dataset and definitions, not universal constants for the field \citep{Convergence2025State}.

\subsection{Why apparently valid numbers diverge}

Five choices commonly produce different answers:

\begin{enumerate}
  \item \textbf{Numerator.} Private capital only, all commercial capital, or total non-concessional finance.
  \item \textbf{Denominator.} Concessional capital, all official finance, paid-in public capital, or economic subsidy.
  \item \textbf{Instrument treatment.} Full guarantee face value, expected-loss value, capital allocation, premium subsidy, or exclusion.
  \item \textbf{Statistic.} Portfolio aggregate, arithmetic mean, weighted mean, median or transaction-specific ratio.
  \item \textbf{Attribution.} Full credit to one provider, pro-rata allocation among official providers, or a causal estimate.
\end{enumerate}

A guarantee makes the problem visible. Its face value is not cash disbursed, but excluding it entirely can ignore real risk borne by the guarantor. Counting full face value as if it were a grant can overstate the public input. Better analysis reports several quantities: maximum exposure, expected loss, stress loss, premium, capital allocation and actual claims. The chosen denominator should match the decision being evaluated.

\begin{worked}{One transaction, three defensible ratios}
Assume an illustrative facility contains US\$12 million of funded concessional capital, a US\$8 million guarantee, US\$40 million of non-concessional public finance and US\$80 million of private finance.

\begin{workedcalc}
\[
\text{Funded-concessional leverage}
=\frac{80}{12}=\workedresult{6.67{:}1}
\]

\[
\text{Face-value concessional leverage}
=\frac{80}{12+8}=\workedresult{4.00{:}1}
\]

\[
\text{Private/public financing ratio}
=\frac{80}{12+8+40}=\workedresult{1.33{:}1}
\]
\end{workedcalc}

\workedinsight No capital changed between these calculations. The ratios answer different questions. A decision paper should also disclose the guarantee's modelled expected and stress loss rather than relying only on face value.
\end{worked}

\subsection{Instrument and portfolio effects}

Contingent instruments often display a higher face-value mobilisation ratio than fully funded equity because a guarantee can cover a larger reference portfolio than the cash expected to be paid in claims. This does not mean a guarantee is always the superior instrument. A guarantee is appropriate when a defined risk blocks lending and the underlying transaction remains viable. Equity or subordinated debt may be appropriate when the project needs funded risk capital, longer tenor or alignment through the loss waterfall.

Portfolio composition also matters. A vehicle in a relatively mature renewable-energy market may mobilise more commercial capital per public dollar than a first-of-kind transaction in a fragile state. Comparing the two without risk, geography, sector and development additionality can reward the easier transaction. A high ratio may indicate efficient use of public support, weak additionality, or simply a narrow denominator; the ratio alone cannot decide which.

\subsection{Where mobilisation is hardest}

Reported mobilisation is generally lower in least developed countries, fragile and conflict-affected settings, and sectors without reliable revenue. This is not merely a structuring failure. Where users cannot afford tariffs, public purchasers are not credible or risks are strongly correlated, financial engineering cannot create a sustainable cash flow. Grants, public provision and policy reform may be the correct response. Blending should be used where a defined intervention can move a viable activity toward a durable market, not as a requirement imposed on every development problem \citep{OECD2025Guidance,UNDESA2026FSDR}.

\subsection{From mobilisation to development impact}

Mobilising finance is an intermediate outcome. The development claim concerns who receives a service, at what quality and price, with what distributional, environmental and fiscal effects. Impact measurement and management therefore begins with a theory of change and a counterfactual, not with an SDG label.

\begin{keyterm}{Impact measurement and management (IMM)}
The process of defining intended outcomes, selecting indicators and baselines, monitoring positive and negative effects, verifying evidence and using the results in decisions.
\end{keyterm}

\begin{keyterm}{Impact washing}
An impact claim that exceeds the relevance, quality, transparency or verification of the underlying evidence.
\end{keyterm}

Data disclosure remains uneven. Provider self-assessments, sponsor impact reports and independent evaluations have different evidentiary value. A credible evidence stack distinguishes committed from deployed capital, output from outcome, forecast from observation and sponsor reporting from independent verification. Transparency assessments continue to find material gaps in deal-level additionality disclosure \citep{PWYF2025Additionality}.

\subsection{A minimum reporting standard}

Every reported mobilisation result should state:

\begin{itemize}
  \item transaction and portfolio scope, currency and valuation date;
  \item committed, disbursed and outstanding amounts separately;
  \item numerator and denominator with public, private, concessional and commercial categories;
  \item guarantee face value, expected loss, stress loss, premium and claims where applicable;
  \item attribution methodology and treatment of multiple official providers;
  \item aggregate, mean and median results where a portfolio is skewed;
  \item geography, sector, income group and fragility;
  \item financial and development additionality evidence; and
  \item realised outcomes, adverse effects and evaluation status.
\end{itemize}

This reporting standard prevents a ratio from doing work it cannot do. Mobilisation can describe scale and participation; only additionality and outcome evidence can establish public value.

\section{A market-data illustration}
Mobilisation metrics answer different questions. Convergence reports that, across its historical dataset, each concessional dollar including guarantees and insurance attracted about 3.76 dollars of commercial capital; transactions above \USD100 million reached 5.46. Excluding concessional guarantees changes the historical leverage ratio to 4.37 and the private-sector mobilisation ratio to 2.5 \citep{Convergence2025State}. The arithmetic changes because the denominator changes, not because additional money arrives.

\begin{table}[htbp]
\caption{A minimum mobilisation scorecard}
\begin{tabularx}{\textwidth}{@{}p{0.24\textwidth}Y Y@{}}
\toprule
\textbf{Metric} & \textbf{Numerator / denominator} & \textbf{Interpretation risk}\\
\midrule
Transaction volume & All committed finance & Counts public capital and says nothing about causality\\
Concessional leverage & Commercial capital / concessional face amount & Sensitive to guarantees and definition of commercial\\
Private mobilisation & Attributed private capital / defined public intervention & Depends on causality and pro-rating rules\\
Grant-equivalent leverage & Private capital / present-value public subsidy & Better cost basis but model-dependent\\
Impact per public cost & Verified incremental outcome / risk-adjusted public cost & Stronger public-value lens, harder to measure\\
\bottomrule
\end{tabularx}
\end{table}

\begin{worked}{One deal, four headlines}
A fund combines \USD15 million funded concessional capital, a \USD10 million guarantee, \USD25 million market-rate DFI capital and \USD75 million private capital.

\begin{workedcalc}
Total transaction volume = \workedresult{\USD125m}\par
Private / concessional face amount = \(75/25 = \workedresult{3.0x}\)\par
Private / funded concessional amount = \(75/15 = \workedresult{5.0x}\)\par
Private / all public face amount = \(75/50 = \workedresult{1.5x}\)
\end{workedcalc}

\workedinsight None of the four headlines is intrinsically false. Each needs a precise label, denominator, guarantee treatment and attribution rule.
\end{worked}

\section{OECD amounts mobilised}
OECD methods define attribution by instrument and pro-rate when several official providers participate, reducing double counting. Mobilised finance is reported gross and may include domestic private finance, so it cannot simply be added to cross-border private-flow statistics \citep{OECD2026Methods}.

\section{High leverage can be weak additionality}
A small public commitment in an established middle-income renewable market may yield high leverage and little causal effect. A lower ratio in an LDC may represent a meaningful first transaction. Compare the ratio with risk, income, sector maturity, impact, duration and subsidy cost.

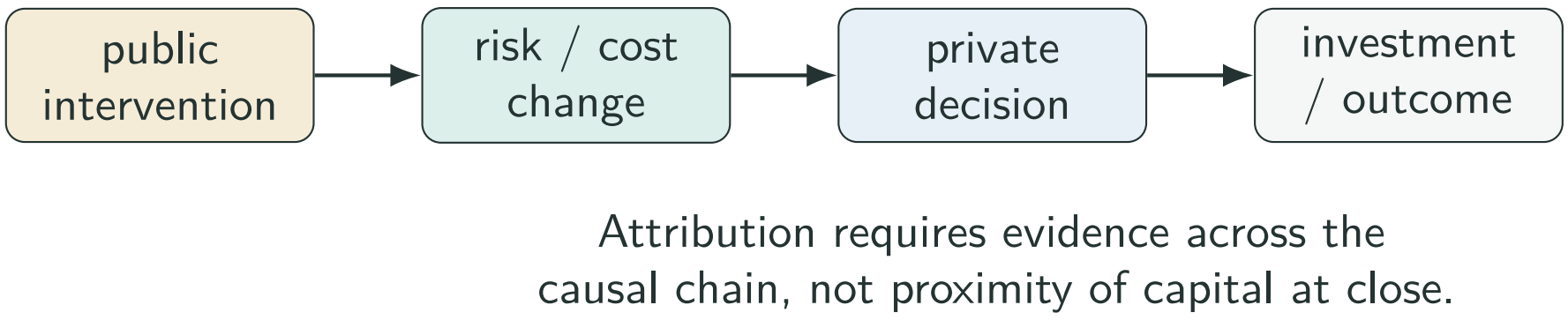
\begin{figure}[htbp]
\centering
\begin{tikzpicture}[every node/.style={font=\sffamily\small,align=center}]
\node[draw,fill=BFLightGold,rounded corners,text width=2.05cm,minimum height=1cm] (p) {public intervention};
\node[draw,fill=BFMint,rounded corners,right=8mm of p,text width=2.05cm,minimum height=1cm] (r) {risk / cost change};
\node[draw,fill=BFLightBlue,rounded corners,right=8mm of r,text width=2.05cm,minimum height=1cm] (i) {private decision};
\node[draw,fill=BFVeryLight,rounded corners,right=8mm of i,text width=2.05cm,minimum height=1cm] (o) {investment / outcome};
\draw[-{Latex},thick] (p)--(r); \draw[-{Latex},thick] (r)--(i); \draw[-{Latex},thick] (i)--(o);
\node[below=4mm of i,text width=7.5cm] {Attribution requires evidence across the causal chain, not proximity of capital at close.};
\end{tikzpicture}
\caption{Mobilisation as a causal claim}
\end{figure}

\section{Mobilisation as an attribution system}

Mobilisation measures should answer ``whose capital changed because of whose intervention, and when?'' Direct mobilisation is capital causally linked to the official intervention at transaction close. Indirect mobilisation is more difficult: it may include later investment influenced by demonstration, but attribution decays with time and competing causes.

The joint DFI methodology creates comparability by defining instrument-specific attribution rules, yet the result remains a reporting convention rather than a complete measure of development effectiveness \citep{DFI2020Joint,DFI2023Joint}. A dollar mobilised is not automatically a dollar additional, concessionality-efficient, or impactful.

\subsection{Use a metric dashboard}

Report at least four denominators:

\begin{enumerate}
  \item commercial capital mobilised per dollar of development-finance face value;
  \item per dollar of grant equivalent or risk-equivalent subsidy;
  \item per dollar of expected public loss; and
  \item per unit of verified outcome.
\end{enumerate}

These ratios answer different questions. Face-value leverage describes capital structure. Grant-equivalent leverage compares unlike instruments. Expected-loss leverage describes risk budget. Outcome efficiency connects finance to public value.

\begin{worked}{Why denominator discipline matters}
A \$100 guarantee with a \$6 risk-equivalent subsidy mobilises \$200 of lending.

\begin{workedcalc}
Face-value mobilisation = \(200/100 = \workedresult{2.0\times}\)\par
Subsidy-equivalent mobilisation = \(200/6 = \workedresult{33.3\times}\)
\end{workedcalc}

\workedinsight Neither ratio is intrinsically wrong. Publishing only the second, without the \$100 contingent exposure, would conceal the public balance-sheet risk.
\end{worked}

Avoid double counting across sponsors, co-guarantors, and intermediaries. Publish whether amounts are commitments or disbursements, gross or net, direct or indirect, and whether refinancing replaces earlier counted capital.

\begin{takeaways}
\begin{itemize}
  \item Always disclose numerator, denominator, guarantee treatment, attribution and date.
  \item Face-value leverage is not the same as public-cost efficiency.
  \item Ratios must be interpreted against difficulty and additionality.
\end{itemize}
\end{takeaways}
\begin{reviewbox}
\begin{enumerate}
  \item Why does excluding a guarantee from the denominator raise leverage without mobilising another dollar? \answerref{ans:17.1}
  \item Which metric would best compare a grant and a guarantee with the same face value? \answerref{ans:17.2}
\end{enumerate}
\end{reviewbox}

\chapter{Impact measurement, verification and learning}
\learningobjectives{
  \item build a theory of change from activity to impact;
  \item distinguish outputs, outcomes and additional impact;
  \item design verification and learning proportional to decision risk.
}

Impact measurement begins with causality, not a catalogue of SDG icons. A theory of change states how capital enables activities, how activities produce outputs, how outputs change outcomes and which external conditions must hold.

\begin{figure}[htbp]
\centering
\begin{tikzpicture}[node distance=6mm,every node/.style={font=\sffamily\footnotesize,align=center,rounded corners,minimum width=2.05cm,minimum height=9mm}]
\node[draw,fill=BFLightGold] (in) {inputs};
\node[draw,fill=BFMint,right=of in] (act) {activities};
\node[draw,fill=BFLightBlue,right=of act] (out) {outputs};
\node[draw,fill=BFMint,right=of out] (outc) {outcomes};
\node[draw,fill=BFLightGold,right=of outc] (imp) {impact};
\foreach \a/\b in {in/act,act/out,out/outc,outc/imp}\draw[-{Latex},thick,BFDeep](\a)--(\b);
\node[below=5mm of in,text width=2cm] {capital, TA};
\node[below=5mm of act,text width=2cm] {build, lend, train};
\node[below=5mm of out,text width=2cm] {MW, loans, clinics};
\node[below=5mm of outc,text width=2cm] {reliable power, income, health};
\node[below=5mm of imp,text width=2cm] {welfare change versus counterfactual};
\end{tikzpicture}
\caption{A results chain}
\end{figure}
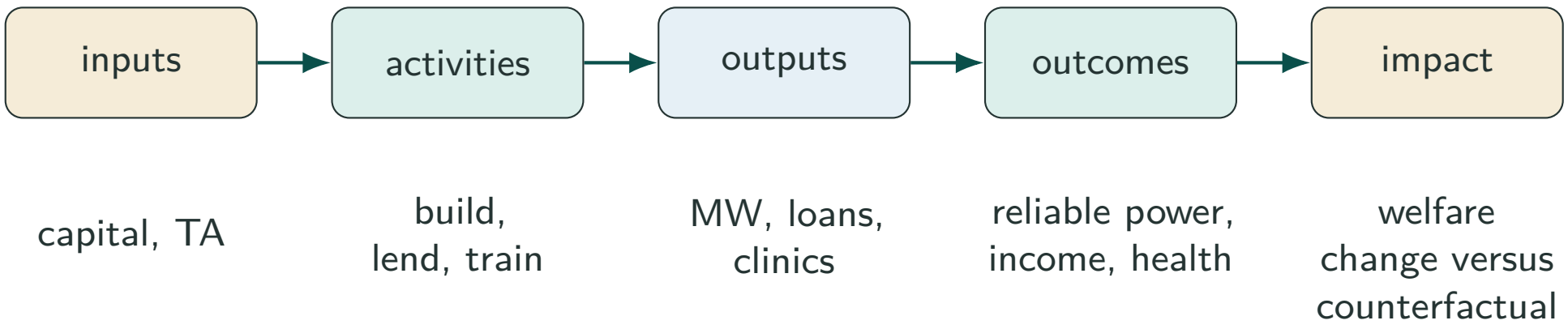

\section{Build a balanced indicator set}
For each intended outcome, define unit, population, baseline, target, frequency, owner, data source, verification and disaggregation. Add adverse indicators: displacement, tariff burden, job quality, emissions leakage, biodiversity loss, complaints and fiscal exposure.

\begin{worked}{From marketing metric to decision metric}
``People reached'' is an output-like count. It does not establish service quality, affordability or causality.

\begin{workedcalc}
Reach: new verified connections\par
Quality: hours of reliable service and outages\par
Affordability: effective tariff / household income\par
User experience: complaints and resolution\par
Outcome: change in productive use
\end{workedcalc}

\workedinsight A decision-useful indicator set connects reach to service, burden and outcome. Attribution may require a comparison group or a credible contribution analysis.
\end{worked}

\section{Evaluation}
Randomised evaluation is rarely feasible for large infrastructure. Alternatives include matched comparison, difference-in-differences, before-after with contribution analysis, process tracing, independent engineering verification and qualitative beneficiary research. The method should fit the decision and stakes.

The 2025 OECD guidance recommends mixed methods, ex-ante and ex-post evaluation, disclosure of financial and impact data and resources dedicated to monitoring \citep{OECD2025Guidance}. The World Bank's independent evaluation of early IFC blended operations found realised beneficiary and market effects in evaluated projects but also high transaction cost and inadequate IFC returns in several cases, illustrating why impact and financial performance must be assessed together \citep{IEG2020IFC}.

\section{From a theory of change to decision-useful evidence}

Impact measurement begins with a causal model: inputs enable activities; activities produce outputs; outputs change outcomes; outcomes contribute to longer-term impact. Every arrow rests on an assumption. The measurement plan should test the assumptions most capable of invalidating the development thesis.

\subsection{Choose the counterfactual proportionately}

Randomised designs can identify causal effects when treatment can be assigned ethically and implementation is stable. Quasi-experimental methods use comparison groups or thresholds. Contribution analysis is more suitable for complex systems where many actors and mechanisms interact. Before-after data alone show change, not causation.

The Operating Principles for Impact Management require integration of impact across strategy, origination, portfolio management, exits, and independent verification \citep{IFC2024ImpactPrinciples}. For labelled bonds, ICMA's 2024 handbook emphasises transparent allocation and impact reporting while acknowledging methodological limits \citep{ICMA2024Impact}. Both approaches make governance and data quality part of impact practice.

\begin{designcheck}{Indicator specification}
For each indicator record: definition; unit; numerator and denominator; baseline; target; frequency; disaggregation; source system; responsible owner; verification method; material exclusions; and treatment of missing or revised data.
\end{designcheck}

Distribution matters. An increase in total connections can coexist with declining access among low-income or rural groups. Track affordability, service quality, inclusion, and adverse effects alongside volume. Verification should be risk-based: self-reporting may suffice for low-stakes operational data; outcome payments or public claims require stronger assurance.

\begin{takeaways}
\begin{itemize}
  \item Outputs are not outcomes; outcomes are not automatically attributable impact.
  \item Measure negative effects and distribution, not only aggregate benefits.
  \item Evaluation should inform redesign and subsidy step-down.
\end{itemize}
\end{takeaways}
\begin{reviewbox}
\begin{enumerate}
  \item Convert ``number of SME loans'' into an outcome-oriented indicator set. \answerref{ans:18.1}
  \item When would contribution analysis be more suitable than randomisation? \answerref{ans:18.2}
\end{enumerate}
\end{reviewbox}

\chapter{Governance, transparency and the strongest critiques}
\learningobjectives{
  \item apply the OECD and DFI principles;
  \item state the strongest critiques without assuming they are solved by design;
  \item identify which development problems require grants, policy or public provision instead.
}


\subsection{The risk the standards police}

Recall the two ideas that anchor the whole enterprise. The first is additionality: concessional support should do something private capital would not have done on its own terms. The second is mobilisation: the purpose of the subsidy is to pull commercial money in behind it, not to stand in for it. Strip away either and blended finance can become an expensive way of financing deals the market would have funded regardless. The difficulty is that additionality is hard to prove and easy to assert. Sponsors have an incentive to describe the concession as decisive, and lenders ordinarily welcome cheaper risk. Standards are the field's structured skepticism toward those claims. They ask, before the money moves, whether the development case is real, whether the subsidy is the smallest one that will do the job, and whether the intervention strengthens the surrounding market or quietly distorts it.

\subsection{The OECD DAC Blended Finance Principles}

The most widely cited high-level standard is the set of five OECD Development Assistance Committee (DAC) Blended Finance Principles, supported by detailed implementation guidance in the OECD's 2025 update. They speak primarily to donors and policymakers---the providers of the concessional layer---and set the policy frame within which more operational rules sit \citep{OECD2025Guidance}.

\begin{keyterm}{OECD DAC Blended Finance Principles}
Five high-level principles covering development rationale, mobilisation, local context, partnership, and transparency and results.
\end{keyterm}

The principles require practitioners to:
\begin{enumerate}
  \item anchor the intervention in a clear development rationale;
  \item design the intervention to mobilise additional commercial finance;
  \item tailor it to local context and market development;
  \item create effective partnerships with aligned roles and incentives; and
  \item monitor results transparently and accountably.
\end{enumerate}
The local-context principle deserves emphasis. A concessional guarantee that allows an international bank to underprice a capable domestic lender may win a transaction while weakening the market it was intended to build.

\subsection{From policy to the deal table---the DFI Enhanced Principles}

Where the DAC principles guide donors, the DFI Enhanced Principles for Blended Concessional Finance guide participating DFIs. Developed by the DFI Working Group, they provide operational disciplines for institutions channeling concessional resources into private-sector projects \citep{DFI2020Joint,DFI2023Joint}.

\begin{keyterm}{DFI Enhanced Principles}
Operational principles addressing rationale, crowding-in and minimum concessionality, commercial sustainability, reinforcement of markets and high standards.
\end{keyterm}

The five enhanced principles require:
\begin{enumerate}
  \item a documented rationale for using concessional finance;
  \item crowding-in and minimum concessionality;
  \item a path to commercial sustainability;
  \item reinforcement rather than distortion of markets; and
  \item high environmental, social, governance and integrity standards.
\end{enumerate}

The second enhanced principle, \emph{minimum concessionality}, is operationally central. Chapter 12 introduced it as the rule that a transaction should receive the smallest robust subsidy that achieves the additional outcome. Here it reappears as a governance commitment: the deal team must turn the risk of subsidising an unnecessary concession into a quantified and defensible decision.

\subsection{Shared values and intergovernmental expectations}

Two further reference points widen the circle. The Tri Hita Karana (THK) Roadmap for Blended Finance is less a rulebook than a values-and-impact framework, built to bring donors, DFIs, and the private sector onto a shared set of principles and a common language of impact. Its contribution is convergence: getting parties with very different mandates to agree on what "good" looks like.

\begin{keyterm}{Tri Hita Karana Roadmap}
A values and impact framework intended to align donors, development institutions and private investors around shared principles and development outcomes.
\end{keyterm}

The most authoritative recent statement is intergovernmental. The Compromiso de Sevilla---the outcome document of the Fourth International Conference on Financing for Development (FfD4), adopted in Sevilla, Spain, in 2025---sets out what governments collectively expect of blended finance.

\begin{keyterm}{Compromiso de Sevilla}
The 2025 outcome document of the Fourth International Conference on Financing for Development, setting intergovernmental expectations for development finance, private-capital mobilisation, country ownership and accountability \citep{UN2025Sevilla}.
\end{keyterm}

Its principal calls are to:

\begin{itemize}

\item focus on sustainable development impact, not merely the quantity and degree of leverage achieved;

\item promote country ownership by aligning finance with national priorities;

\item ensure both financial and development additionality, alongside genuine project viability;

\item share risk and rewards fairly among public and private partners;

\item operate transparently, with clear monitoring and accountability; and

\item use risk-sharing, guarantees, local-currency finance and foreign-exchange instruments where they support additional finance and development impact. The document also supports guarantee platforms and early-stage catalytic finance for least developed countries \citep{UN2025Sevilla}.

\end{itemize}

Read together, the OECD and DFI frameworks place two commitments at the front: a genuine development rationale and mobilisation of additional commercial capital. Minimum concessionality then governs the subsidy. The standards are the field's attempt to prevent public money from buying what private money would have bought anyway.

\begin{caution}{Principles must become practice}
A signed principle changes nothing by itself. A commitment to additionality or minimum concessionality is only as credible as the deal-level rationale, pricing evidence, monitoring data and independent verification that others can examine.
\end{caution}


Every powerful idea attracts critics, and blended finance has attracted many from people who want development finance to work better. This chapter states the principal objections in their strongest form and then tests the best response. The purpose is not to prosecute or defend the field, but to identify the conditions under which a transaction earns its public support.

\subsection{Critiques of scale and reach}

\subsubsection*{1. Billions, not trillions}
The 2015 ``billions to trillions'' narrative suggested that modest public resources could unlock private finance at a scale commensurate with the Sustainable Development Goals. A decade later, Convergence's tracked market recorded approximately US\$18 billion in 2024 against a global annual SDG financing gap measured in trillions \citep{Convergence2025State,UNDESA2026FSDR}. Blended finance plainly cannot fill that gap by itself.

The strongest response rejects the premise that one instrument should replace domestic revenue, public expenditure, regulation, grants, ODA and ordinary commercial investment. Blending is a targeted intervention for a project, portfolio or market barrier. Its legitimate ambition is to change an otherwise constrained decision at reasonable public cost and, where possible, help a market mature. This narrower claim is defensible, but it is far less expansive than the original slogan.

\subsubsection*{2. The wrong places}
Blended activity tends to concentrate where a viable revenue model already exists, including energy and financial services, and to reach the poorest or most fragile markets less consistently. Convergence reported that the LDC share of its climate-blended flows fell sharply in 2024 \citep{Convergence2025Climate}. This pattern challenges claims that financial engineering automatically directs capital toward greatest need.

The honest response is not to force a blend into every setting. Where no credible payer or cash flow exists, grants, public provision or policy reform may be the appropriate instrument. Blending should be judged on whether it expands access in contexts that can become financially durable, while public finance remains central where commercial repayment is neither feasible nor equitable.

\subsection{Critiques of purpose and risk}

\subsubsection*{3. Subsidising private profit}
Public or philanthropic capital can improve the risk-adjusted return of private investors. If those investors would have participated anyway, the intervention transfers value without producing additional finance or development impact. In social sectors it can also change who controls a service, who bears cost and who receives returns.

The response is discipline: a credible counterfactual, competitive evidence, transparent pricing and minimum concessionality. The concessional provider should state what would not happen without support, quantify the gap and record why a smaller intervention would fail. Independent reviews continue to find weaknesses in additionality disclosure, so the burden cannot be satisfied by a sponsor assertion alone \citep{IEG2023Additionality,PWYF2025Additionality}.

\begin{keyterm}{Crowding out}
Public or concessional capital displacing or subsidising private investment that would have occurred on acceptable terms without the intervention.
\end{keyterm}

\begin{keyterm}{Marketisation}
The conversion of a service or public responsibility into an investable revenue stream. The term draws attention to distribution, accountability and affordability, not only financeability.
\end{keyterm}

\subsubsection*{4. Transferring risk to public balance sheets}
Guarantees and first-loss instruments can move risk from private investors to governments, donors or development institutions. A contingent obligation may appear inexpensive before claims occur, then impose fiscal or institutional cost during a correlated downturn.

The reply cannot be that guarantees are ``unfunded'' and therefore cheap. It must be a full risk account: maximum exposure, expected and stress loss, premium, capital allocation, concentration, claims timing, recovery and who ultimately funds payment. A guarantee can be good public policy when it targets a defined risk and produces additional outcomes at lower expected cost than alternatives; the same instrument can conceal weak pricing or fiscal exposure when these quantities are not disclosed \citep{IEG2025Guarantees}.

\begin{keyterm}{Contingent liability}
An obligation that becomes payable if a specified future event occurs. Its uncertainty affects timing, not the need to identify, value, stress-test and disclose the exposure.
\end{keyterm}

\subsection{Critiques of integrity and design}

\subsubsection*{5. Impact washing}
Development impact is not automatic when a transaction carries an SDG label. Inconsistent indicators, output-only reporting and sponsor self-assessment can make claims difficult to verify. A project may mobilise capital while producing weak access, affordability or distributional results.

The response is an evidence architecture: an explicit theory of change; baseline and target; disaggregated indicators; negative effects and grievances; independent verification; and an evaluation design proportionate to the claim. Harmonised indicator frameworks can improve consistency, but they do not replace causal reasoning or disclosure \citep{ICMA2024Impact,IFC2024ImpactPrinciples}.

\begin{keyterm}{Impact washing}
The presentation of a development or environmental claim that exceeds the relevance, quality, transparency or verification of the evidence.
\end{keyterm}

\subsubsection*{6. Complexity and weak replicability}
Blended transactions combine mandates, instruments, currencies, reporting systems and legal regimes. Bespoke negotiation can be slow and costly. A structure that closes once may depend on an unusual sponsor, donor window or regulatory treatment and therefore resist replication.

The response is selective standardisation. Eligibility rules, guarantee contracts, reporting definitions, data rooms and portfolio tests can be reused. Country risk, affordability, market failure and subsidy sizing still require contextual analysis. The goal is not to copy a fixed first-loss percentage; it is to reuse the process and documents while preserving diagnosis.

\subsection{A balanced verdict}

Blended finance is most defensible when it performs a narrow job: it addresses a documented barrier for a viable activity, mobilises genuinely additional capital, uses the least public advantage necessary, allocates risk to parties able to manage it, protects affected people and contains a path to reduced support. It is poorly suited to replacing public finance, creating revenue where no payer exists, or proving impact through a closing announcement.

The low-mobilisation and wrong-geography critiques are connected but not reducible to arithmetic alone. Weak revenue and high correlated risk make commercial participation difficult; institutional capacity, policy, power and distribution also shape which projects become investable. A good appraisal therefore asks two questions together: can this structure work financially, and should this development problem be structured as an investment at all?

\section{Two further critiques: macro risk and power}
International capital may transfer currency and debt risk to borrowers, users or governments that are less able to bear it. A transaction can therefore report private mobilisation while increasing vulnerability to depreciation or external refinancing. The appraisal must trace the final risk holder under both the base and stress case.

Complex structures can also shift decision-making power away from recipient-country institutions and affected communities. Country ownership requires more than alignment language: it requires authority over priorities, transparent fiscal exposure, local participation, accessible remedy and evidence that the structure builds rather than bypasses domestic capability.

The 2026 UN report argues that mobilisation pursued in isolation has fundamental limitations, tends to favour countries closest to profitability and does not itself reduce underlying capital costs or debt vulnerability \citep{UNDESA2026FSDR}. These are empirical and political-economy challenges, not objections that can be dismissed by repeating the word ``additionality''.

\section{What the tool is good for}
Blended finance is strongest when a defined, addressable barrier prevents a project or asset class with a credible revenue model and development case from attracting commercial capital; the intervention can be measured, competitively priced, governed and reduced over time.

It is weak when the service lacks a payer, the principal barrier is governance or conflict, the project is economically unsound, users cannot afford the tariff, public liabilities are hidden, or the required concession is permanent. Grants, public provision, policy reform or debt relief may then be more appropriate.

\begin{casebox}{Independent evaluations change the story}
The independent evaluation of IFC blended-finance operations found commercial sustainability and development benefits in the small evaluated cluster, but also complexity, slow disbursement, currency effects and inadequate IFC returns. The independent Climate Investor One evaluation documented active, cancelled, stalled and operational projects rather than presenting close as success. Case evidence is most useful when it includes friction and failure \citep{IEG2020IFC,FMO2023CIOEvaluation}.
\end{casebox}

\section{Governance for contested public value}

Blended finance combines public purpose with private contracts, so it must satisfy both fiduciary and democratic forms of accountability. Investment committees test financial discipline; public authorities and affected communities test legitimacy, distribution, and remedy.

\subsection{A proportional transparency regime}

Publish the development rationale, additionality claim, instrument and economic subsidy, mobilisation method, expected outcomes, safeguards, and aggregate performance. Legitimate commercial confidentiality can protect proprietary pricing or personal data, but it should not hide the public risk allocation or prevent evaluation.

\begin{caution}{The critique checklist}
\begin{itemize}
  \item \textbf{Subsidy capture:} are private returns above what residual risk warrants?
  \item \textbf{Cherry-picking:} are easy markets selected to maximise leverage?
  \item \textbf{Fiscal opacity:} are guarantees and termination liabilities reported?
  \item \textbf{Policy displacement:} does the deal postpone reform or public investment?
  \item \textbf{Weak ownership:} did recipients shape the design and retain capacity?
  \item \textbf{Poor evidence:} are targets presented as achieved impact?
\end{itemize}
\end{caution}

The strongest response to critique is not a statement of principles but auditable design evidence. The OECD guidance calls for monitoring, transparency, partnership, and local context alongside additionality and minimum concessionality \citep{OECD2025Guidance}. Governance should therefore include conflict registers, independent valuation, beneficiary grievance mechanisms, ex-post evaluation, and publication of material deviations.

Alternatives must remain visible. Grants dominate when repayment is unavailable; public provision dominates where universal access and natural monopoly are central; policy reform dominates where a regulatory barrier is binding; and unblended commercial finance dominates when the market already accepts the risk.

\begin{takeaways}
\begin{itemize}
  \item Principles are decision tools only when evidence, disclosure and remedy accompany them.
  \item Blended finance is a narrow instrument, not a substitute for public finance or reform.
  \item Strong case evidence includes outcomes, cost, failure and counterfactual---not only capital raised.
\end{itemize}
\end{takeaways}
\begin{reviewbox}
\begin{enumerate}
  \item Give one condition under which each of grants, public provision and policy reform is preferable to blending. \answerref{ans:19.1}
  \item Why does compliance with a principle not prove that a critique has been resolved? \answerref{ans:19.2}
\end{enumerate}
\end{reviewbox}

\partopener{VI}{Applications, cases and the frontier}{Sector economics determine what can be financed; case evidence determines what should be believed.}

\chapter{Sector playbooks}
\learningobjectives{
  \item relate sector revenue models to financing instruments;
  \item explain why adaptation and social sectors mobilise less private capital;
  \item apply sector-specific cautions.
}

Blended finance is not sector-neutral. Revenue model, ticket size, construction period, payer quality, currency and the distribution of benefits determine which risks can be transferred and which must remain public. The market data in this chapter describe Convergence's tracked transactions, not the universe of all development or climate finance.

\subsection{Climate mitigation and renewable energy}

Climate-related transactions account for a large share of the tracked blended-finance market, with mitigation receiving far more capital than adaptation. Renewable energy is especially prominent because the asset produces a measurable commodity, can use long-term offtake contracts and is supported by mature engineering and performance data \citep{Convergence2025Climate}.

Commercial maturity of the technology does not eliminate country risk. The cost of capital for a solar or wind project may remain substantially higher in an emerging market because of currency volatility, offtaker credit, grid constraints, policy uncertainty and the depth of local debt markets. An identical panel can therefore have a very different NPV depending on financing location \citep{IEA2024Cost}.

The instrument should follow the barrier:
\begin{itemize}
  \item a payment guarantee may address a creditworthy but uncertain offtaker;
  \item local-currency debt or a hedge may address revenue--debt mismatch;
  \item completion support may address construction and commissioning;
  \item project-preparation grants may address a thin or poorly developed pipeline; and
  \item first-loss capital should be used only if modelled residual loss prevents the senior tranche from clearing an investor's threshold.
\end{itemize}

\subsection{Financial institutions and MSME portfolios}

Financial-institution transactions use local banks, microfinance institutions or other lenders to reach borrowers too small for a cross-border investor to underwrite directly. A portfolio structure can diversify idiosyncratic risk and use an existing distribution network. It can also conceal whether finance reached the intended segment.

\begin{keyterm}{Financial inclusion}
Access to affordable, appropriate and responsible payments, savings, credit and insurance for households and enterprises underserved by the formal financial system.
\end{keyterm}

A strong risk-sharing facility defines eligible borrowers, additional lending, baseline behaviour, underwriting standards, concentration limits and reporting. Claims data should show whether the lender expanded into a new segment or merely transferred loss on business it already intended to originate. Technical assistance is most useful when it creates durable capability in credit assessment, product design or customer protection.

\subsection{Agriculture and food systems}

Agriculture combines weather, price, seasonality, small-ticket and data risks. These risks are often correlated: a drought can affect many borrowers at once, reducing the diversification benefit of a loan portfolio. A simple first-loss cushion may therefore be insufficient or excessively expensive.

Possible structures combine portfolio risk sharing with technical assistance, index or indemnity insurance, warehouse-receipt finance, value-chain contracts and local-currency lending. The development analysis should extend beyond loan volume to farmer income, resilience, land and labour effects, gender, food security and who pays the insurance or guarantee cost.

\subsection{Infrastructure}

Transport, water, digital and other infrastructure require large upfront capital, long operating lives and complex public interfaces. Project finance can allocate construction and operating risk, but it cannot resolve an unaffordable tariff, an insolvent offtaker or a weak procurement process. Long tenor and local currency may be genuine financing gaps; demand and public-payment risk may require policy or budget reform.

\begin{keyterm}{Viability-gap funding}
A capital grant covering a defined portion of project cost when the economically justified service cannot support the full capital cost through affordable user charges or other revenue.
\end{keyterm}

Viability-gap funding should be tied to transparent procurement, an independently tested affordability model and the least grant required for a sustainable service. Otherwise it can compensate for an inflated capital cost or transfer demand risk to the public without improving value for money.

\subsection{Health and education}

Health and education can have revenue through public purchasing, insurance, tuition, employer payments or targeted user fees, but the presence of revenue does not establish a suitable investment. Affordability, universal access, quality and public accountability constrain what can be charged and whom a provider may exclude.

Outcome-based finance may fit a preventive programme when an outcome purchaser is willing to pay for verified results but the service provider cannot borrow against ordinary user revenue. A guarantee may fit a provider with a credible payer and a defined credit constraint. A grant or public contract remains more appropriate where benefits are public, beneficiaries cannot pay and no reliable outcome purchaser exists.

\subsection{Climate adaptation}

Adaptation remains a small share of tracked climate-blended flows. Its benefits often take the form of avoided loss, resilience or a public good rather than a cash sale. A flood barrier protects households and infrastructure but may not generate a direct revenue stream. Forcing debt into such a project can create an artificial payer rather than a sustainable financing model \citep{Convergence2025Climate}.

Private participation is possible where an identifiable beneficiary, utility, insurer or public purchaser can pay. Relevant instruments include resilience-linked public contracts, insurance, availability payments and grants combined with commercial finance for revenue-producing components. Metrics should measure physical resilience and distribution of avoided loss, not only finance mobilised.

\subsection{Geography and concentration}

Sub-Saharan Africa appears frequently in transaction counts while median ticket sizes remain lower than in some other regions. Least developed countries, small island developing states and fragile settings receive a limited share of tracked capital, and the share can vary markedly from year to year \citep{Convergence2025State,Convergence2025Climate}.

Geographic concentration reflects more than risk. It reflects sponsor capability, project preparation, donor mandates, legal systems, data, transaction size and the availability of intermediaries. Country-level analysis should therefore distinguish:
\begin{itemize}
  \item need from an investable and additional pipeline;
  \item local from foreign commercial capital;
  \item commitment from disbursement;
  \item public risk retained from private risk transferred; and
  \item a temporary crisis response from durable market development.
\end{itemize}

\subsection{Real estate and tourism}

In real estate and tourism, blended structures may support affordable housing, green retrofits, resilient infrastructure or smaller locally owned enterprises. Common constraints include long payback periods, local-currency revenue against hard-currency debt and uncertainty about a green or resilience premium.

\begin{keyterm}{Green premium}
The additional price or revenue attributable to a lower-carbon or more resilient asset. It should be supported by market evidence rather than assumed in a base-case model.
\end{keyterm}

The diagnostic remains consistent across sectors: name the revenue model, payer, risk and market failure; select the least distorting instrument; then test affordability, additionality, downside and exit. The sector changes the facts, not the discipline.

Convergence recorded \USD15.5 billion across 84 climate-blended transactions in 2024. Across 2019--2024, 70\% of blended flows targeted climate outcomes; mitigation received 64\% of climate flows while adaptation received 13\%. In 2024, the share of LDCs in the climate-blended market fell from 23\% to 5\% \citep{Convergence2025Climate}. These figures describe Convergence's tracked market, not all climate or development finance.

\begin{table}[htbp]
\caption{Sector logic and common instruments}
\begin{tabularx}{\textwidth}{@{}p{0.16\textwidth}p{0.25\textwidth}YY@{}}
\toprule
\textbf{Sector} & \textbf{Revenue model} & \textbf{Frequent barrier} & \textbf{Possible response}\\
\midrule
Renewable energy & Power purchase or merchant revenue & Offtaker, FX, construction, grid & Guarantee, local currency, completion support\\
Adaptation & Avoided loss, public budget, service fees & Benefits diffuse; revenue weak & Grant, resilience payment, insurance, public procurement\\
Agriculture & Sales and value-chain contracts & Weather, smallholder data, seasonality & Portfolio guarantee, TA, insurance\\
Financial inclusion & Interest and fee income & Thin credit history, small tickets & Risk-sharing facility, data/TA, on-lending\\
Water and sanitation & Tariffs and public payments & Affordability, political tariff risk & Viability-gap grant, payment support, outcome funding\\
Health and education & Public/insurance payments or fees & Affordability, quality, weak payer & Public contract, outcome payment, targeted guarantee\\
Housing & Sale, rent or mortgage cash flow & Tenor, affordability, green premium & Long-term local debt, credit enhancement, targeted grant\\
\bottomrule
\end{tabularx}
\end{table}

\section{Mitigation and energy}
Power has a measurable product and contractual cash flow, making risk mitigation feasible. Yet guarantees should not entrench insolvent utilities or unrealistic tariffs. Sector reform and payment discipline remain primary.

\section{Adaptation}
A flood barrier produces avoided loss rather than a conventional sale. Private participation is possible where beneficiaries or insurers can pay, but public procurement and grants remain central. Adaptation metrics should track resilience outcomes, not only capital deployed.

\section{Agriculture and MSME finance}
Portfolio structures diversify small exposures and use local lenders' distribution. Technical assistance must improve underwriting and borrower capability; guarantee claims should be analysed for whether banks genuinely expanded eligible lending.

\section{Social sectors}
It is inaccurate to say health and education never have revenue. They may have public purchasing, insurance, tuition or employer payments. The development question is whether financing preserves access, quality and affordability. A guarantee cannot compensate for the absence of a credible payer.

\section{Sector structure before instrument structure}

Sector playbooks are useful only when they capture the source of revenue, principal risks, implementation chain, and public objective. A copied capital stack cannot compensate for a misunderstood sector.

\subsection{Energy and infrastructure}

Key variables include construction interface, grid connection, dispatch, offtaker solvency, tariff indexation, and currency. Where technology is proven but the public counterparty is weak, a targeted payment guarantee plus utility reform may be more suitable than project first loss. High financing costs can materially increase the delivered cost of clean energy in emerging markets \citep{IEA2024Cost}.

\subsection{Agriculture and nature}

Seasonality, weather correlation, fragmented producers, land rights, commodity prices, and weak data interact. Portfolio guarantees should retain lender risk and pair finance with agronomy, insurance, aggregation, and market access. Nature revenue often depends on uncertain carbon or ecosystem-service markets, requiring conservative price and permanence assumptions.

\subsection{Health, education and social services}

Outcomes may not generate cash for repayment. The relevant payer can be government, insurer, donor, employer, or household. Outcome payments can fit preventive interventions when a credible payer values avoided future cost; a loan guarantee cannot repair a permanent affordability gap.

\subsection{SMEs and financial inclusion}

The constraint may be information, collateral rules, servicing cost, or lender capability. A risk-sharing facility without changes in underwriting and incentives can expand protected volume but not durable inclusion. Disaggregate access, price, approval, arrears, and repeat borrowing by relevant customer groups.

\begin{designcheck}{Sector adaptation}
For any sector, state: revenue payer; currency; asset life; construction and operating bottlenecks; loss correlation; affordability limit; safeguard risks; data availability; and the plausible route from subsidy to an unsubsidised market.
\end{designcheck}

\begin{takeaways}
\begin{itemize}
  \item Revenue model determines what private capital can underwrite.
  \item Low mobilisation in adaptation and social sectors is often structural, not a failure of imagination.
  \item Sector instruments should not postpone necessary policy, tariff or public-budget decisions.
\end{itemize}
\end{takeaways}
\begin{reviewbox}
\begin{enumerate}
  \item Why may an outcome payment fit a preventive-health programme better than a loan guarantee? \answerref{ans:20.1}
  \item What must be true before a utility payment guarantee is developmentally sustainable? \answerref{ans:20.2}
\end{enumerate}
\end{reviewbox}

\chapter{Eleven cases: structure, evidence and lesson}
\learningobjectives{
  \item distinguish announced targets from evaluated results;
  \item compare mobilisation through subordination, guarantees, platforms and policy-linked intermediation;
  \item extract a replicable mechanism rather than copy a whole transaction.
}


Every preceding chapter has built a piece of the machine: the rationale for blending public and private money, the instruments that do the blending, and the way risk and return are sliced and redistributed among the parties. This chapter puts the machine on the workbench. We take real transactions --- money that actually moved, from named investors, into named markets --- and take them apart layer by layer. The aim is not to admire these deals but to see how their parts fit together, so that when a term sheet of your own crosses your desk you can recognize the structure beneath the marketing.

\subsection{The SDG Loan Fund: anatomy of a template}

In 2023 the approximately US\$1.1 billion SDG Loan Fund reached financial close. It was designed to address a persistent problem: how to give insurers and pension funds access to a diversified emerging-market private-credit portfolio on terms compatible with their risk mandates. It rewards close study because the transaction documents disclose the main layers and roles clearly \citep{FMO2023SDG,Allianz2023SDG}.

Figures here are approximate and rounded to the sizes reported at each transaction's closing. Blended-finance deals are routinely described in ranges as commitments are finalized; the structure, not the third decimal place, is what matters.

Build the deal from the bottom. At its base is a portfolio of private-sector loans across multiple regions and SDG themes. FMO committed US\$111 million of junior capital that absorbs losses before the senior claims. The MacArthur Foundation provided a US\$25 million unfunded guarantee as contingent additional protection. Above those layers sits approximately US\$1 billion of senior capital led by Allianz insurance portfolios and including Skandia and FMO. The guarantee does not mean that US\$25 million independently ``mobilised'' the entire senior tranche: mobilisation depends on the attribution method and the contribution of the junior capital, manager, origination platform and other participants. It is more accurate to describe the guarantee as one component of the protective structure \citep{FMO2023SDG,Allianz2023SDG}.

Two managers coordinate the structure. Allianz Global Investors conceived the fund and acts as asset manager; FMO Investment Management is portfolio manager and originated the loans. FMO also warehoused approximately US\$100 million of assets before closing, giving the vehicle a seasoned starting portfolio rather than an entirely blind pool \citep{FMO2023SDG}.

\subsubsection*{Why the structure matters}
The SDG Loan Fund combines three distinct functions: junior capital absorbs initial portfolio loss; an unfunded philanthropic guarantee adds contingent protection; and warehousing reduces deployment and blind-pool risk. The case therefore illustrates why a transaction should not be reduced to a single leverage ratio. Each intervention addresses a different constraint, and each should be tested against a counterfactual.

\begin{keyterm}{Warehousing}
The origination and temporary holding of eligible assets before a permanent fund or vehicle acquires them. A warehouse can give a new vehicle an immediate, income-producing portfolio, but it also creates transfer-pricing, eligibility and concentration questions that must be addressed in the fund documents.
\end{keyterm}

Read as a capital stack, the senior commercial claims are paid before the junior capital, while FMO's junior claim absorbs portfolio loss first. The MacArthur guarantee is a contingent overlay rather than a funded tranche. This separation between funded subordination and contingent protection is essential for modelling expected loss, liquidity and claims timing.

\subsection{Four more transactions, four more mechanisms}

The SDG Loan Fund mobilises through layered credit. It is not the only route. The cases below each pull commercial capital into hard markets by a different lever --- an anchor ticket, a cascading structure, a rating, a guarantee --- and together they map the field's working repertoire.

\begin{casebox}{Brookfield Catalytic Transition Fund}
Brookfield announced US\$2.4 billion of commitments to its Catalytic Transition Fund in September 2024, against a target of up to US\$5 billion. The fund included up to US\$1 billion from ALT\'ERRA on a capped-return basis and commitments from CDPQ, GIC, Prudential and Temasek. The capped return, rather than the size or timing of the anchor alone, is the disclosed concessional feature that improves the proposition for other investors. Because this evidence comes from sponsor announcements rather than an independent evaluation, the case supports a claim about structure and commitments, not realised mobilisation or climate results \citep{Brookfield2024CTF}.
\end{casebox}

\begin{keyterm}{Anchor investor}
An investor making an early, material commitment to a fund. An anchor can supply scale and a signal to later investors; if it accepts different economics, the term sheet must identify the source and value of that advantage.
\end{keyterm}

\begin{keyterm}{First close}
The point at which a fund has enough binding commitments to begin investing, before final fundraising is complete. A first-close figure is a commitment milestone, not evidence that all capital has been deployed or that outcomes have been achieved.
\end{keyterm}

\begin{casebox}{Climate Investor One}
Climate Investor One uses a sequence of facilities for development, construction and refinancing rather than asking a single pool of capital to bear every project phase. An independent evaluation commissioned by FMO found that the model addressed genuine early-stage and construction-finance barriers, while also documenting execution delays, a smaller-than-originally-envisaged refinancing role and the need for clearer additionality and market-development evidence. The case is therefore valuable precisely because it contains both a replicable design and evaluated limitations \citep{FMO2023CIOEvaluation}.
\end{casebox}

\begin{casebox}{Emerging Africa \& Asia Infrastructure Fund (EAAIF)}
The Emerging Africa \& Asia Infrastructure Fund, a Private Infrastructure Development Group company, received an A2 long-term foreign-currency issuer rating with stable outlook from Moody's in 2022; the rating was affirmed in 2024. An investment-grade issuer rating can widen the set of eligible lenders and investors, but it should not be described as having ``caused'' mobilisation without investor-level evidence. The rating instead demonstrates how a diversified portfolio, capital support, liquidity and governance can translate unfamiliar underlying exposures into a rated fund-level credit \citep{EAAIF2024Rating}.
\end{casebox}

\begin{casebox}{Ukraine wartime portfolio guarantee}
In January 2025 the EBRD announced an unfunded risk-sharing facility covering up to 50\% of OTP Bank Ukraine's credit risk on EUR~200 million of new private-sector sub-loans. Donor-funded first-loss cover under the Ukraine Investment Framework supports the facility, and up to 20\% of the risk-shared lending was designated for longer-term investments in EU-compliant and green technologies. The case illustrates a layered guarantee chain in a conflict setting: donor protection supports the EBRD facility, which in turn shares portfolio risk with a local bank. The announced amount is enabled lending, not the face value of the EBRD guarantee and not yet an evaluated outcome \citep{EBRD2025OTP}.
\end{casebox}

\begin{casebox}{6. Room2Run---synthetic risk transfer}
\textbf{Structure.} Credit protection on an AfDB reference portfolio while loans remained on balance sheet.\\
\textbf{Evidence.} Published tranche analysis links attachment points to portfolio and rating treatment.\\
\textbf{Lesson.} Capital relief requires credible risk transfer, investor return and retained incentives \citep{Mariner2019Room2Run}.
\end{casebox}

\begin{casebox}{7. Indonesia Infrastructure Finance Facility---institution building}
\textbf{Structure.} World Bank long-term subordinated financing and IFC participation helped capitalise a domestic infrastructure intermediary.\\
\textbf{Evidence.} The completion report records approximately \USD298.5 million disbursed, 61 infrastructure subprojects and local-currency and long-tenor products, while noting continuing safeguard-capacity needs.\\
\textbf{Lesson.} Local intermediation can mobilise and innovate, but institutional quality requires sustained supervision \citep{WorldBank2024IIF}.
\end{casebox}

\begin{casebox}{8. T\"urkiye SME Energy Efficiency---results with a durability warning}
\textbf{Structure.} Long-maturity credit lines through three banks plus grant-funded technical assistance and risk sharing.\\
\textbf{Evidence.} The evaluation reports 325 investments, projected lifetime energy savings above target and a satisfactory outcome, but questions whether some financing models would persist without grants.\\
\textbf{Lesson.} Achieving project outputs does not prove an unsubsidised market has emerged \citep{WorldBank2020TurkeyEE}.
\end{casebox}

\begin{casebox}{9. IFC's early blended portfolio---small subsidies, high transaction cost}
\textbf{Structure.} Equity, subordinated risk, guarantees and grants in dairy, agriculture leasing, food, green affordable housing and wastewater.\\
\textbf{Evidence.} IEG found beneficiary and market benefits in the evaluated cluster and subsidy of roughly 2--5\% of project cost, but also complexity, slow disbursement, currency effects and inadequate IFC returns.\\
\textbf{Lesson.} Public value and institutional financial sustainability must be evaluated together \citep{IEG2020IFC}.
\end{casebox}

\begin{casebox}{10. Djibouti Ghoubet wind---first loss for political-risk cover}
\textbf{Structure.} MIGA political-risk guarantees supported a first independent power producer, with the IDA PSW guarantee facility assuming a large share of first loss and enabling private reinsurance.\\
\textbf{Evidence status.} Official programme reporting describes issuance and intended demonstration effects; long-term market outcomes require later evaluation.\\
\textbf{Lesson.} First-of-kind projects need a clear plan for demonstration and subsidy reduction \citep{WorldBank2023PSW}.
\end{casebox}

\begin{casebox}{11. FAST-P Green Investments Partnership---country-led platform}
\textbf{Structure.} A Singapore-led blended fund for sustainable infrastructure in South and Southeast Asia.\\
\textbf{Evidence.} MAS reported a \USD510 million first close in September 2025, including \USD51 million from the Singapore Government; governance includes an investment committee, advisory committee and quarterly investor reporting. Pentagreen reported that committed capital reached \USD800 million at a second close in May 2026.\\
\textbf{Lesson.} Country-led platforms can aggregate pipeline and partners, but deployment and realised additionality remain the decisive tests \citep{MAS2025GIP,MAS2024FASTP,Pentagreen2026GIP}.
\end{casebox}

\begin{figure}[htbp]
\centering
\begin{tikzpicture}[x=1cm,y=1cm,every node/.style={font=\sffamily\footnotesize,align=center}]
\draw[-{Latex}] (0,0)--(9,0) node[right]{evidence maturity};
\draw[-{Latex}] (0,0)--(0,5) node[above]{structural novelty};
\node[draw,circle,fill=BFLightGold] at (2,4) {SDG};
\node[draw,circle,fill=BFMint] at (6.5,4.1) {CIO};
\node[draw,circle,fill=BFLightBlue] at (6,3) {R2R};
\node[draw,circle,fill=BFMint] at (7.4,2.1) {IIF};
\node[draw,circle,fill=BFLightBlue] at (7.8,1.1) {TR EE};
\node[draw,circle,fill=BFLightGold] at (5,1.5) {IFC};
\node[draw,circle,fill=BFVeryLight] at (3.4,2.6) {Djibouti};
\node[draw,circle,fill=BFMint] at (2.2,3) {FAST-P};
\node[below,text width=8cm,align=center] at (4.8,-.55) {Positioning is qualitative: announcements sit left; independent or completion evaluations sit right.};
\end{tikzpicture}
\caption{Selected cases classified by evidence maturity}
\end{figure}
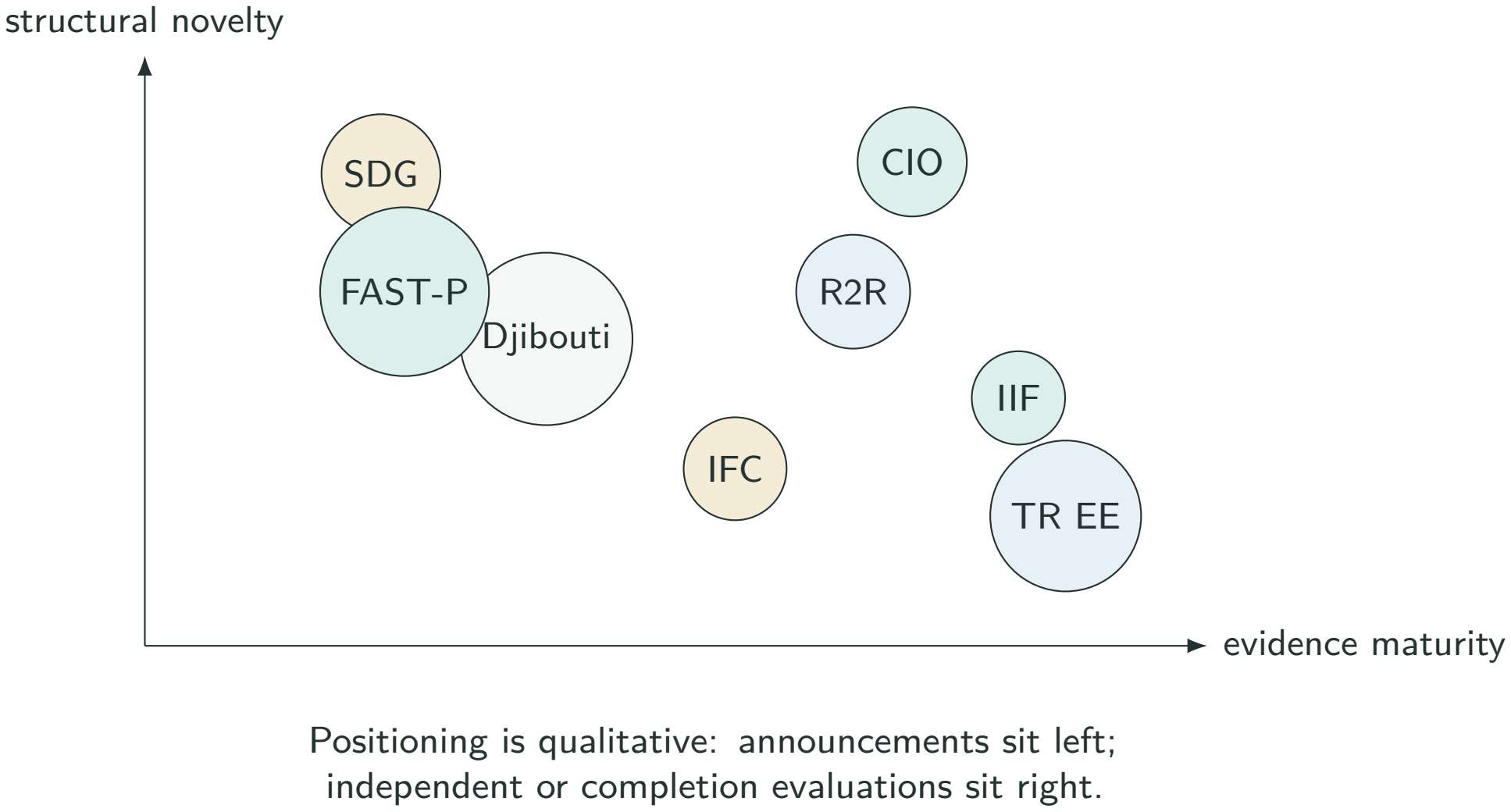

\section{Reading cases without hero narratives}

A case study should distinguish announced size, committed capital, disbursement, realised portfolio performance, verified outcomes, and replication. Sponsor materials are valuable for structure and intent; independent evaluations are more reliable for effectiveness, but may arrive years later and use different units.

\subsection{A common comparison frame}

For every case ask:

\begin{enumerate}
  \item What market failure or institutional constraint was diagnosed?
  \item What counterfactual was documented?
  \item Which party absorbed which risk, on what terms?
  \item What commercial capital was directly mobilised?
  \item What outcomes were verified, for whom, and against what baseline?
  \item Did the intervention create repeat activity with less support?
\end{enumerate}

Room2Run demonstrates balance-sheet optimisation through synthetic risk transfer, but its significance depends on whether released risk capacity translated into additional lending and how attribution is measured \citep{Mariner2019Room2Run}. The Indonesia Infrastructure Finance Facility illustrates how refinancing and institutional development can support market formation, while evaluation evidence remains essential to separate platform activity from system change \citep{WorldBank2024IIF}. FMO's Climate Investor One evaluation provides a useful example of independent scrutiny of an integrated project-development and financing model \citep{FMO2023CIOEvaluation}.

\begin{caution}{Targets are not results}
Statements such as ``expected to mobilise,'' ``aims to avoid,'' or ``potential beneficiaries'' belong in an ex-ante column. A result requires elapsed time, realised data, and an identified verification method. The book labels these categories separately to prevent ambition from becoming evidence.
\end{caution}

Negative or mixed cases are particularly valuable because they reveal whether failure came from the asset, instrument, implementation, macro shock, or original theory.

\begin{takeaways}
\begin{itemize}
  \item A case at close demonstrates feasibility, not performance.
  \item Independent evaluations reveal cancellations, transaction cost and sustainability questions omitted from announcements.
  \item Replicate mechanisms and evidence standards, not entire legal structures.
\end{itemize}
\end{takeaways}
\begin{reviewbox}
\begin{enumerate}
  \item Which two cases provide the strongest implementation evidence, and why? \answerref{ans:21.1}
  \item Compare the market-development mechanism in IIF with the risk-transfer mechanism in Room2Run. \answerref{ans:21.2}
\end{enumerate}
\end{reviewbox}

\chapter{The field at mid-2026}
\learningobjectives{
  \item interpret current ODA, market and reform trends on a consistent basis;
  \item explain the move toward guarantees, local currency, country platforms and balance-sheet optimisation;
  \item identify what remains uncertain.
}

The field entered 2025 and 2026 under two opposing pressures. The traditional supply of official development assistance contracted sharply, while governments and multilateral institutions simultaneously asked blended finance to mobilise more private capital for larger development and climate needs. The result is not simply a funding shortage. It is a test of whether the market can distinguish a genuinely catalytic use of scarce public risk-bearing capacity from a transaction that merely reports a large leverage ratio.

\subsection{The institutional reform architecture}

The Fourth International Conference on Financing for Development, held in Sevilla in 2025, placed multilateral development bank capacity, guarantees, local-currency finance, country ownership and private-capital mobilisation within a broader financing-for-development settlement. The Compromiso de Sevilla does not treat leverage as an end in itself: it connects mobilisation with development impact, national priorities, debt sustainability and transparency \citep{UN2025Sevilla}.

The multilateral reform agenda has several linked components. Capital-adequacy reforms seek to use existing shareholder capital more efficiently. Hybrid capital can strengthen the capital base when rating-agency and contractual treatment permit. Portfolio guarantees and synthetic risk transfers can move defined credit risk to another balance sheet. A consolidated guarantee platform can make products easier for clients to access. None of these mechanisms creates free capacity: each moves risk, creates a contingent exposure or changes the allocation of capital, and therefore requires transparent pricing, stress testing and governance \citep{WBG2025Role}.

\begin{keyterm}{Capital Adequacy Framework (CAF)}
The policies and metrics determining how much lending and risk an MDB can support relative to its capital, callable capital, portfolio quality and rating objectives. Reform can increase lending headroom, but the amount depends on implementation and rating constraints.
\end{keyterm}

\begin{keyterm}{Hybrid capital}
A subordinated instrument with equity-like loss-absorption features that may receive partial equity credit from rating agencies. For an MDB, its value lies in supporting lending capacity without being identical to ordinary senior debt or paid-in shareholder capital.
\end{keyterm}

\subsection{A changing map of catalytic providers}

Traditional donor budgets are no longer the only source of flexible capital. Sovereign climate vehicles, country platforms and regional initiatives have become more visible. Singapore's FAST-P illustrates the platform approach: the government committed matching concessional funding; the Green Investments Partnership reported a US\$510 million first close in September 2025 and a US\$800 million second close in May 2026. These are commitment and design milestones; they do not yet establish realised mobilisation, deployment quality or long-term climate outcomes \citep{MAS2024FASTP,MAS2025GIP,Pentagreen2026GIP}.

Country platforms organise policy, project preparation and finance around national priorities rather than assemble unrelated transactions. Their potential advantage is coordination: a credible pipeline can reduce search cost, sequence reform and standardise documentation. Their principal risk is that a platform becomes a fundraising label without prioritisation, implementation authority or a transparent allocation of public liabilities.

\begin{keyterm}{Country platform}
A nationally led coordination mechanism aligning policy reform, project pipeline, public finance, development institutions and private investors around a defined set of national priorities.
\end{keyterm}

\subsection{Four structural trends}

\subsubsection*{Localisation and country platforms}
Greater use of domestic investors and local-currency finance can reduce currency mismatch and deepen financial markets. Yet ``local'' finance is not automatically additional or developmentally superior: it can still concentrate domestic banking risk or crowd out other borrowers. The correct test is whether the structure expands sustainable tenor, risk capacity or access while preserving macrofinancial stability \citep{OECD2025LocalCurrency,WBG2024FX}.

\subsubsection*{Investment-grade ratings}
A fund-level or tranche-level investment-grade rating can make an exposure eligible for insurers or pension funds operating under rating-based mandates. The rating is not a subsidy by itself. It reflects the combined effect of portfolio quality, diversification, subordination, liquidity, governance and external support. Analysts should therefore identify which feature created the rating uplift and who bears the corresponding risk.

\subsubsection*{Synthetic securitisation and originate-to-share}
Synthetic securitisation transfers a defined layer of portfolio credit risk while the originating institution retains the underlying loans. If the transfer is legally and economically effective, it may release capital for additional lending and preserve client relationships. It also introduces model, counterparty and incentive risks. BOAD's DOLI-P transaction and the Room2Run case show different stages of the broader originate-to-share idea: one develops a regional local-currency securitisation market; the other transfers a defined portfolio-risk layer to specialist investors.

\begin{keyterm}{Synthetic securitisation}
A transaction transferring defined portfolio credit risk through a guarantee, credit derivative or credit-linked instrument without selling the underlying loans. Capital relief depends on the substance and regulatory recognition of the risk transfer.
\end{keyterm}

\subsubsection*{Guarantees}
Guarantees have become central because they can target a specific risk without a full upfront disbursement. That feature is often called capital efficient, but the description is incomplete unless expected loss, stress loss, claims timing, recovery, concentration and capital allocation are measured. A guarantee is contingent expenditure, not costless protection. Public reporting should therefore cover premium, covered events, claims, recoveries, mobilisation attribution and development outcomes \citep{IEG2025Guarantees}.

\subsection{Standardisation without mechanical replication}

Standard documentation, common data definitions and repeatable mobilisation models can reduce transaction cost. They are especially useful for portfolio guarantees, tiered funds and warehousing facilities whose legal and reporting architecture can be reused. Standardisation should not replace diagnosis. The same first-loss percentage is not appropriate across different asset classes, countries or stages of market development; the repeated element should be the analytical process and contractual discipline, not a fixed subsidy.

Institutional investors are participating in selected blended vehicles, but announcements of commitments do not prove a market-wide transition. A first close demonstrates that a structure attracted capital at a point in time. It does not reveal whether the assets were deployed as intended, whether commercial capital was additional, whether concessionality was minimal, or whether outcomes persisted after support ended.

\subsection{The central tension}

The field's central tension is therefore sharper than ``more versus less'' blended finance. Scarce concessional resources must support larger needs, but leverage can be increased mechanically by shrinking the denominator, counting loosely attributed capital or protecting investors beyond what the diagnosed risk requires. The durable objective is development impact per unit of public risk and subsidy, subject to safeguards, distributional effects and fiscal sustainability. The chapters that follow this overview present the dated evidence dashboard and the practical tests needed to interpret it.

\section{Aid contraction}
OECD preliminary grant-equivalent data report DAC and associate ODA of \USD174.3 billion in 2025, down 23.1\% in real terms, the largest annual contraction on record; US ODA fell 56.9\% \citep{OECD2026ODA}. The OECD's June 2026 projection uses a net-cash basis and estimates a further 6.9\% decline in 2026 to about \USD152 billion. These bases should not be mixed without explanation \citep{OECD2026Projection}.

\section{A resilient but small blended market}
Convergence recorded 123 transactions and \USD18 billion in 2024, with median transaction size rising to \USD65 million and private-sector investors contributing \USD6.9 billion \citep{Convergence2025State}. Those data pre-date much of the 2025 aid shock.

\section{The Sevilla agenda}
The 2025 Sevilla Commitment supports increased MDB capacity, guarantee platforms, hybrid capital, local-currency lending, risk-sharing, impact alignment and scalable blended structures while emphasising country context \citep{UN2025Sevilla}. The 2026 UN report shifts emphasis from mobilisation quantity alone toward development impact per public dollar \citep{UNDESA2026FSDR}.

\section{Four frontiers}
\begin{enumerate}
  \item \textbf{Country-led platforms} coordinate policy, pipeline and finance.
  \item \textbf{Guarantees and local currency} target defined risks with limited upfront cash but require transparent contingent-liability management.
  \item \textbf{Originate-to-share} transfers portfolio risk and recycles MDB balance sheets.
  \item \textbf{Standard data and products} reduce repeated cost and help institutional investors compare assets.
\end{enumerate}

\begin{caution}{The guarantee evidence gap}
A 2025 World Bank Independent Evaluation Group approach paper identified a portfolio of more than 400 World Bank Group guarantee projects for FY2015--24, but noted limited completed evaluation coverage at the time. Scaling guarantees should be accompanied by publication of claims, pricing, mobilisation, outcomes and counterfactual evidence \citep{IEG2025Guarantees}.
\end{caution}

\begin{table}[htbp]
\caption{Mid-2026 evidence dashboard}
\begin{tabularx}{\textwidth}{@{}p{0.27\textwidth}p{0.23\textwidth}Y@{}}
\toprule
\textbf{Indicator} & \textbf{Reading} & \textbf{Interpretation}\\
\midrule
2024 tracked blended market & \USD18bn, 123 transactions & Resilient before full aid shock\\
2025 ODA, grant equivalent & \USD174.3bn; -23.1\% real & Historic contraction\\
2026 ODA projection, net basis & About \USD152bn; -6.9\% & Different accounting basis; projection\\
2024 climate blended market & \USD15.5bn, 84 transactions & Climate dominates tracked flows\\
Adaptation share, 2019--24 & 13\% of climate blended flows & Persistent revenue and scale challenge\\
\bottomrule
\end{tabularx}
\sourcecaption{\citealt{Convergence2025State,Convergence2025Climate,OECD2026ODA,OECD2026Projection}.}
\end{table}

\section{The field in a tighter fiscal era}

Blended finance is operating amid large development needs, constrained aid budgets, rising debt stress, climate urgency, and demand for local ownership. These pressures make catalytic efficiency important but also increase the temptation to present mobilisation as a substitute for public resources.

The state of the market must be read through several lenses. Convergence tracks transaction activity and private mobilisation in the blended-finance market \citep{Convergence2025State}. OECD reporting tracks official development finance and has documented projected pressure on ODA \citep{OECD2026ODA,OECD2026Projection}. The UN financing process places blending within a broader architecture of domestic resources, debt, trade, technology, and international cooperation \citep{UNDESA2026FSDR,UN2025Sevilla}. These datasets answer different questions and should not be merged without reconciling coverage and accounting bases.

\subsection{Four frontiers}

\begin{itemize}
  \item \textbf{Local currency:} deeper domestic markets and scalable hedging rather than routine transfer of currency risk to users or governments.
  \item \textbf{Portfolio guarantees:} transparent fiscal and capital treatment, genuine risk transfer, and evidence of additional lending.
  \item \textbf{Adaptation and nature:} revenue models that do not depend on overstated monetisation of public benefits.
  \item \textbf{Data and standardisation:} interoperable performance data that lower uncertainty without erasing context.
\end{itemize}

The 2025 multilateral technical note argues for the continuing role of blended finance while stressing context, sustainability, and disciplined use \citep{WBG2025Role}. The frontier is therefore institutional as much as financial: better project preparation, transparent contingent-liability management, open evidence, and repeatable local capability.

\begin{takeaways}
\begin{itemize}
  \item The field faces shrinking traditional concessional resources and pressure to evidence public value.
  \item Guarantee, platform and balance-sheet agendas are credible directions, not proven scale solutions.
  \item Current chapters need dated data and an update process.
\end{itemize}
\end{takeaways}
\begin{reviewbox}
\begin{enumerate}
  \item Why must the 2025 and projected 2026 ODA numbers be accompanied by accounting-basis notes? \answerref{ans:22.1}
  \item What data should be published before guarantees are called ``capital-efficient'' at portfolio level? \answerref{ans:22.2}
\end{enumerate}
\end{reviewbox}

\chapter{Capstone: structure and defend a transaction}
\learningobjectives{
  \item integrate the full book into an investment-committee recommendation;
  \item defend instrument, subsidy, governance, impact and exit choices;
  \item identify what evidence would change the decision.
}


CAPSTONE

The single best way to convert everything in this book into working knowledge is to design a blended structure yourself. Work the steps in order --- the discipline is the lesson.

Pick a sector you actually care about --- climate, energy, agriculture, financial inclusion, real estate, or tourism --- in a specific emerging or frontier market, and design a blended transaction to finance it. Do not reach for an instrument first. Reach for the barrier first, and let the structure follow, exactly as a design team funded by a preparation-stage grant (Chapter 11) would. Write your answer out; half a page per step is plenty.

\subsection{The six steps}

1. Name the barrier precisely. What exactly stops commercial capital here --- a return gap (the cost of capital exceeds what the cash flows can bear), one specific risk (offtake, currency, political), an un-ready borrower, or prohibitive structuring cost? Everything downstream depends on getting this right (Chapters 6, 10). 2. Choose the minimum instruments. From the toolkit in Chapter 10, select the smallest set that clears the barrier --- and justify why not the others. A single insurable risk points to a guarantee, not a first-loss tranche; an un-ready borrower points to technical assistance, not concessional debt. 3. Draw the capital stack. Define the senior, mezzanine, and junior layers (Chapters 4, 9). Name a plausible real actor type for each tranche, and check that whoever sits in the junior seat can actually bear the concessionality (Chapter 7). 4. State the additionality --- both kinds. What financial additionality does the structure provide (capital or terms the market would not offer), and what development additionality (standards, demonstration, marketbuilding)? Then show how you keep concessionality minimal, so you are crowding in rather than out (Chapter 12). 5. Define two or three impact metrics and say how you would verify them without impact-washing (Chapter 13). Prefer independently verified outcomes over self-reported outputs. 6. Stress-test against the critiques. Which of the six critiques in Chapter 15 is your structure most exposed to, and what single design choice mitigates it?

WORKED MODEL ANSWER Off-grid solar, Sub-Saharan Africa Mirror the method, not the specifics. Barrier: lenders fear a mismatch between local-currency revenue and hardcurrency debt, and there is no track record for the developer. Instruments (minimum set): a currency hedge (a TCX-style facility) for the FX risk; a modest concessional first-loss tranche for the track-record risk; and a small technical-assistance grant to strengthen the developer's reporting and pipeline. Stack: senior = a DFI-anchored commercial note bought by an institutional investor; junior / first-loss = a donor concessional window; catalytic overlay = a foundation guarantee. Additionality: tenor and FX protection the local market will not offer (financial), plus an E\&S standards uplift via the TA (development). Minimum concessionality: size the first-loss to observed default experience plus a margin --- the level that lifts the senior note across the investment-grade line (Chapters 2, 9) --- not a round 20\%. Impact metrics: new connections, megawatt-hours of clean energy, and tonnes of CO2-equivalent avoided, independently verified. Most exposed to: critique 3 (subsidizing private profit) if the cushion is oversized --- mitigated with a step-down that shrinks the concessional layer as the portfolio seasons and the track record accumulates.

When you have a draft, read it back with a raised eyebrow: would a development bank's investment committee believe the barrier is real, the concessionality is the minimum, and the impact is verifiable? If yes, you have understood this book. If not, you have found exactly which chapter to reread.

Choose a specific sector and country. Prepare a ten-page investment-committee memorandum using the following sequence:
\begin{enumerate}
  \item Development need and national-policy alignment.
  \item Economic case, distribution and affordability.
  \item Project or portfolio revenue model.
  \item Barrier and market-failure diagnosis.
  \item Sponsor, pipeline and institutional capacity.
  \item Proposed vehicle and minimum instrument set.
  \item Capital stack, risk allocation and financial model.
  \item Additionality, concessionality and mobilisation accounting.
  \item E\&S, impact, governance, reporting and grievance mechanism.
  \item Stress case, public cost, exit and recommendation.
\end{enumerate}

\begin{worked}{Model answer outline: local-currency solar for SMEs}
\begin{workedcalc}
\workedresult{Need}\quad Reliable lower-emission electricity for productive firms.\par
\workedresult{Revenue}\quad Local-currency lease or power-service payments.\par
\workedresult{Barriers}\quad Small tickets, lender unfamiliarity, tenor and currency mismatch.\par
\workedresult{Minimum package}\quad Local-bank portfolio facility, time-limited partial credit guarantee, underwriting assistance and an independently administered results framework.\par
\workedresult{Additionality}\quad New tenor and borrower segment, verified through rejected commercial offers and baseline lending data.\par
\workedresult{Step-down}\quad Coverage falls after portfolio seasoning; later vintages are priced competitively.\par
\workedresult{Impact}\quad Reliability, cost, productive use, emissions, affordability, negative screening and grievances.\par
\workedresult{Stress}\quad Correlated SME defaults, depreciation, equipment failure and guarantee-call liquidity.
\end{workedcalc}

\workedinsight Conditional approval, subject to model audit, local-regulator confirmation and disclosure of subsidy and claims. Do not add a second first-loss layer unless loss modelling demonstrates a residual gap.
\end{worked}

\begin{designcheck}
End the memorandum with three lists: reasons to approve, reasons to decline, and information that would change the recommendation. A decision paper that contains only advocacy is not analysis.
\end{designcheck}

\section{Capstone: defend the decision, not the instrument}

The final product of structuring is an investment memorandum that another professional can challenge and reproduce. It should lead with the decision and conditions, then connect development need, cash flow, risk, instrument, subsidy, impact, and governance in one chain.

\subsection{The integrated recommendation}

A defensible recommendation contains:

\begin{enumerate}
  \item the development problem and affected population;
  \item the no-project and no-blending counterfactuals;
  \item commercial viability before support;
  \item the binding constraint and alternatives considered;
  \item the proposed intervention and complete risk allocation;
  \item financial base, downside, and break-even cases;
  \item grant-equivalent or risk-equivalent subsidy;
  \item mobilisation attribution and retained private risk;
  \item outcome indicators, safeguards, and verification;
  \item governance, conditions precedent, covenants, and stop rules;
  \item a sunset or market-development pathway; and
  \item unresolved uncertainties and who owns them.
\end{enumerate}

\begin{designcheck}{Adversarial review}
Assign independent reviewers to argue five positions: the project should be commercially financed without support; it should receive a grant; it should be publicly provided; the proposed risk allocation is fiscally unsafe; and the reported impact cannot be verified. Revise the recommendation until it answers the strongest version of each objection.
\end{designcheck}

The capstone is complete only when the same facts reconcile across the financial model, term sheet, impact framework, risk register, and approval paper. A mismatch---such as a modelled guarantee that differs from the legal coverage or an outcome target unsupported by the operating budget---is a design failure, not an editorial detail.

\begin{takeaways}
\begin{itemize}
  \item Begin with the development and economic case, not the preferred instrument.
  \item State the minimum package and justify every additional layer.
  \item A complete recommendation includes conditions, monitoring, step-down and a credible basis for saying no.
\end{itemize}
\end{takeaways}
\begin{reviewbox}
\begin{enumerate}
  \item Why does the model answer prefer a time-limited guarantee to both a guarantee and a first-loss tranche? \answerref{ans:23.1}
  \item Which three facts would most likely change the conditional approval to a decline? \answerref{ans:23.2}
\end{enumerate}
\end{reviewbox}

\appendix
\chapter{Review-question answer key}\label{app:answers}
These answers are models, not scripts. A strong answer states assumptions and, where relevant, identifies evidence that would change the conclusion.

\section*{Chapter 1}
\paragraph{1.1}\label{ans:1.1} The rate and cash flow would differ in currency and inflation basis. Convert the cash flow or construct a matching local-currency nominal rate; otherwise the valuation mixes purchasing-power and currency risks.
\paragraph{1.2}\label{ans:1.2} Establish positive economic value, identify the market failure producing the financial gap, and show that the proposed concession is additional, minimal and superior to grants, public provision or reform.

\section*{Chapter 2}
\paragraph{2.1}\label{ans:2.1} Expected loss is an average. First-loss sizing must consider unexpected and stress loss, correlation, concentration, recovery timing, excess spread, model error and the senior investor's target risk.
\paragraph{2.2}\label{ans:2.2} Examples: cap, deductible, exclusions, coverage period, waiting period, recovery sharing, payment currency, claim procedure, guarantor credit and termination events.

\section*{Chapter 3}
\paragraph{3.1}\label{ans:3.1} It may hold other prices and behaviour constant even though subordination changes senior risk, equity incentives, tax, control and expected cash flows. It also omits the subsidy cost borne by the catalytic provider.
\paragraph{3.2}\label{ans:3.2} Corporate credit asks whether the enterprise's full cash flow and balance sheet repay debt. Project finance asks whether ring-fenced project cash flows and contracts withstand construction, operating, offtake and country risks.

\section*{Chapter 4}
\paragraph{4.1}\label{ans:4.1} At 5\%, mezzanine loses nothing. At 15\%, it has absorbed 7 percentage points of loss. At 25\%, it is exhausted at its 22\% detachment point; losses above 22\% reach the senior tranche.
\paragraph{4.2}\label{ans:4.2} The loans share the same offtaker and possibly the same currency and policy regime, so defaults can be highly correlated despite a high asset count.

\section*{Chapter 5}
\paragraph{5.1}\label{ans:5.1} It aggregates estimated needs and current flows; it does not prove project preparation, revenue, affordability, sponsor quality or investability.
\paragraph{5.2}\label{ans:5.2} Short-run volatility may be hedged or shared. Persistent inflation, controls and market shallowness require reform and domestic-market development. In some cases the project should accept residual risk or be redesigned.

\section*{Chapter 6}
\paragraph{6.1}\label{ans:6.1} Not under the book's definition. Public participation and private financing alone do not establish a catalytic intervention that mobilised additional commercial finance.
\paragraph{6.2}\label{ans:6.2} The project may be financeable through ordinary DFI or commercial capital. Impact establishes the development rationale, not the residual need for below-market support.

\section*{Chapter 7}
\paragraph{7.1}\label{ans:7.1} Depreciation can raise local-currency debt service, trigger tariff increases or produce a public guarantee call. The apparent low dollar rate excludes the cost of transferred FX risk.
\paragraph{7.2}\label{ans:7.2} Country institutions shape priorities, risk allocation, fiscal recording, pipeline, local-market roles, safeguards and monitoring before terms are fixed and retain meaningful decision rights.

\section*{Chapter 8}
\paragraph{8.1}\label{ans:8.1} The percentage lacks a target rating or investor constraint, loss distribution, correlation analysis, market test, subsidy calculation and explanation of why a guarantee or smaller layer would not work.
\paragraph{8.2}\label{ans:8.2} Fully protected investors may weaken diligence or monitoring. Mitigants include retention, deductibles, co-loss, covenants, servicing standards, eligibility rules and manager removal.

\section*{Chapter 9}
\paragraph{9.1}\label{ans:9.1} Start with technical assistance, data and a controlled pilot. Add risk sharing only if evidence shows residual credit risk rather than capability is the binding barrier.
\paragraph{9.2}\label{ans:9.2} Calls can be correlated in a crisis, exceed budgeted liquidity and arrive when fiscal capacity is weakest. A grant is funded and bounded at commitment.

\section*{Chapter 10}
\paragraph{10.1}\label{ans:10.1} It can protect affordability and borrower credit by preventing devaluation from passing directly into tariffs, provided the hedge subsidy is transparent and temporary.
\paragraph{10.2}\label{ans:10.2} Counterparty default, collateral calls, basis risk, tenor mismatch, termination, convertibility, renewal and residual exposure outside the hedge.

\section*{Chapter 11}
\paragraph{11.1}\label{ans:11.1} When existing local institutions can originate many small loans and the barrier can be defined at portfolio level, making one scalable facility more efficient than separate vehicles.
\paragraph{11.2}\label{ans:11.2} Data fields and reporting can be common while risk and capital structures must reflect country, currency, sector, asset and investor differences.

\section*{Chapter 12}
\paragraph{12.1}\label{ans:12.1} Early sounding reveals mandate and price constraints; late commitment allows the investor to assess a complete protection package without letting one investor dictate premature subsidy.
\paragraph{12.2}\label{ans:12.2} Weak economic case, absent payer or pipeline, unmanageable E\&S harm, excessive required subsidy, hidden fiscal exposure, lack of ownership or failed affordability test.

\section*{Chapter 13}
\paragraph{13.1}\label{ans:13.1} Example: ``A 20\% depreciation during the first five operating years raises unhedged debt service above available cash and reduces DSCR below 1.0x; monitored monthly against exchange and reserve triggers.''
\paragraph{13.2}\label{ans:13.2} Land conflict delays construction and triggers cost overrun; unsafe labour practice closes operations; flood exposure damages assets; loss of community licence cancels a concession.

\section*{Chapter 14}
\paragraph{14.1}\label{ans:14.1} Bids reveal willingness to transact but may reflect weak bidders, strategic pricing or misunderstood risk. The model tests whether the resulting protection is resilient and rational.
\paragraph{14.2}\label{ans:14.2} Portfolio seasoning, lower arrears, operating completion, better data, repeat private participation, deeper local markets or competitive evidence of lower required support.

\section*{Chapter 15}
\paragraph{15.1}\label{ans:15.1} Reserve strategy, eligibility, conflicts, waterfall changes, impact framework and fundamental amendments. Delegate asset selection and ordinary execution within approved limits.
\paragraph{15.2}\label{ans:15.2} Reporting determines whether covenant breaches, subsidy, claims, mobilisation, impact and conflicts can be detected and remedied; weak information changes risk and accountability.

\section*{Chapter 16}
\paragraph{16.1}\label{ans:16.1} Financial additionality is absent on the stated facts. Value or development additionality could remain if the public lender verifiably raises standards or outcomes beyond the commercial counterfactual.
\paragraph{16.2}\label{ans:16.2} Similar later transactions close with less support, local lenders enter, tenors lengthen, spreads fall for evidence-based reasons, data improve and the catalytic layer steps down.

\section*{Chapter 17}
\paragraph{17.1}\label{ans:17.1} The numerator is unchanged while the chosen concessional denominator falls. It is a measurement convention, not an economic event.
\paragraph{17.2}\label{ans:17.2} Private capital per risk-adjusted present-value public cost, reporting expected and stress cost as well as the grant equivalent.

\section*{Chapter 18}
\paragraph{18.1}\label{ans:18.1} Add survival and growth of firms, revenue, jobs and job quality, borrower cost, repayment, first-time formal access, gender/location, displacement and comparison with non-borrowers.
\paragraph{18.2}\label{ans:18.2} For infrastructure, system reform, small samples or unique transactions where random assignment is infeasible or unethical and causal mechanisms can be tested through multiple evidence sources.

\section*{Chapter 19}
\paragraph{19.1}\label{ans:19.1} Grant: no revenue but strong public benefit. Public provision: essential universal service with unacceptable exclusion. Reform: policy or institutional failure is the binding constraint and financing would entrench it.
\paragraph{19.2}\label{ans:19.2} A principle is a standard; resolution requires evidence of implementation, outcome and remedy. Self-assessment can also be incomplete or conflicted.

\section*{Chapter 20}
\paragraph{20.1}\label{ans:20.1} The programme has no borrower cash flow for debt service; an outcome purchaser can create payment after independently verified health results.
\paragraph{20.2}\label{ans:20.2} Tariffs and public payments must be affordable and credible, utility reform underway, losses controlled, fiscal exposure recorded, and the guarantee temporary rather than a substitute for solvency.

\section*{Chapter 21}
\paragraph{21.1}\label{ans:21.1} Climate Investor One and the Indonesia Infrastructure Finance Facility or T\"urkiye energy-efficiency case: each has an independent or completion evaluation reporting implementation, shortfalls and results, not only close.
\paragraph{21.2}\label{ans:21.2} IIF builds a domestic intermediary and new products; Room2Run transfers portfolio risk to release MDB capital. One develops local intermediation, the other optimises an existing balance sheet.

\section*{Chapter 22}
\paragraph{22.1}\label{ans:22.1} The headline 2025 figure is grant-equivalent ODA; the 2026 projection cited is net cash basis. Amounts and percentage changes are not directly comparable without the basis.
\paragraph{22.2}\label{ans:22.2} Premium, expected and stress loss, claims timing, recovery, capital allocation, concentration, administrative cost, private capital attributed, development outcome and counterfactual.

\section*{Chapter 23}
\paragraph{23.1}\label{ans:23.1} The diagnosed barriers are concentrated credit uncertainty, lender capability, tenor and currency. A time-limited partial guarantee plus TA may address them; first loss would duplicate protection unless modelling proves a separate gap.
\paragraph{23.2}\label{ans:23.2} No affordable payer, unacceptable correlated loss even after mitigation, or evidence that banks would lend commercially without support. Serious safeguard or sponsor-integrity findings would also change the decision.

\chapter{Practitioner templates and modelling tools}\label{app:termsheet}
\section{Illustrative blended-finance term sheet}
\begin{longtable}{@{}p{0.24\textwidth}p{0.68\textwidth}@{}}
\toprule
\textbf{Term} & \textbf{Illustrative content}\\
\midrule
\endhead
Purpose & Mobilise additional local-currency lending to eligible productive-energy assets while improving underwriting capability.\\
Vehicle & Bankruptcy-remote fund or contractual risk-sharing facility under identified law.\\
Target size & State funded and unfunded commitments separately; distinguish target from hard cap.\\
Capital classes & Senior, mezzanine, junior and guarantee; amount, currency, ranking, return, tenor and voting rights for each.\\
Eligibility & Countries, sectors, borrower types, exclusions, asset standards, additionality and concentration limits.\\
Loss definition & Principal, interest, expenses, recoveries and timing; treatment of restructuring and fraud.\\
Waterfall & Operating expenses, senior interest, reserves, principal, subordinated distributions and residual.\\
Guarantee & Coverage, cap, deductible, waiting period, claim procedure, exclusions, recoveries, currency and termination.\\
Manager & Appointment, standard of care, key persons, conflicts, removal and replacement.\\
Governance & Investment committee, advisory committee, reserved matters and deadlock.\\
Financial covenants & Diversification, arrears, loss, liquidity, leverage and minimum capital triggers.\\
Impact and E\&S & Theory of change, indicators, exclusions, action plan, grievance mechanism and verification.\\
Reporting & Quarterly financial and portfolio; annual audited subsidy, mobilisation, impact and claims report.\\
Step-down & Coverage or price reduces after specified performance, time and market tests.\\
Conditions precedent & Legal formation, approvals, capital, systems, policies, model audit, E\&S readiness and key contracts.\\
Events of default & Misrepresentation, insolvency, misuse, reporting failure, prohibited activity and material safeguard breach.\\
Remedies & Cure, suspension, manager removal, accelerated step-down, call restriction and termination.\\
\bottomrule
\end{longtable}

\section{Risk-allocation matrix}\label{app:riskmatrix}
\scriptsize
\begin{longtable}{@{}P{0.13\textwidth}P{0.17\textwidth}P{0.16\textwidth}P{0.17\textwidth}P{0.15\textwidth}@{}}
\toprule
\textbf{Risk} & \textbf{Cause/event} & \textbf{Best controller} & \textbf{Mitigation} & \textbf{Residual holder}\\
\midrule
\endhead
Construction & Delay, cost, performance & EPC contractor / sponsor & Fixed terms, contingency, completion support & Equity / lenders after caps\\
Offtake & Payment delay / default & Offtaker / government & Reform, reserve, guarantee & Lenders / guarantor\\
FX & Revenue/debt mismatch & None fully & Local finance, swap, indexation & Defined among users, project, public party\\
Demand & Lower volume & Sponsor/public planner & Conservative forecast, availability payment & Equity/public purchaser\\
Political & Expropriation, breach & Government & Treaty, MIGA / PRI, direct agreement & Insurer / investor residual\\
Climate & Physical hazard & Sponsor / public planner & Siting, design, insurance, adaptation & Project / insurer / public sector\\
E\&S & Harm, opposition & Sponsor / government & Standards, consultation, remedy & Sponsor and affected parties\\
Portfolio & Correlated defaults & Manager / structurer & Limits, diversification, stress tests & Junior then senior\\
\bottomrule
\end{longtable}
\normalsize

\section{Impact measurement plan}\label{app:impactplan}
\scriptsize
\begin{longtable}{@{}P{0.12\textwidth}P{0.16\textwidth}P{0.11\textwidth}P{0.11\textwidth}P{0.11\textwidth}P{0.15\textwidth}@{}}
\toprule
\textbf{Outcome} & \textbf{Indicator} & \textbf{Baseline} & \textbf{Target / time} & \textbf{Source} & \textbf{Verification}\\
\midrule
\endhead
Service access & New active users, disaggregated & Pre-project verified users & Annual target & Admin. records & Sample audit\\
Affordability & Effective user cost / income & Household baseline & Ceiling and distribution & Survey / billing & Independent survey\\
Reliability & Hours available / outage rate & Technical baseline & Operating target & Meter / system data & Engineer\\
Livelihood & Income, revenue, job quality & Baseline sample & Outcome target & Firm / worker survey & Evaluator\\
Climate & tCO2e avoided or resilience outcome & Approved methodology & Annual and cumulative & Technical model & Third party\\
Adverse effects & Complaints, displacement, incidents & Zero / current level & Threshold and remedy & Grievance / E\&S system & Independent review\\
\bottomrule
\end{longtable}
\normalsize

\section{Due-diligence and approval checklist}\label{app:diligence}
\begin{enumerate}[label=\(\square\)]
  \item National priority, stakeholder ownership and economic case documented.
  \item Payer, affordability and revenue model independently tested.
  \item Market failure and residual concessionality rationale separated.
  \item Sponsor integrity, capability, capital and conflicts checked.
  \item Technical design, schedule, permits and contingencies reviewed.
  \item Base, downside and stress models independently checked.
  \item Currency, interest-rate and liquidity risks allocated explicitly.
  \item Guarantee or insurance contract modelled at claim level.
  \item E\&S and climate risks, consultation and grievance mechanism approved.
  \item Financial, value and development additionality recorded.
  \item Concessionality compared with market and competitive evidence.
  \item Mobilisation numerator, denominator and attribution defined.
  \item Impact baseline, negative indicators and verification funded.
  \item Governance, reserved matters, conflicts and remedies documented.
  \item Fiscal and contingent liabilities disclosed and stress-tested.
  \item Step-down, exit, evaluation and learning plan approved.
  \item Reasons to approve, decline and reconsider stated.
\end{enumerate}

\section{Formula and modelling reference}\label{app:formula}
\begin{align*}
FV_n &= C_0(1+r)^n \\
PV_0 &= \frac{CF_n}{(1+r)^n} \\
NPV &= -I_0+\sum_{t=1}^{T}\frac{CF_t}{(1+r)^t} \\
EL &= PD\times LGD\times EAD \\
WACC &= w_d r_d(1-T)+w_e r_e \\
DSCR_t &= \frac{\text{cash available for debt service}_t}{\text{scheduled debt service}_t} \\
\text{leverage} &= \frac{\text{defined commercial capital}}{\text{defined concessional capital}} \\
\text{mobilisation ratio} &= \frac{\text{attributed private capital}}{\text{defined public intervention}}.
\end{align*}
For every formula, define currency, date, gross/net status, cash/commitment basis, guarantee treatment, attribution and whether inputs are observed, estimated or illustrative.

\chapter{Glossary}
\small
\begin{description}[style=nextline,leftmargin=0pt,labelindent=0pt,labelwidth=\linewidth,labelsep=0pt]
\item[Additionality] Evidence that financing, value or development outcome exceeds a credible counterfactual.
\item[Attachment point] Portfolio-loss percentage at which a tranche begins to lose principal.
\item[Blended finance] Development-mandated capital structured to mobilise additional commercial finance toward sustainable-development outcomes.
\item[Capital Adequacy Framework] The policies and metrics determining how much risk and lending an MDB can support relative to its capital and rating objectives.
\item[Catalytic capital] Capital accepting disproportionate risk, lower return or contingent exposure to enable participation by others.
\item[Concessionality] Financial advantage relative to a market benchmark, measured through price, tenor, risk or return.
\item[Country platform] Country-led coordination of policy, pipeline and financing around national priorities.
\item[Credit enhancement] Internal or external protection that improves the credit quality of a claim.
\item[Development finance institution] A government-backed institution investing in private-sector development with financial and development objectives.
\item[Detachment point] Portfolio-loss percentage at which a tranche is fully exhausted.
\item[Diversification] Reduction of idiosyncratic risk through exposures that are not perfectly correlated.
\item[Expected loss] Probability-weighted credit loss, commonly expressed as PD multiplied by LGD multiplied by EAD.
\item[First loss] The claim or protection that absorbs losses before another specified claim.
\item[Global Emerging Markets Risk Database] A consortium dataset of default and recovery experience from participating development institutions.
\item[Guarantee] A contractual promise to pay after a defined covered event and satisfaction of claim conditions.
\item[Grant equivalent] Present-value measure of the concessional advantage relative to a specified discount convention.
\item[Impact measurement and management] Definition, monitoring, verification and decision use of intended and adverse outcomes.
\item[Impact washing] Impact claims exceeding the quality, relevance or verification of evidence.
\item[Investment grade] The rating band around BBB--/Baa3 and above; investor treatment still depends on mandate and jurisdiction.
\item[Leverage ratio] A ratio between explicitly defined financing categories; numerator and denominator must be stated.
\item[Minimum concessionality] The lowest robust subsidy sufficient to achieve the additional transaction or outcome.
\item[Mobilisation] Private or commercial finance causally attributed under a disclosed methodology to a public or development intervention.
\item[Multilateral development bank] A development bank owned by multiple governments.
\item[Official Development Assistance] Development flows meeting OECD DAC eligibility and concessionality rules.
\item[Political-risk insurance] Cover for specified government-related events such as expropriation, currency inconvertibility or breach of contract.
\item[Securitisation] Pooling cash-flow-producing assets or risks and issuing ranked claims or protection against the pool.
\item[Subordination] Contractual ranking of one claim behind another.
\item[Synthetic securitisation] Transfer of defined portfolio credit risk without sale of the underlying assets.
\item[Technical assistance] Grant-funded expertise or capability-building addressing a specified preparation or implementation constraint.
\item[Tenor] The time until a financial claim matures.
\item[Tranche] A claim or risk layer defined by seniority and attachment and detachment points.
\item[Viability-gap funding] A grant covering a defined portion of capital cost that affordable project revenue cannot support.
\item[Warehousing] Holding eligible assets before a permanent vehicle acquires or finances them.
\end{description}
\normalsize

\chapter{Source audit and update protocol}\label{app:audit}
\begin{table}[htbp]
\caption{Evidence hierarchy used in this edition}
\begin{tabularx}{\textwidth}{@{}p{0.18\textwidth}Y Y@{}}
\toprule
\textbf{Tier} & \textbf{Evidence} & \textbf{Use}\\
\midrule
1 & Law, official statistics, final intergovernmental text, audited report, independent evaluation & Preferred for quantitative and outcome claims\\
2 & DFI/MDB project disclosure, rating report, official transaction document & Structure and ex-ante targets; label targets\\
3 & Industry database or methodologically transparent research & Market estimates; state coverage and definition\\
4 & Sponsor announcement or trade press & Timing and quotations; do not treat as independent performance evidence\\
\bottomrule
\end{tabularx}
\end{table}

\section*{Update protocol}
\begin{enumerate}
  \item Freeze a research cut-off date and archive the exact source version.
  \item Record each material claim, page/table, definition, unit and calculation.
  \item Reconcile conflicting figures by scope, year, commitment/disbursement and accounting basis.
  \item Label targets, estimates, projections and evaluated results separately.
  \item Recheck dynamic statistics before every edition or digital release.
  \item Publish corrections with date, affected page and replacement source.
\end{enumerate}

\begin{caution}{Audit limitation}
``Audited references'' means traceable, versioned and checked against the cited source. It does not mean that every source itself has been externally audited or that estimates are certain. Market databases differ in definition and coverage; the text therefore identifies the dataset where material.
\end{caution}

\backmatter
\phantomsection\addcontentsline{toc}{chapter}{Bibliography}
\begingroup\sloppy\bibliography{references}\endgroup

\begin{thebibliography}{}

\bibitem [\protect \citeauthoryear {%
{Africa Local Currency Bond Fund}%
}{%
{Africa Local Currency Bond Fund}%
}{%
{\protect \APACyear {2024}}%
}]{%
ALCB2024BOAD}
\APACinsertmetastar {%
ALCB2024BOAD}%
\begin{APACrefauthors}%
{Africa Local Currency Bond Fund}.%
\end{APACrefauthors}%
\unskip\
\newblock
\APACrefYearMonthDay{2024}{}{}.
\newblock
\APACrefbtitle {{ALCB} Fund Invests {XOF 6 Billion} in Banque Ouest Africaine
  de D{\'e}veloppement Securitisation.} {{ALCB} fund invests {XOF 6 Billion} in
  banque ouest africaine de d{\'e}veloppement securitisation.}
\newblock
\begin{APACrefURL}
  \url{https://www.cygnumcapital.com/news/alcb-fund-invests-xof-6-billion-in-banque-ouest-africaine-de-developpement-boad}
  \end{APACrefURL}
\newblock
\APACrefnote{Investor and transaction disclosure; accessed 28 July 2026}
\PrintBackRefs{\CurrentBib}

\bibitem [\protect \citeauthoryear {%
{Allianz Global Investors}%
}{%
{Allianz Global Investors}%
}{%
{\protect \APACyear {2023}}%
}]{%
Allianz2023SDG}
\APACinsertmetastar {%
Allianz2023SDG}%
\begin{APACrefauthors}%
{Allianz Global Investors}.%
\end{APACrefauthors}%
\unskip\
\newblock
\APACrefYearMonthDay{2023}{November}{}.
\newblock
\APACrefbtitle {{SDG} Loan Fund Mobilizes {USD} 1.1 Billion of Investor
  Capital.} {{SDG} loan fund mobilizes {USD} 1.1 billion of investor capital.}
\newblock
\begin{APACrefURL}
  \url{https://uk.allianzgi.com/en-gb/our-firm/press-centre/press-releases/20231128-allianzgi-sdg-loan-fund-mobilizes-usd-1-1-billion-of-investor-capital}
  \end{APACrefURL}
\newblock
\APACrefnote{Sponsor announcement; accessed 28 July 2026}
\PrintBackRefs{\CurrentBib}

\bibitem [\protect \citeauthoryear {%
{Brookfield Asset Management}%
}{%
{Brookfield Asset Management}%
}{%
{\protect \APACyear {2024}}%
}]{%
Brookfield2024CTF}
\APACinsertmetastar {%
Brookfield2024CTF}%
\begin{APACrefauthors}%
{Brookfield Asset Management}.%
\end{APACrefauthors}%
\unskip\
\newblock
\APACrefYearMonthDay{2024}{September}{}.
\newblock
\APACrefbtitle {Brookfield Raises {US\$2.4 Billion} for Catalytic Transition
  Fund Supported by Anchor Commitment from {ALT{\'E}RRA}.} {Brookfield raises
  {US\$2.4 Billion} for catalytic transition fund supported by anchor
  commitment from {ALT{\'E}RRA}.}
\newblock
\begin{APACrefURL}
  \url{https://bam.brookfield.com/press-releases/brookfield-raises-24-billion-catalytic-transition-fund-supported-anchor-commitment}
  \end{APACrefURL}
\newblock
\APACrefnote{Sponsor announcement; accessed 28 July 2026}
\PrintBackRefs{\CurrentBib}

\bibitem [\protect \citeauthoryear {%
{Convergence Blended Finance}%
}{%
{Convergence Blended Finance}%
}{%
{\protect \APACyear {2025}}%
{\protect \APACexlab {{\protect \BCnt {1}}}}}]{%
Convergence2025State}
\APACinsertmetastar {%
Convergence2025State}%
\begin{APACrefauthors}%
{Convergence Blended Finance}.%
\end{APACrefauthors}%
\unskip\
\newblock
\APACrefYearMonthDay{2025{\protect \BCnt {1}}}{May}{}.
\newblock
\APACrefbtitle {State of Blended Finance 2025} {State of blended finance 2025}\
  \APACbVolEdTR{}{\BTR{}}.
\newblock
\APACaddressInstitution{}{Convergence}.
\newblock
\begin{APACrefURL}
  \url{https://downloads.ctfassets.net/4cgqlwde6qy0/72p9ovKBeb8KVrBIbneKeL/3782139338b3a02b26f05756e0e9c8be/Convergence_State_of_Blended_Finance_2025.pdf}
  \end{APACrefURL}
\newblock
\APACrefnote{Market data through 2024; accessed 28 July 2026}
\PrintBackRefs{\CurrentBib}

\bibitem [\protect \citeauthoryear {%
{Convergence Blended Finance}%
}{%
{Convergence Blended Finance}%
}{%
{\protect \APACyear {2025}}%
{\protect \APACexlab {{\protect \BCnt {2}}}}}]{%
Convergence2025Climate}
\APACinsertmetastar {%
Convergence2025Climate}%
\begin{APACrefauthors}%
{Convergence Blended Finance}.%
\end{APACrefauthors}%
\unskip\
\newblock
\APACrefYearMonthDay{2025{\protect \BCnt {2}}}{November}{}.
\newblock
\APACrefbtitle {State of Climate Blended Finance 2025} {State of climate
  blended finance 2025}\ \APACbVolEdTR{}{\BTR{}}.
\newblock
\APACaddressInstitution{}{Convergence}.
\newblock
\begin{APACrefURL}
  \url{https://downloads.ctfassets.net/4cgqlwde6qy0/6jlERgQPGs60Hw7LkqMtBT/c73fa82b612e2ce8c7cc8cf1c3e2525e/SoBF_Climate_2025.pdf}
  \end{APACrefURL}
\newblock
\APACrefnote{Market data through 2024; accessed 28 July 2026}
\PrintBackRefs{\CurrentBib}

\bibitem [\protect \citeauthoryear {%
{DFI Working Group on Blended Concessional Finance for Private Sector
  Projects}%
}{%
{DFI Working Group on Blended Concessional Finance for Private Sector
  Projects}%
}{%
{\protect \APACyear {2020}}%
}]{%
DFI2020Joint}
\APACinsertmetastar {%
DFI2020Joint}%
\begin{APACrefauthors}%
{DFI Working Group on Blended Concessional Finance for Private Sector
  Projects}.%
\end{APACrefauthors}%
\unskip\
\newblock
\APACrefYearMonthDay{2020}{December}{}.
\newblock
\APACrefbtitle {Joint Report: Blended Concessional Finance for Private Sector
  Projects} {Joint report: Blended concessional finance for private sector
  projects}\ \APACbVolEdTR{}{\BTR{}}.
\newblock
\APACaddressInstitution{}{International Finance Corporation}.
\newblock
\begin{APACrefURL}
  \url{https://www.ifc.org/content/dam/ifc/doc/mgrt/202012-dfi-bcf-joint-report.pdf}
  \end{APACrefURL}
\newblock
\APACrefnote{Includes the DFI Enhanced Principles; accessed 28 July 2026}
\PrintBackRefs{\CurrentBib}

\bibitem [\protect \citeauthoryear {%
{DFI Working Group on Blended Concessional Finance for Private Sector
  Projects}%
}{%
{DFI Working Group on Blended Concessional Finance for Private Sector
  Projects}%
}{%
{\protect \APACyear {2023}}%
}]{%
DFI2023Joint}
\APACinsertmetastar {%
DFI2023Joint}%
\begin{APACrefauthors}%
{DFI Working Group on Blended Concessional Finance for Private Sector
  Projects}.%
\end{APACrefauthors}%
\unskip\
\newblock
\APACrefYearMonthDay{2023}{March}{}.
\newblock
\APACrefbtitle {Joint Report: Blended Concessional Finance for Private Sector
  Projects} {Joint report: Blended concessional finance for private sector
  projects}\ \APACbVolEdTR{}{\BTR{}}.
\newblock
\APACaddressInstitution{}{International Finance Corporation}.
\newblock
\begin{APACrefURL}
  \url{https://www.ifc.org/content/dam/ifc/doc/mgrt/2023-03-dfi-bcf-joint-report.pdf}
  \end{APACrefURL}
\newblock
\APACrefnote{Includes 2021 project-level aggregate data and implementation
  lessons; accessed 28 July 2026}
\PrintBackRefs{\CurrentBib}

\bibitem [\protect \citeauthoryear {%
{Emerging Africa and Asia Infrastructure Fund}%
}{%
{Emerging Africa and Asia Infrastructure Fund}%
}{%
{\protect \APACyear {2024}}%
}]{%
EAAIF2024Rating}
\APACinsertmetastar {%
EAAIF2024Rating}%
\begin{APACrefauthors}%
{Emerging Africa and Asia Infrastructure Fund}.%
\end{APACrefauthors}%
\unskip\
\newblock
\APACrefYearMonthDay{2024}{September}{}.
\newblock
\APACrefbtitle {Moody's Affirms Emerging Africa and Asia Infrastructure Fund's
  {A2} Credit Rating.} {Moody's affirms emerging africa and asia infrastructure
  fund's {A2} credit rating.}
\newblock
\begin{APACrefURL}
  \url{https://www.eaif.com/moodys-affirms-emerging-africa-and-asia-infrastructure-funds-a2-credit-rating/}
  \end{APACrefURL}
\newblock
\APACrefnote{Issuer disclosure of rating action; accessed 28 July 2026}
\PrintBackRefs{\CurrentBib}

\bibitem [\protect \citeauthoryear {%
{European Bank for Reconstruction and Development}%
}{%
{European Bank for Reconstruction and Development}%
}{%
{\protect \APACyear {2025}}%
}]{%
EBRD2025OTP}
\APACinsertmetastar {%
EBRD2025OTP}%
\begin{APACrefauthors}%
{European Bank for Reconstruction and Development}.%
\end{APACrefauthors}%
\unskip\
\newblock
\APACrefYearMonthDay{2025}{January}{}.
\newblock
\APACrefbtitle {{EBRD}'s {EU}-Backed Guarantee to {OTP Bank Ukraine} to Enable
  {EUR 200 Million} of New Lending.} {{EBRD}'s {EU}-backed guarantee to {OTP
  Bank Ukraine} to enable {EUR 200 Million} of new lending.}
\newblock
\begin{APACrefURL}
  \url{https://www.ebrd.com/home/news-and-events/news/2025/EBRD-s-EU-backed-guarantee-to-OTP-Bank-Ukraine-to-enable--200-million-of-new-lending.html}
  \end{APACrefURL}
\newblock
\APACrefnote{Official transaction announcement; accessed 28 July 2026}
\PrintBackRefs{\CurrentBib}

\bibitem [\protect \citeauthoryear {%
{FMO}%
}{%
{FMO}%
}{%
{\protect \APACyear {{\protect \bibnodate {}}}}%
}]{%
FMO2026Nasira}
\APACinsertmetastar {%
FMO2026Nasira}%
\begin{APACrefauthors}%
{FMO}.%
\end{APACrefauthors}%
\unskip\
\newblock
\APACrefYearMonthDay{{\protect \bibnodate {}}}{}{}.
\newblock
\APACrefbtitle {About {Nasira}.} {About {Nasira}.}
\newblock
\begin{APACrefURL} \url{https://www.fmo.nl/about-nasira} \end{APACrefURL}
\newblock
\APACrefnote{Official programme description; accessed 28 July 2026}
\PrintBackRefs{\CurrentBib}

\bibitem [\protect \citeauthoryear {%
{FMO}%
}{%
{FMO}%
}{%
{\protect \APACyear {2023}}%
}]{%
FMO2023SDG}
\APACinsertmetastar {%
FMO2023SDG}%
\begin{APACrefauthors}%
{FMO}.%
\end{APACrefauthors}%
\unskip\
\newblock
\APACrefYearMonthDay{2023}{November}{}.
\newblock
\APACrefbtitle {{SDG} Loan Fund S.C.A. SICAV-SIF: Project Detail 62975.} {{SDG}
  loan fund s.c.a. sicav-sif: Project detail 62975.}
\newblock
\begin{APACrefURL} \url{https://www.fmo.nl/project-detail/62975}
  \end{APACrefURL}
\newblock
\APACrefnote{Official project disclosure; accessed 28 July 2026}
\PrintBackRefs{\CurrentBib}

\bibitem [\protect \citeauthoryear {%
Horrocks%
\ \protect \BOthers {.}}{%
Horrocks%
\ \protect \BOthers {.}}{%
{\protect \APACyear {2025}}%
}]{%
OECD2025LocalCurrency}
\APACinsertmetastar {%
OECD2025LocalCurrency}%
\begin{APACrefauthors}%
Horrocks, P.%
, Marshall, C.%
, Thomas, C.%
, Venon, T.%
, Portmann, D.%
\BCBL {}\ \BBA {} Okuwobi, W.%
\end{APACrefauthors}%
\unskip\
\newblock
\APACrefYearMonthDay{2025}{}{}.
\newblock
\APACrefbtitle {Unlocking Local Currency Financing in Emerging Markets and
  Developing Economies: What Role Can Donors, Development Finance Institutions
  and Multilateral Development Banks Play?} {Unlocking local currency financing
  in emerging markets and developing economies: What role can donors,
  development finance institutions and multilateral development banks play?}\
  \APACbVolEdTR{}{\BTR{}\ \BNUM~117}.
\newblock
\APACaddressInstitution{}{OECD Publishing}.
\newblock
\begin{APACrefURL}
  \url{https://www.oecd.org/content/dam/oecd/en/publications/reports/2025/02/unlocking-local-currency-financing-in-emerging-markets-and-developing-economies_af15df6a/bc84fde7-en.pdf}
  \end{APACrefURL}
\newblock
\APACrefnote{Accessed 28 July 2026}
\newblock
\begin{APACrefDOI} \doi{10.1787/bc84fde7-en} \end{APACrefDOI}
\PrintBackRefs{\CurrentBib}

\bibitem [\protect \citeauthoryear {%
{Independent Evaluation Group}%
}{%
{Independent Evaluation Group}%
}{%
{\protect \APACyear {2020}}%
{\protect \APACexlab {{\protect \BCnt {1}}}}}]{%
IEG2020IFC}
\APACinsertmetastar {%
IEG2020IFC}%
\begin{APACrefauthors}%
{Independent Evaluation Group}.%
\end{APACrefauthors}%
\unskip\
\newblock
\APACrefYearMonthDay{2020{\protect \BCnt {1}}}{}{}.
\newblock
\APACrefbtitle {The International Finance Corporation's Blended Finance
  Operations: Findings from a Cluster of Project Performance Assessment
  Reports} {The international finance corporation's blended finance operations:
  Findings from a cluster of project performance assessment reports}\
  \APACbVolEdTR{}{\BTR{}}.
\newblock
\APACaddressInstitution{Washington, DC}{World Bank}.
\newblock
\begin{APACrefURL}
  \url{https://ieg.worldbankgroup.org/sites/default/files/Data/Evaluation/files/IFC_blended_finance.pdf}
  \end{APACrefURL}
\newblock
\APACrefnote{Independent evaluation; accessed 28 July 2026}
\PrintBackRefs{\CurrentBib}

\bibitem [\protect \citeauthoryear {%
{Independent Evaluation Group}%
}{%
{Independent Evaluation Group}%
}{%
{\protect \APACyear {2020}}%
{\protect \APACexlab {{\protect \BCnt {2}}}}}]{%
WorldBank2020TurkeyEE}
\APACinsertmetastar {%
WorldBank2020TurkeyEE}%
\begin{APACrefauthors}%
{Independent Evaluation Group}.%
\end{APACrefauthors}%
\unskip\
\newblock
\APACrefYearMonthDay{2020{\protect \BCnt {2}}}{}{}.
\newblock
\APACrefbtitle {Turkey SME Energy Efficiency Project: Implementation Completion
  Report Review} {Turkey sme energy efficiency project: Implementation
  completion report review}\ \APACbVolEdTR{}{\BTR{}}.
\newblock
\APACaddressInstitution{}{World Bank}.
\newblock
\begin{APACrefURL}
  \url{https://documents1.worldbank.org/curated/en/265301597241751958/pdf/Turkey-Turkey-SME-Energy-Efficiency-Project-GEF.pdf}
  \end{APACrefURL}
\newblock
\APACrefnote{Independent evaluation; accessed 28 July 2026}
\PrintBackRefs{\CurrentBib}

\bibitem [\protect \citeauthoryear {%
{Independent Evaluation Group}%
}{%
{Independent Evaluation Group}%
}{%
{\protect \APACyear {2023}}%
}]{%
IEG2023Additionality}
\APACinsertmetastar {%
IEG2023Additionality}%
\begin{APACrefauthors}%
{Independent Evaluation Group}.%
\end{APACrefauthors}%
\unskip\
\newblock
\APACrefYearMonthDay{2023}{}{}.
\newblock
\APACrefbtitle {International Finance Corporation Additionality in
  Middle-Income Countries: An Independent Evaluation} {International finance
  corporation additionality in middle-income countries: An independent
  evaluation}\ \APACbVolEdTR{}{\BTR{}}.
\newblock
\APACaddressInstitution{}{World Bank Group}.
\newblock
\begin{APACrefURL}
  \url{https://ieg.worldbankgroup.org/sites/default/files/Data/Evaluation/files/ifc-additionality-middle-income-countries.pdf}
  \end{APACrefURL}
\newblock
\APACrefnote{Portfolio evidence includes 579 evaluated investment projects;
  accessed 28 July 2026}
\newblock
\begin{APACrefDOI} \doi{10.1596/IEG180454} \end{APACrefDOI}
\PrintBackRefs{\CurrentBib}

\bibitem [\protect \citeauthoryear {%
{Independent Evaluation Group}%
}{%
{Independent Evaluation Group}%
}{%
{\protect \APACyear {2025}}%
}]{%
IEG2025Guarantees}
\APACinsertmetastar {%
IEG2025Guarantees}%
\begin{APACrefauthors}%
{Independent Evaluation Group}.%
\end{APACrefauthors}%
\unskip\
\newblock
\APACrefYearMonthDay{2025}{May}{}.
\newblock
\APACrefbtitle {Mobilizing Private Capital for Development Through World Bank
  Group Guarantees, Fiscal Years 2015--24: An Independent Evaluation (Approach
  Paper)} {Mobilizing private capital for development through world bank group
  guarantees, fiscal years 2015--24: An independent evaluation (approach
  paper)}\ \APACbVolEdTR{}{\BTR{}}.
\newblock
\APACaddressInstitution{}{World Bank Group}.
\newblock
\begin{APACrefURL}
  \url{https://ieg.worldbankgroup.org/sites/default/files/Data/reports/report-AP-Guarantees_Mobilizing_Private_Capital.pdf}
  \end{APACrefURL}
\newblock
\APACrefnote{Approach paper; accessed 28 July 2026}
\PrintBackRefs{\CurrentBib}

\bibitem [\protect \citeauthoryear {%
{International Capital Market Association}%
}{%
{International Capital Market Association}%
}{%
{\protect \APACyear {2024}}%
}]{%
ICMA2024Impact}
\APACinsertmetastar {%
ICMA2024Impact}%
\begin{APACrefauthors}%
{International Capital Market Association}.%
\end{APACrefauthors}%
\unskip\
\newblock
\APACrefYearMonthDay{2024}{June}{}.
\newblock
\APACrefbtitle {Handbook: Harmonised Framework for Impact Reporting} {Handbook:
  Harmonised framework for impact reporting}\ \APACbVolEdTR{}{\BTR{}}.
\newblock
\APACaddressInstitution{}{ICMA}.
\newblock
\begin{APACrefURL}
  \url{https://www.icmagroup.org/assets/documents/Sustainable-finance/2024-updates/Handbook-Harmonised-Framework-for-Impact-Reporting-June-2024.pdf}
  \end{APACrefURL}
\newblock
\APACrefnote{Accessed 28 July 2026}
\PrintBackRefs{\CurrentBib}

\bibitem [\protect \citeauthoryear {%
{International Energy Agency}%
}{%
{International Energy Agency}%
}{%
{\protect \APACyear {2024}}%
}]{%
IEA2024Cost}
\APACinsertmetastar {%
IEA2024Cost}%
\begin{APACrefauthors}%
{International Energy Agency}.%
\end{APACrefauthors}%
\unskip\
\newblock
\APACrefYearMonthDay{2024}{}{}.
\newblock
\APACrefbtitle {Reducing the Cost of Capital: Strategies to Unlock Clean Energy
  Investment in Emerging and Developing Economies} {Reducing the cost of
  capital: Strategies to unlock clean energy investment in emerging and
  developing economies}\ \APACbVolEdTR{}{\BTR{}}.
\newblock
\APACaddressInstitution{Paris}{IEA}.
\newblock
\begin{APACrefURL}
  \url{https://iea.blob.core.windows.net/assets/227da10f-c527-406d-b94f-dbaa38ae9abb/ReducingtheCostofCapital.pdf}
  \end{APACrefURL}
\newblock
\APACrefnote{Accessed 28 July 2026}
\PrintBackRefs{\CurrentBib}

\bibitem [\protect \citeauthoryear {%
{International Finance Corporation}%
}{%
{International Finance Corporation}%
}{%
{\protect \APACyear {2020}}%
}]{%
IFC2021WhyHow}
\APACinsertmetastar {%
IFC2021WhyHow}%
\begin{APACrefauthors}%
{International Finance Corporation}.%
\end{APACrefauthors}%
\unskip\
\newblock
\APACrefYearMonthDay{2020}{}{}.
\newblock
\APACrefbtitle {The Why and How of Blended Finance: Recommendations to
  Strengthen the Rationale for and Efficient Use of Concessional Resources in
  Development Finance Institutions' Operations} {The why and how of blended
  finance: Recommendations to strengthen the rationale for and efficient use of
  concessional resources in development finance institutions' operations}\
  \APACbVolEdTR{}{\BTR{}}.
\newblock
\APACaddressInstitution{}{World Bank Group}.
\newblock
\begin{APACrefURL}
  \url{https://documents1.worldbank.org/curated/en/856201613568586386/pdf/The-Why-and-How-of-Blended-Finance.pdf}
  \end{APACrefURL}
\newblock
\APACrefnote{Accessed 28 July 2026}
\PrintBackRefs{\CurrentBib}

\bibitem [\protect \citeauthoryear {%
{International Finance Corporation}%
}{%
{International Finance Corporation}%
}{%
{\protect \APACyear {2024}}%
}]{%
IFC2024ImpactPrinciples}
\APACinsertmetastar {%
IFC2024ImpactPrinciples}%
\begin{APACrefauthors}%
{International Finance Corporation}.%
\end{APACrefauthors}%
\unskip\
\newblock
\APACrefYearMonthDay{2024}{October}{}.
\newblock
\APACrefbtitle {Disclosure Statement: Fifth Annual Update---Operating
  Principles for Impact Management} {Disclosure statement: Fifth annual
  update---operating principles for impact management}\
  \APACbVolEdTR{}{\BTR{}}.
\newblock
\APACaddressInstitution{}{World Bank Group}.
\newblock
\begin{APACrefURL}
  \url{https://www.ifc.org/content/dam/ifc/doc/2024/202410-disclosure-statement-opim.pdf}
  \end{APACrefURL}
\newblock
\APACrefnote{Accessed 28 July 2026}
\PrintBackRefs{\CurrentBib}

\bibitem [\protect \citeauthoryear {%
Kshetrimayum%
, Perraudin%
\BCBL {}\ \BBA {} Yang%
}{%
Kshetrimayum%
\ \protect \BOthers {.}}{%
{\protect \APACyear {2019}}%
}]{%
Mariner2019Room2Run}
\APACinsertmetastar {%
Mariner2019Room2Run}%
\begin{APACrefauthors}%
Kshetrimayum, P.%
, Perraudin, W.%
\BCBL {}\ \BBA {} Yang, P.%
\end{APACrefauthors}%
\unskip\
\newblock
\APACrefYearMonthDay{2019}{}{}.
\newblock
\APACrefbtitle {Room2Run: The {AfDB}'s Approach to Sharing Risk with the
  Private Sector} {Room2run: The {AfDB}'s approach to sharing risk with the
  private sector}\ \APACbVolEdTR{}{\BTR{}}.
\newblock
\APACaddressInstitution{}{Risk Control Limited}.
\newblock
\begin{APACrefURL}
  \url{https://www.newmarketcapital.com/wp-content/uploads/2021/11/Room-to-Run_Risk-Control.pdf}
  \end{APACrefURL}
\newblock
\APACrefnote{Transaction analysis; accessed 28 July 2026}
\PrintBackRefs{\CurrentBib}

\bibitem [\protect \citeauthoryear {%
{Monetary Authority of Singapore}%
}{%
{Monetary Authority of Singapore}%
}{%
{\protect \APACyear {2024}}%
}]{%
MAS2024FASTP}
\APACinsertmetastar {%
MAS2024FASTP}%
\begin{APACrefauthors}%
{Monetary Authority of Singapore}.%
\end{APACrefauthors}%
\unskip\
\newblock
\APACrefYearMonthDay{2024}{November}{}.
\newblock
\APACrefbtitle {Singapore Commits {US\$500 Million} in Matching Concessional
  Funding to Support Decarbonisation in Asia.} {Singapore commits {US\$500
  Million} in matching concessional funding to support decarbonisation in
  asia.}
\newblock
\begin{APACrefURL}
  \url{https://www.mas.gov.sg/news/media-releases/2024/singapore-commits-us$500-million-in-matching-concessional-funding-to-support-decarbonisation-in-asia}
  \end{APACrefURL}
\newblock
\APACrefnote{Official release; accessed 28 July 2026}
\PrintBackRefs{\CurrentBib}

\bibitem [\protect \citeauthoryear {%
{Monetary Authority of Singapore}%
}{%
{Monetary Authority of Singapore}%
}{%
{\protect \APACyear {2025}}%
}]{%
MAS2025GIP}
\APACinsertmetastar {%
MAS2025GIP}%
\begin{APACrefauthors}%
{Monetary Authority of Singapore}.%
\end{APACrefauthors}%
\unskip\
\newblock
\APACrefYearMonthDay{2025}{September}{}.
\newblock
\APACrefbtitle {Green Investments Partnership, a Blended Finance Fund under
  Singapore's {FAST-P} Initiative, Achieves First Close with {US\$510 Million}
  in Committed Capital.} {Green investments partnership, a blended finance fund
  under singapore's {FAST-P} initiative, achieves first close with {US\$510
  Million} in committed capital.}
\newblock
\begin{APACrefURL}
  \url{https://www.mas.gov.sg/news/media-releases/2025/gip-achieves-first-close-with-usd510-million-in-committed-capital}
  \end{APACrefURL}
\newblock
\APACrefnote{Official release and subsequent parliamentary disclosure; accessed
  28 July 2026}
\PrintBackRefs{\CurrentBib}

\bibitem [\protect \citeauthoryear {%
{OECD}%
}{%
{OECD}%
}{%
{\protect \APACyear {2025}}%
}]{%
OECD2025Guidance}
\APACinsertmetastar {%
OECD2025Guidance}%
\begin{APACrefauthors}%
{OECD}.%
\end{APACrefauthors}%
\unskip\
\newblock
\APACrefYearMonthDay{2025}{}{}.
\newblock
\APACrefbtitle {{OECD DAC} Blended Finance Guidance 2025} {{OECD DAC} blended
  finance guidance 2025}\ \APACbVolEdTR{}{\BTR{}}.
\newblock
\APACaddressInstitution{Paris}{OECD Publishing}.
\newblock
\begin{APACrefURL}
  \url{https://www.oecd.org/content/dam/oecd/en/publications/reports/2025/09/oecd-dac-blended-finance-guidance-2025_8ea42fde/e4a13d2c-en.pdf}
  \end{APACrefURL}
\newblock
\APACrefnote{Accessed 28 July 2026}
\newblock
\begin{APACrefDOI} \doi{10.1787/e4a13d2c-en} \end{APACrefDOI}
\PrintBackRefs{\CurrentBib}

\bibitem [\protect \citeauthoryear {%
{OECD}%
}{%
{OECD}%
}{%
{\protect \APACyear {2026}}%
{\protect \APACexlab {{\protect \BCnt {1}}}}}]{%
OECD2026Methods}
\APACinsertmetastar {%
OECD2026Methods}%
\begin{APACrefauthors}%
{OECD}.%
\end{APACrefauthors}%
\unskip\
\newblock
\APACrefYearMonthDay{2026{\protect \BCnt {1}}}{}{}.
\newblock
\APACrefbtitle {Development Co-operation Profiles 2026: Methodological Notes}
  {Development co-operation profiles 2026: Methodological notes}\
  \APACbVolEdTR{}{\BTR{}}.
\newblock
\APACaddressInstitution{}{OECD}.
\newblock
\begin{APACrefURL}
  \url{https://www.oecd.org/content/dam/oecd/en/topics/policy-issues/development-co-operation/development-co-operation-profiles/development-co-operation-profiles-methodology.pdf}
  \end{APACrefURL}
\newblock
\APACrefnote{Accessed 28 July 2026}
\PrintBackRefs{\CurrentBib}

\bibitem [\protect \citeauthoryear {%
{OECD}%
}{%
{OECD}%
}{%
{\protect \APACyear {2026}}%
{\protect \APACexlab {{\protect \BCnt {2}}}}}]{%
OECD2026Projection}
\APACinsertmetastar {%
OECD2026Projection}%
\begin{APACrefauthors}%
{OECD}.%
\end{APACrefauthors}%
\unskip\
\newblock
\APACrefYearMonthDay{2026{\protect \BCnt {2}}}{June}{}.
\newblock
\APACrefbtitle {{ODA} Projections for 2026 and the Near Term} {{ODA}
  projections for 2026 and the near term}\ \APACbVolEdTR{}{\BTR{}}.
\newblock
\APACaddressInstitution{}{OECD Publishing}.
\newblock
\begin{APACrefURL}
  \url{https://www.oecd.org/en/publications/oda-projections-for-2026-and-the-near-term_d7c74fa2-en/full-report.html}
  \end{APACrefURL}
\newblock
\APACrefnote{Projection on a net-cash basis; accessed 28 July 2026}
\PrintBackRefs{\CurrentBib}

\bibitem [\protect \citeauthoryear {%
{OECD Development Assistance Committee}%
}{%
{OECD Development Assistance Committee}%
}{%
{\protect \APACyear {2026}}%
}]{%
OECD2026ODA}
\APACinsertmetastar {%
OECD2026ODA}%
\begin{APACrefauthors}%
{OECD Development Assistance Committee}.%
\end{APACrefauthors}%
\unskip\
\newblock
\APACrefYearMonthDay{2026}{April}{}.
\newblock
\APACrefbtitle {Preliminary Official Development Assistance Levels in 2025}
  {Preliminary official development assistance levels in 2025}\
  \APACbVolEdTR{}{\BTR{}\ \BNUM\ DCD(2026)8}.
\newblock
\APACaddressInstitution{}{OECD}.
\newblock
\begin{APACrefURL} \url{https://one.oecd.org/document/DCD(2026)8/en/pdf}
  \end{APACrefURL}
\newblock
\APACrefnote{Preliminary grant-equivalent headline data; accessed 28 July 2026}
\PrintBackRefs{\CurrentBib}

\bibitem [\protect \citeauthoryear {%
{Pentagreen Capital}%
}{%
{Pentagreen Capital}%
}{%
{\protect \APACyear {2026}}%
}]{%
Pentagreen2026GIP}
\APACinsertmetastar {%
Pentagreen2026GIP}%
\begin{APACrefauthors}%
{Pentagreen Capital}.%
\end{APACrefauthors}%
\unskip\
\newblock
\APACrefYearMonthDay{2026}{May}{}.
\newblock
\APACrefbtitle {Green Investments Partnership Programme Size Reaches {US\$800
  Million} at Second Close.} {Green investments partnership programme size
  reaches {US\$800 Million} at second close.}
\newblock
\begin{APACrefURL}
  \url{https://www.pentagreen.com/pentagreen-capital-green-investments-partnership-programme-size-reaches-us-800-million-at-second-close.html}
  \end{APACrefURL}
\newblock
\APACrefnote{Official programme announcement; accessed 28 July 2026}
\PrintBackRefs{\CurrentBib}

\bibitem [\protect \citeauthoryear {%
{Publish What You Fund}%
}{%
{Publish What You Fund}%
}{%
{\protect \APACyear {2025}}%
}]{%
PWYF2025Additionality}
\APACinsertmetastar {%
PWYF2025Additionality}%
\begin{APACrefauthors}%
{Publish What You Fund}.%
\end{APACrefauthors}%
\unskip\
\newblock
\APACrefYearMonthDay{2025}{April}{}.
\newblock
\APACrefbtitle {Making Additionality Count: Assessing Disclosure in Private
  Sector Instrument Reporting} {Making additionality count: Assessing
  disclosure in private sector instrument reporting}\ \APACbVolEdTR{}{\BTR{}}.
\newblock
\APACaddressInstitution{}{Publish What You Fund}.
\newblock
\begin{APACrefURL}
  \url{https://www.publishwhatyoufund.org/app/uploads/dlm_uploads/2025/04/Making-Additionality-Count-Assessing-Disclosure-in-Private-Sector-Instrument-Reporting.pdf}
  \end{APACrefURL}
\newblock
\APACrefnote{Independent transparency assessment; accessed 28 July 2026}
\PrintBackRefs{\CurrentBib}

\bibitem [\protect \citeauthoryear {%
{SQ Consult}%
}{%
{SQ Consult}%
}{%
{\protect \APACyear {2023}}%
}]{%
FMO2023CIOEvaluation}
\APACinsertmetastar {%
FMO2023CIOEvaluation}%
\begin{APACrefauthors}%
{SQ Consult}.%
\end{APACrefauthors}%
\unskip\
\newblock
\APACrefYearMonthDay{2023}{October}{}.
\newblock
\APACrefbtitle {Mid-Term Evaluation of Climate Investor One} {Mid-term
  evaluation of climate investor one}\ \APACbVolEdTR{}{\BTR{}}.
\newblock
\APACaddressInstitution{}{FMO and the Netherlands Ministry of Foreign Affairs}.
\newblock
\begin{APACrefURL}
  \url{https://www.fmo.nl/l/en/library/download/urn:uuid:26c8b96d-a562-43bb-b5c7-5b57964154d5/cio+mte+final+report+sq+consult+v2+10-23.pdf}
  \end{APACrefURL}
\newblock
\APACrefnote{Independent external evaluation; accessed 28 July 2026}
\PrintBackRefs{\CurrentBib}

\bibitem [\protect \citeauthoryear {%
{The Currency Exchange Fund}%
}{%
{The Currency Exchange Fund}%
}{%
{\protect \APACyear {2025}}%
}]{%
TCX2024Impact}
\APACinsertmetastar {%
TCX2024Impact}%
\begin{APACrefauthors}%
{The Currency Exchange Fund}.%
\end{APACrefauthors}%
\unskip\
\newblock
\APACrefYearMonthDay{2025}{}{}.
\newblock
\APACrefbtitle {Building a Global Solution for Currency Risk: Impact Report
  2024} {Building a global solution for currency risk: Impact report 2024}\
  \APACbVolEdTR{}{\BTR{}}.
\newblock
\APACaddressInstitution{}{TCX}.
\newblock
\begin{APACrefURL}
  \url{https://www.tcxfund.com/wp-content/uploads/2025/06/tcx-impact-report-2024.pdf}
  \end{APACrefURL}
\newblock
\APACrefnote{Institutional impact report; accessed 28 July 2026}
\PrintBackRefs{\CurrentBib}

\bibitem [\protect \citeauthoryear {%
{United Nations}%
}{%
{United Nations}%
}{%
{\protect \APACyear {2025}}%
}]{%
UN2025Sevilla}
\APACinsertmetastar {%
UN2025Sevilla}%
\begin{APACrefauthors}%
{United Nations}.%
\end{APACrefauthors}%
\unskip\
\newblock
\APACrefYearMonthDay{2025}{June}{}.
\newblock
\APACrefbtitle {Compromiso de Sevilla: Outcome Document of the Fourth
  International Conference on Financing for Development.} {Compromiso de
  sevilla: Outcome document of the fourth international conference on financing
  for development.}
\newblock
\begin{APACrefURL}
  \url{https://financing.desa.un.org/sites/default/files/ffd4-documents/2025/Compromiso%20de%20Sevilla%20for%20action%2016%20June.pdf}
  \end{APACrefURL}
\newblock
\APACrefnote{Adopted at FFD4; accessed 28 July 2026}
\PrintBackRefs{\CurrentBib}

\bibitem [\protect \citeauthoryear {%
{United Nations Inter-agency Task Force on Financing for Development}%
}{%
{United Nations Inter-agency Task Force on Financing for Development}%
}{%
{\protect \APACyear {2026}}%
}]{%
UNDESA2026FSDR}
\APACinsertmetastar {%
UNDESA2026FSDR}%
\begin{APACrefauthors}%
{United Nations Inter-agency Task Force on Financing for Development}.%
\end{APACrefauthors}%
\unskip\
\newblock
\APACrefYearMonthDay{2026}{}{}.
\newblock
\APACrefbtitle {Financing for Sustainable Development Report 2026} {Financing
  for sustainable development report 2026}\ \APACbVolEdTR{}{\BTR{}}.
\newblock
\APACaddressInstitution{New York}{United Nations}.
\newblock
\begin{APACrefURL}
  \url{https://desapublications.un.org/sites/default/files/publications/2026-04/FSDR2026.pdf}
  \end{APACrefURL}
\newblock
\APACrefnote{Accessed 28 July 2026}
\PrintBackRefs{\CurrentBib}

\bibitem [\protect \citeauthoryear {%
{West African Development Bank}%
}{%
{West African Development Bank}%
}{%
{\protect \APACyear {2024}}%
}]{%
BOAD2024DOLIP}
\APACinsertmetastar {%
BOAD2024DOLIP}%
\begin{APACrefauthors}%
{West African Development Bank}.%
\end{APACrefauthors}%
\unskip\
\newblock
\APACrefYearMonthDay{2024}{October}{}.
\newblock
\APACrefbtitle {{BOAD} Titrisation Finalises the {DOLI-P 2024--2031}
  Transaction.} {{BOAD} titrisation finalises the {DOLI-P 2024--2031}
  transaction.}
\newblock
\begin{APACrefURL}
  \url{https://admin.boad.org/wp-content/uploads/2025/05/BOAD-Newsletter-October2024.pdf}
  \end{APACrefURL}
\newblock
\APACrefnote{Official institutional newsletter; accessed 28 July 2026}
\PrintBackRefs{\CurrentBib}

\bibitem [\protect \citeauthoryear {%
{World Bank}%
}{%
{World Bank}%
}{%
{\protect \APACyear {2024}}%
}]{%
WorldBank2024IIF}
\APACinsertmetastar {%
WorldBank2024IIF}%
\begin{APACrefauthors}%
{World Bank}.%
\end{APACrefauthors}%
\unskip\
\newblock
\APACrefYearMonthDay{2024}{}{}.
\newblock
\APACrefbtitle {Indonesia Infrastructure Finance Facility: Implementation
  Completion and Results Report} {Indonesia infrastructure finance facility:
  Implementation completion and results report}\ \APACbVolEdTR{}{\BTR{}}.
\newblock
\APACaddressInstitution{}{World Bank}.
\newblock
\begin{APACrefURL}
  \url{https://documents1.worldbank.org/curated/en/361681490865386287/pdf/Indonesia-Infrastructure-Financing-Facility-Project.pdf}
  \end{APACrefURL}
\newblock
\APACrefnote{Completion report; accessed 28 July 2026}
\PrintBackRefs{\CurrentBib}

\bibitem [\protect \citeauthoryear {%
{World Bank}%
, {Global Infrastructure Facility}%
\BCBL {}\ \BBA {} {International Monetary Fund}%
}{%
{World Bank}%
\ \protect \BOthers {.}}{%
{\protect \APACyear {2024}}%
}]{%
WBG2024FX}
\APACinsertmetastar {%
WBG2024FX}%
\begin{APACrefauthors}%
{World Bank}%
, {Global Infrastructure Facility}%
\BCBL {}\ \BBA {} {International Monetary Fund}.%
\end{APACrefauthors}%
\unskip\
\newblock
\APACrefYearMonthDay{2024}{October}{}.
\newblock
\APACrefbtitle {Addressing Exchange Rate Risk in Infrastructure Projects in
  Emerging Markets and Developing Economies} {Addressing exchange rate risk in
  infrastructure projects in emerging markets and developing economies}\
  \APACbVolEdTR{}{\BTR{}}.
\newblock
\APACaddressInstitution{}{World Bank Group}.
\newblock
\begin{APACrefURL}
  \url{https://thedocs.worldbank.org/en/doc/0f9533593fd01402ff6f68c0cd74ed28-0360012024/original/Addressing-Exchange-Rate-Risk-in-Infrastructure-Projects-in-EMDEs.pdf}
  \end{APACrefURL}
\newblock
\APACrefnote{Report for the G20 Infrastructure Working Group; accessed 28 July
  2026}
\PrintBackRefs{\CurrentBib}

\bibitem [\protect \citeauthoryear {%
{World Bank Group}%
}{%
{World Bank Group}%
}{%
{\protect \APACyear {2023}}%
}]{%
WorldBank2023PSW}
\APACinsertmetastar {%
WorldBank2023PSW}%
\begin{APACrefauthors}%
{World Bank Group}.%
\end{APACrefauthors}%
\unskip\
\newblock
\APACrefYearMonthDay{2023}{November}{}.
\newblock
\APACrefbtitle {{IDA20} Mid-Term Review: Private Sector Window Utilization and
  Implementation} {{IDA20} mid-term review: Private sector window utilization
  and implementation}\ \APACbVolEdTR{}{\BTR{}\ \BNUM\
  BOSIB123e5712f02d1a9491c6dd8015d90b}.
\newblock
\APACaddressInstitution{}{World Bank Group}.
\newblock
\begin{APACrefURL}
  \url{https://documents1.worldbank.org/curated/en/099012624123559657/pdf/BOSIB123e5712f02d1a9491c6dd8015d90b.pdf}
  \end{APACrefURL}
\newblock
\APACrefnote{Official programme report including the Djibouti Ghoubet case;
  accessed 28 July 2026}
\PrintBackRefs{\CurrentBib}

\bibitem [\protect \citeauthoryear {%
{World Bank Group}%
, {Asian Development Bank}%
, {European Bank for Reconstruction and Development}%
\BCBL {}\ \BBA {} {Inter-American Development Bank Group}%
}{%
{World Bank Group}%
\ \protect \BOthers {.}}{%
{\protect \APACyear {2025}}%
}]{%
WBG2025Role}
\APACinsertmetastar {%
WBG2025Role}%
\begin{APACrefauthors}%
{World Bank Group}%
, {Asian Development Bank}%
, {European Bank for Reconstruction and Development}%
\BCBL {}\ \BBA {} {Inter-American Development Bank Group}.%
\end{APACrefauthors}%
\unskip\
\newblock
\APACrefYearMonthDay{2025}{}{}.
\newblock
\APACrefbtitle {The Role of Blended Finance in an Evolving Global Context} {The
  role of blended finance in an evolving global context}\
  \APACbVolEdTR{}{\BTR{}}.
\newblock
\APACaddressInstitution{}{World Bank Group}.
\newblock
\begin{APACrefURL}
  \url{https://www.ifc.org/content/dam/ifc/doc/2025/role-of-blended-finance-in-an-evolving-global-context.pdf}
  \end{APACrefURL}
\newblock
\APACrefnote{Technical note prepared for the G20 International Financial
  Architecture Working Group; accessed 28 July 2026}
\PrintBackRefs{\CurrentBib}

\end{thebibliography}
\end{document}